\documentclass[10pt, conference, letterpaper]{IEEEtran}
\IEEEoverridecommandlockouts

\usepackage{cite}
\usepackage[hyphens]{url}
\usepackage{amsmath}
\usepackage{amssymb}
\usepackage{amsfonts}
\usepackage{amsthm}
\usepackage{graphicx}
\usepackage{textcomp}
\usepackage{xcolor}
\usepackage{glossaries}
\usepackage{soul}
\usepackage{mathtools}
\usepackage{booktabs}
\usepackage{algorithm}
\usepackage{algpseudocode}
\usepackage{pgfplots}
\usepackage{xspace}
\usepackage[draft]{hyperref}
\pgfplotsset{compat=1.18}
\pgfplotsset{every axis post/.append style={xtick align=inside, major tick length=0.1cm}}
\usepgfplotslibrary{groupplots}
\usetikzlibrary{patterns}
\usepackage{subcaption}
\newlength{\fwidth}
\newlength{\fheight}

\def\BibTeX{{\rm B\kern-.05em{\sc i\kern-.025em b}\kern-.08em
    T\kern-.1667em\lower.7ex\hbox{E}\kern-.125emX}}

\theoremstyle{plain}
\newtheorem{theorem}{Theorem}

\newtheorem{lemma}{Lemma}
\newtheorem{property}{Property}

\theoremstyle{definition}

\newcommand{\Dset}{\mathcal{D}}
\newcommand{\Uset}{\mathcal{U}}
\newcommand{\req}{\mathrm{req}}
\newcommand{\free}{\mathrm{free}}
\newcommand{\Nmax}{N_{PRB}^{\max}}
\newcommand{\Csolve}{C_{\mathrm{solve}}}

\newcommand{\ru}{\gls{ru}\xspace}
\newcommand{\rus}{\glspl{ru}\xspace}

\newcommand{\ue}{\gls{ue}\xspace}
\newcommand{\ues}{\glspl{ue}\xspace}
\newcommand{\dwl}{\gls{dl}\xspace}
\newcommand{\upl}{\gls{ul}\xspace}

\newcommand{\dci}{\gls{dci}\xspace}
\newcommand{\prb}{\gls{prb}\xspace}
\newcommand{\prbs}{\glspl{prb}\xspace}

\newcommand{\DLset}{\mathcal{K}\!\times\!\Dset\!\times\!\mathcal{P}}
\newcommand{\ULset}{\mathcal{K}\!\times\!\Uset\!\times\!\mathcal{P}}
\newcommand{\DPset}{\Dset\!\times\!\mathcal{P}}
\newcommand{\UPset}{\Uset\!\times\!\mathcal{P}}

\def\framework{RAvEES\xspace}

\newacronym{3gpp}{3GPP}{3rd Generation Partnership Project}
\newacronym{4g}{4G}{4th generation}
\newacronym{5g}{5G}{5th generation}
\newacronym{5qi}{5QI}{5G QoS Identifier}
\newacronym{6g}{6G}{6th generation}
\newacronym{5gc}{5GC}{5G Core}
\newacronym{adc}{ADC}{Analog to Digital Converter}
\newacronym{aerpaw}{AERPAW}{Aerial Experimentation and Research Platform for Advanced Wireless}
\newacronym{ai}{AI}{Artificial Intelligence}
\newacronym{aimd}{AIMD}{Additive Increase Multiplicative Decrease}
\newacronym{am}{AM}{Acknowledged Mode}
\newacronym{amc}{AMC}{Adaptive Modulation and Coding}
\newacronym{amf}{AMF}{Access and Mobility Management Function}
\newacronym{aops}{AOPS}{Adaptive Order Prediction Scheduling}
\newacronym{api}{API}{Application Programming Interface}
\newacronym{apn}{APN}{Access Point Name}
\newacronym{ap}{AP}{Application Protocol}
\newacronym{aqm}{AQM}{Active Queue Management}
\newacronym{asm}{ASM}{Advanced Sleep Modes}
\newacronym{ausf}{AUSF}{Authentication Server Function}
\newacronym{avc}{AVC}{Advanced Video Coding}
\newacronym{awgn}{AGWN}{Additive White Gaussian Noise}
\newacronym{balia}{BALIA}{Balanced Link Adaptation Algorithm}
\newacronym{bbu}{BBU}{Base Band Unit}
\newacronym{bdp}{BDP}{Bandwidth-Delay Product}
\newacronym{ber}{BER}{Bit Error Rate}
\newacronym{bf}{BF}{Beamforming}
\newacronym{bler}{BLER}{Block Error Rate}
\newacronym{brr}{BRR}{Bayesian Ridge Regressor}
\newacronym{bs}{BS}{Base Station}
\newacronym{bsr}{BSR}{Buffer Status Report}
\newacronym{bss}{BSS}{Business Support System}
\newacronym{ca}{CA}{Carrier Aggregation}
\newacronym{caas}{CaaS}{Connectivity-as-a-Service}
\newacronym{cb}{CB}{Code Block}
\newacronym{cc}{CC}{Congestion Control}
\newacronym{ccid}{CCID}{Congestion Control ID}
\newacronym{cco}{CC}{Carrier Component}
\newacronym{cd}{CD}{Continuous Delivery}
\newacronym{cdd}{CDD}{Cyclic Delay Diversity}
\newacronym{cdf}{CDF}{Cumulative Distribution Function}
\newacronym{cdn}{CDN}{Content Distribution Network}
\newacronym{cli}{CLI}{Command-line Interface}
\newacronym{cn}{CN}{Core Network}
\newacronym{codel}{CoDel}{Controlled Delay Management}
\newacronym{comac}{COMAC}{Converged Multi-Access and Core}
\newacronym{cord}{CORD}{Central Office Re-architected as a Datacenter}
\newacronym{cornet}{CORNET}{COgnitive Radio NETwork}
\newacronym{cosmos}{COSMOS}{Cloud Enhanced Open Software Defined Mobile Wireless Testbed for City-Scale Deployment}
\newacronym{cots}{COTS}{Commercial Off-the-Shelf}
\newacronym{cp}{CP}{Control Plane}
\newacronym{cyp}{CP}{Cyclic Prefix}
\newacronym{up}{UP}{User Plane}
\newacronym{cpu}{CPU}{Central Processing Unit}
\newacronym{cqi}{CQI}{Channel Quality Information}
\newacronym{cr}{CR}{Cognitive Radio}
\newacronym{cran}{CRAN}{Cloud \gls{ran}}
\newacronym{crs}{CRS}{Cell Reference Signal}
\newacronym{csi}{CSI}{Channel State Information}
\newacronym{csirs}{CSI-RS}{Channel State Information - Reference Signal}
\newacronym{cu}{CU}{Central Unit}
\newacronym{d2tcp}{D$^2$TCP}{Deadline-aware Data center TCP}
\newacronym{d3}{D$^3$}{Deadline-Driven Delivery}
\newacronym{dac}{DAC}{Digital to Analog Converter}
\newacronym{dag}{DAG}{Directed Acyclic Graph}
\newacronym{das}{DAS}{Distributed Antenna System}
\newacronym{dash}{DASH}{Dynamic Adaptive Streaming over HTTP}
\newacronym{dc}{DC}{Dual Connectivity}
\newacronym{dccp}{DCCP}{Datagram Congestion Control Protocol}
\newacronym{dce}{DCE}{Direct Code Execution}
\newacronym{dci}{DCI}{Downlink Control Information}
\newacronym{dctcp}{DCTCP}{Data Center TCP}
\newacronym{dl}{DL}{Downlink}
\newacronym{dmr}{DMR}{Deadline Miss Ratio}
\newacronym{dmrs}{DMRS}{DeModulation Reference Signal}
\newacronym{drlcc}{DRL-CC}{Deep Reinforcement Learning Congestion Control}
\newacronym{drs}{DRS}{Discovery Reference Signal}
\newacronym{dtx}{DTX}{Discontinuous Transmission}
\newacronym{du}{DU}{Distributed Unit}
\newacronym{e2e}{E2E}{end-to-end}
\newacronym{earfcn}{EARFCN}{E-UTRA Absolute Radio Frequency Channel Number}
\newacronym{ecaas}{ECaaS}{Edge-Cloud-as-a-Service}
\newacronym{ecn}{ECN}{Explicit Congestion Notification}
\newacronym{edf}{EDF}{Earliest Deadline First}
\newacronym{embb}{eMBB}{Enhanced Mobile Broadband}
\newacronym{empower}{EMPOWER}{EMpowering transatlantic PlatfOrms for advanced WirEless Research}
\newacronym{enb}{eNB}{evolved Node Base}
\newacronym{endc}{EN-DC}{E-UTRAN-\gls{nr} \gls{dc}}
\newacronym{epc}{EPC}{Evolved Packet Core}
\newacronym{eps}{EPS}{Evolved Packet System}
\newacronym{es}{ES}{Edge Server}
\newacronym{etsi}{ETSI}{European Telecommunications Standards Institute}
\newacronym[firstplural=Estimated Times of Arrival (ETAs)]{eta}{ETA}{Estimated Time of Arrival}
\newacronym{eutran}{E-UTRAN}{Evolved Universal Terrestrial Access Network}
\newacronym{faas}{FaaS}{Function-as-a-Service}
\newacronym{fapi}{FAPI}{Functional Application Platform Interface}
\newacronym{fdd}{FDD}{Frequency Division Duplexing}
\newacronym{fdm}{FDM}{Frequency Division Multiplexing}
\newacronym{fdma}{FDMA}{Frequency Division Multiple Access}
\newacronym{fed4fire}{FED4FIRE+}{Federation 4 Future Internet Research and Experimentation Plus}
\newacronym{fir}{FIR}{Finite Impulse Response}
\newacronym{fit}{FIT}{Future \acrlong{iot}}
\newacronym{fpga}{FPGA}{Field Programmable Gate Array}
\newacronym{fr2}{FR2}{Frequency Range 2}
\newacronym{fs}{FS}{Fast Switching}
\newacronym{fscc}{FSCC}{Flow Sharing Congestion Control}
\newacronym{ftp}{FTP}{File Transfer Protocol}
\newacronym{fw}{FW}{Flow Window}
\newacronym{ge}{GE}{Gaussian Elimination}
\newacronym{gnb}{gNB}{Next Generation Node Base}
\newacronym{gop}{GOP}{Group of Pictures}
\newacronym{gpr}{GPR}{Gaussian Process Regressor}
\newacronym{gpu}{GPU}{Graphics Processing Unit}
\newacronym{gtp}{GTP}{GPRS Tunneling Protocol}
\newacronym{gtpc}{GTP-C}{GPRS Tunnelling Protocol Control Plane}
\newacronym{gtpu}{GTP-U}{GPRS Tunnelling Protocol User Plane}
\newacronym{gtpv2c}{GTPv2-C}{\gls{gtp} v2 - Control}
\newacronym{gw}{GW}{Gateway}
\newacronym{harq}{HARQ}{Hybrid Automatic Repeat reQuest}
\newacronym{hetnet}{HetNet}{Heterogeneous Network}
\newacronym{hh}{HH}{Hard Handover}
\newacronym{hol}{HOL}{Head-of-Line}
\newacronym{hqf}{HQF}{Highest-quality-first}
\newacronym{hss}{HSS}{Home Subscription Server}
\newacronym{http}{HTTP}{HyperText Transfer Protocol}
\newacronym{ia}{IA}{Initial Access}
\newacronym{iab}{IAB}{Integrated Access and Backhaul}
\newacronym{ic}{IC}{Incident Command}
\newacronym{ietf}{IETF}{Internet Engineering Task Force}
\newacronym{imsi}{IMSI}{International Mobile Subscriber Identity}
\newacronym{imt}{IMT}{International Mobile Telecommunication}
\newacronym{iot}{IoT}{Internet of Things}
\newacronym{ip}{IP}{Internet Protocol}
\newacronym{itu}{ITU}{International Telecommunication Union}
\newacronym{kpi}{KPI}{Key Performance Indicator}
\newacronym{kpm}{KPM}{Key Performance Measurement}
\newacronym{kvm}{KVM}{Kernel-based Virtual Machine}
\newacronym{los}{LOS}{Line-of-Sight}
\newacronym{lp}{LP}{Linear Programming}
\newacronym{lsm}{LSM}{Link-to-System Mapping}
\newacronym{lstm}{LSTM}{Long Short Term Memory}
\newacronym{lte}{LTE}{Long Term Evolution}
\newacronym{lxc}{LXC}{Linux Container}
\newacronym{m2m}{M2M}{Machine to Machine}
\newacronym{mac}{MAC}{Medium Access Control}
\newacronym{manet}{MANET}{Mobile Ad Hoc Network}
\newacronym{mano}{MANO}{Management and Orchestration}
\newacronym{mc}{MC}{Multi-Connectivity}
\newacronym{mcc}{MCC}{Mobile Cloud Computing}
\newacronym{mchem}{MCHEM}{Massive Channel Emulator}
\newacronym{mcs}{MCS}{Modulation and Coding Scheme}
\newacronym{mec}{MEC}{Multi-access Edge Computing}
\newacronym{mec2}{MEC}{Mobile Edge Cloud}
\newacronym{mfc}{MFC}{Mobile Fog Computing}
\newacronym{mgen}{MGEN}{Multi-Generator}
\newacronym{mi}{MI}{Mutual Information}
\newacronym{mib}{MIB}{Master Information Block}
\newacronym{miesm}{MIESM}{Mutual Information Based Effective SINR}
\newacronym{milp}{MILP}{Mixed-Integer Linear Programming}
\newacronym{mimo}{MIMO}{Multiple Input, Multiple Output}
\newacronym{ml}{ML}{Machine Learning}
\newacronym{mlr}{MLR}{Maximum-local-rate}
\newacronym[plural=\gls{mme}s,firstplural=Mobility Management Entities (MMEs)]{mme}{MME}{Mobility Management Entity}
\newacronym{mmtc}{mMTC}{Massive Machine-Type Communications}
\newacronym{mmwave}{mmWave}{millimeter wave}
\newacronym{mpdccp}{MP-DCCP}{Multipath Datagram Congestion Control Protocol}
\newacronym{mptcp}{MPTCP}{Multipath TCP}
\newacronym{mr}{MR}{Maximum Rate}
\newacronym{mrdc}{MR-DC}{Multi \gls{rat} \gls{dc}}
\newacronym{mse}{MSE}{Mean Square Error}
\newacronym{mss}{MSS}{Maximum Segment Size}
\newacronym{mt}{MT}{Mobile Termination}
\newacronym{mtd}{MTD}{Machine-Type Device}
\newacronym{mtu}{MTU}{Maximum Transmission Unit}
\newacronym{mumimo}{MU-MIMO}{Multi-user \gls{mimo}}
\newacronym{mvno}{MVNO}{Mobile Virtual Network Operator}
\newacronym{nalu}{NALU}{Network Abstraction Layer Unit}
\newacronym{nas}{NAS}{Network Attached Storage}
\newacronym{nat}{NAT}{Network Address Translation}
\newacronym{nbiot}{NB-IoT}{Narrow Band IoT}
\newacronym{nfv}{NFV}{Network Function Virtualization}
\newacronym{nfvi}{NFVI}{Network Function Virtualization Infrastructure}
\newacronym{ni}{NI}{Network Interfaces}
\newacronym{nic}{NIC}{Network Interface Card}
\newacronym{nlos}{NLOS}{Non-Line-of-Sight}
\newacronym{now}{NOW}{Non Overlapping Window}
\newacronym{nsm}{NSM}{Network Service Mesh}
\newacronym{nr}{NR}{New Radio}
\newacronym{nrf}{NRF}{Network Repository Function}
\newacronym{nsa}{NSA}{Non Stand Alone}
\newacronym{nse}{NSE}{Network Slicing Engine}
\newacronym{nssf}{NSSF}{Network Slice Selection Function}
\newacronym{o2i}{O2I}{Outdoor to Indoor}
\newacronym{oai}{OAI}{OpenAirInterface}
\newacronym{oaicn}{OAI-CN}{\gls{oai} \acrlong{cn}}
\newacronym{oairan}{OAI-RAN}{\acrlong{oai} \acrlong{ran}}
\newacronym{oam}{OAM}{Operations, Administration and Maintenance}
\newacronym{ofdm}{OFDM}{Orthogonal Frequency Division Multiplexing}
\newacronym{olia}{OLIA}{Opportunistic Linked Increase Algorithm}
\newacronym{omec}{OMEC}{Open Mobile Evolved Core}
\newacronym{onap}{ONAP}{Open Network Automation Platform}
\newacronym{onf}{ONF}{Open Networking Foundation}
\newacronym{onos}{ONOS}{Open Networking Operating System}
\newacronym{oom}{OOM}{\gls{onap} Operations Manager}
\newacronym{opex}{OPEX}{operational expenditure}
\newacronym{opnfv}{OPNFV}{Open Platform for \gls{nfv}}
\newacronym{orbit}{ORBIT}{Open-Access Research Testbed for Next-Generation Wireless Networks}
\newacronym{os}{OS}{Operating System}
\newacronym{ols}{OLS}{Ordinary Least Squares}
\newacronym{oss}{OSS}{Operations Support System}
\newacronym{ota}{OTA}{Over-The-Air}
\newacronym{pa}{PA}{Power Amplifier}
\newacronym{pase}{PASE}{Prioritization, Arbitration, and Self-adjusting Endpoints}
\newacronym{pawr}{PAWR}{Platforms for Advanced Wireless Research}
\newacronym{pbch}{PBCH}{Physical Broadcast Channel}
\newacronym{pcef}{PCEF}{Policy and Charging Enforcement Function}
\newacronym{pcfich}{PCFICH}{Physical Control Format Indicator Channel}
\newacronym{pcrf}{PCRF}{Policy and Charging Rules Function}
\newacronym{pdcch}{PDCCH}{Physical Downlink Control Channel}
\newacronym{pdcp}{PDCP}{Packet Data Convergence Protocol}
\newacronym{pdf}{PDF}{Probability Density Function}
\newacronym{pdsch}{PDSCH}{Physical Downlink Shared Channel}
\newacronym{pdu}{PDU}{Packet Data Unit}
\newacronym{pf}{PF}{Proportional Fair}
\newacronym{pgw}{PGW}{Packet Gateway}
\newacronym{phich}{PHICH}{Physical Hybrid ARQ Indicator Channel}
\newacronym{phy}{PHY}{Physical}
\newacronym{pmch}{PMCH}{Physical Multicast Channel}
\newacronym{pmi}{PMI}{Precoding Matrix Indicators}
\newacronym{powder}{POWDER}{Platform for Open Wireless Data-driven Experimental Research}
\newacronym{ppo}{PPO}{Proximal Policy Optimization}
\newacronym{ppp}{PPP}{Poisson Point Process}
\newacronym{prach}{PRACH}{Physical Random Access Channel}
\newacronym{prb}{PRB}{Physical Resource Block}
\newacronym{psnr}{PSNR}{Peak Signal to Noise Ratio}
\newacronym{pss}{PSS}{Primary Synchronization Signal}
\newacronym{pucch}{PUCCH}{Physical Uplink Control Channel}
\newacronym{pusch}{PUSCH}{Physical Uplink Shared Channel}
\newacronym{qam}{QAM}{Quadrature Amplitude Modulation}
\newacronym{qci}{QCI}{\gls{qos} Class Identifier}
\newacronym{qoe}{QoE}{Quality of Experience}
\newacronym{qos}{QoS}{Quality of Service}
\newacronym{quic}{QUIC}{Quick UDP Internet Connections}
\newacronym{rach}{RACH}{Random Access Channel}
\newacronym{ran}{RAN}{Radio Access Network}
\newacronym[firstplural=Radio Access Technologies (RATs)]{rat}{RAT}{Radio Access Technology}
\newacronym{rbg}{RBG}{Resource Block Group}
\newacronym{rcn}{RCN}{Research Coordination Network}
\newacronym{rc}{RC}{RAN Control}
\newacronym{rec}{REC}{Radio Edge Cloud}
\newacronym{red}{RED}{Random Early Detection}
\newacronym{renew}{RENEW}{Reconfigurable Eco-system for Next-generation End-to-end Wireless}
\newacronym{rf}{RF}{Radio Frequency}
\newacronym{rfc}{RFC}{Request for Comments}
\newacronym{rfr}{RFR}{Random Forest Regressor}
\newacronym{ric}{RIC}{RAN Intelligent Controller}
\newacronym{rlc}{RLC}{Radio Link Control}
\newacronym{rlf}{RLF}{Radio Link Failure}
\newacronym{rlnc}{RLNC}{Random Linear Network Coding}
\newacronym{rmr}{RMR}{RIC Message Router}
\newacronym{rmse}{RMSE}{Root Mean Squared Error}
\newacronym{rnis}{RNIS}{Radio Network Information Service}
\newacronym{rr}{RR}{Round Robin}
\newacronym{rrc}{RRC}{Radio Resource Control}
\newacronym{rrm}{RRM}{Radio Resource Management}
\newacronym{rru}{RRU}{Remote Radio Unit}
\newacronym{rs}{RS}{Remote Server}
\newacronym{rsrp}{RSRP}{Reference Signal Received Power}
\newacronym{rsrq}{RSRQ}{Reference Signal Received Quality}
\newacronym{rss}{RSS}{Received Signal Strength}
\newacronym{rssi}{RSSI}{Received Signal Strength Indicator}
\newacronym{rt}{RT}{real-time}
\newacronym{rtt}{RTT}{Round Trip Time}
\newacronym{ru}{RU}{Radio Unit}
\newacronym{rw}{RW}{Receive Window}
\newacronym{rx}{RX}{Receiver}
\newacronym{s1ap}{S1AP}{S1 Application Protocol}
\newacronym{sa}{SA}{standalone}
\newacronym{sack}{SACK}{Selective Acknowledgment}
\newacronym{sap}{SAP}{Service Access Point}
\newacronym{sc2}{SC2}{Spectrum Collaboration Challenge}
\newacronym{scef}{SCEF}{Service Capability Exposure Function}
\newacronym{sch}{SCH}{Secondary Cell Handover}
\newacronym{scoot}{SCOOT}{Split Cycle Offset Optimization Technique}
\newacronym{sctp}{SCTP}{Stream Control Transmission Protocol}
\newacronym{sdap}{SDAP}{Service Data Adaptation Protocol}
\newacronym{sdk}{SDK}{Software Development Kit}
\newacronym{sdm}{SDM}{Space Division Multiplexing}
\newacronym{sdma}{SDMA}{Spatial Division Multiple Access}
\newacronym{sdn}{SDN}{Software-defined Networking}
\newacronym{sdr}{SDR}{Software-defined Radio}
\newacronym{sdu}{SDU}{Service Data Unit}
\newacronym{seba}{SEBA}{SDN-Enabled Broadband Access}
\newacronym{sgsn}{SGSN}{Serving GPRS Support Node}
\newacronym{sgw}{SGW}{Service Gateway}
\newacronym{si}{SI}{Study Item}
\newacronym{sib}{SIB}{Secondary Information Block}
\newacronym{sinr}{SINR}{Signal to Interference plus Noise Ratio}
\newacronym{sip}{SIP}{Session Initiation Protocol}
\newacronym{siso}{SISO}{Single Input, Single Output}
\newacronym{sla}{SLA}{Service Level Agreement}
\newacronym{sm}{SM}{Service Model}
\newacronym{smf}{SMF}{Session Management Function}
\newacronym{smo}{SMO}{Service Management and Orchestration}
\newacronym{sms}{SMS}{Short Message Service}
\newacronym{smsgmsc}{SMS-GMSC}{\gls{sms}-Gateway}
\newacronym{snr}{SNR}{Signal-to-Noise-Ratio}
\newacronym{son}{SON}{Self-Organizing Network}
\newacronym{sptcp}{SPTCP}{Single Path TCP}
\newacronym{sr}{SR}{Scheduling Request}
\newacronym{srb}{SRB}{Service Radio Bearer}
\newacronym{srn}{SRN}{Standard Radio Node}
\newacronym{srs}{SRS}{Sounding Reference Signal}
\newacronym{ss}{SS}{Synchronization Signal}
\newacronym{sss}{SSS}{Secondary Synchronization Signal}
\newacronym{st}{ST}{Spanning Tree}
\newacronym{svc}{SVC}{Scalable Video Coding}
\newacronym{tb}{TB}{Transport Block}
\newacronym{tcp}{TCP}{Transmission Control Protocol}
\newacronym{tdd}{TDD}{Time Division Duplexing}
\newacronym{tdm}{TDM}{Time Division Multiplexing}
\newacronym{tdma}{TDMA}{Time Division Multiple Access}
\newacronym{tfl}{TfL}{Transport for London}
\newacronym{tfrc}{TFRC}{TCP-Friendly Rate Control}
\newacronym{tft}{TFT}{Traffic Flow Template}
\newacronym{tgen}{TGEN}{Traffic Generator}
\newacronym{tip}{TIP}{Telecom Infra Project}
\newacronym{tm}{TM}{Transparent Mode}
\newacronym{to}{TO}{Telco Operator}
\newacronym{tr}{TR}{Technical Report}
\newacronym{trp}{TRP}{Transmitter Receiver Pair}
\newacronym{ts}{TS}{Technical Specification}
\newacronym{tti}{TTI}{Transmission Time Interval}
\newacronym{ttt}{TTT}{Time-to-Trigger}
\newacronym{tx}{TX}{Transmitter}
\newacronym{uas}{UAS}{Unmanned Aerial System}
\newacronym{uav}{UAV}{Unmanned Aerial Vehicle}
\newacronym{udm}{UDM}{Unified Data Management}
\newacronym{udp}{UDP}{User Datagram Protocol}
\newacronym{udr}{UDR}{Unified Data Repository}
\newacronym{ue}{UE}{User Equipment}
\newacronym{uhd}{UHD}{\gls{usrp} Hardware Driver}
\newacronym{ul}{UL}{Uplink}
\newacronym{um}{UM}{Unacknowledged Mode}
\newacronym{uml}{UML}{Unified Modeling Language}
\newacronym{upa}{UPA}{Uniform Planar Array}
\newacronym{upf}{UPF}{User Plane Function}
\newacronym{urllc}{URLLC}{Ultra Reliable and Low Latency Communications}
\newacronym{usa}{U.S.}{United States}
\newacronym{usim}{USIM}{Universal Subscriber Identity Module}
\newacronym{usrp}{USRP}{Universal Software Radio Peripheral}
\newacronym{utc}{UTC}{Urban Traffic Control}
\newacronym{vim}{VIM}{Virtualization Infrastructure Manager}
\newacronym{vm}{VM}{Virtual Machine}
\newacronym{vnf}{VNF}{Virtual Network Function}
\newacronym{volte}{VoLTE}{Voice over \gls{lte}}
\newacronym{voltha}{VOLTHA}{Virtual OLT HArdware Abstraction}
\newacronym{vr}{VR}{Virtual Reality}
\newacronym{vran}{vRAN}{Virtualized \gls{ran}}
\newacronym{vss}{VSS}{Video Streaming Server}
\newacronym{wbf}{WBF}{Wired Bias Function}
\newacronym{wf}{WF}{Waterfilling}
\newacronym{wg}{WG}{Working Group}
\newacronym{wlan}{WLAN}{Wireless Local Area Network}
\newacronym{osm}{OSM}{Open Source \gls{nfv} Management and Orchestration}
\newacronym{pnf}{PNF}{Physical Network Function}
\newacronym{drl}{DRL}{Deep Reinforcement Learning}
\newacronym{mtc}{MTC}{Machine-type Communications}
\newacronym{osc}{OSC}{O-RAN Software Community}
\newacronym{mns}{MnS}{Management Services}
\newacronym{ves}{VES}{\gls{vnf} Event Stream}
\newacronym{ei}{EI}{Enrichment Information}
\newacronym{fh}{FH}{Fronthaul}
\newacronym{fft}{FFT}{Fast Fourier Transform}
\newacronym{laa}{LAA}{Licensed-Assisted Access}
\newacronym{plfs}{PLFS}{Physical Layer Frequency Signals}
\newacronym{ptp}{PTP}{Precision Time Protocol}
\newacronym{cbrs}{CBRS}{Citizen Broadband Radio Service}
\newacronym{rnti}{RNTI}{Radio Network Temporary Identifier}
\newacronym{tbs}{TBS}{Transport Block Size}
\newacronym{ticc}{TICC}{Toeplitz Inverse Covariance-Based Clustering}
\newacronym{agv}{AGV}{Automated Guided Vehicle}
\newacronym{ar}{AR}{Augmented Reality}
\newacronym{gan}{GAN}{Generative Adversarial Network}
\newacronym{coreset}{CORESET}{Control Resource Set}
\newacronym{ks}{K-S}{Kolmogorov–Smirnov}
\newacronym{xai}{XAI}{EXplainable Artificial Intelligence}
\newacronym{rts}{RTS}{Rush-To-Sleep}

\begin{document}

\title{\framework: RU-Aware Energy Efficient Scheduler\\
}

\author{\IEEEauthorblockN{
Ravis Shirkhani\IEEEauthorrefmark{1},
Maxime Elkael\IEEEauthorrefmark{1},
Michele Polese\IEEEauthorrefmark{1},
Minhyun Kim\IEEEauthorrefmark{2},
Tommaso Melodia\IEEEauthorrefmark{1},
Salvatore D'Oro\IEEEauthorrefmark{1}}
\IEEEauthorblockA{
\IEEEauthorrefmark{1}Institute for Intelligent Networked Systems, Northeastern University, Boston, MA, U.S.A.\\
\IEEEauthorrefmark{2}Intelligent RAN SW Research Section, Electronics and Telecommunications Research Institute (ETRI), Daejeon, Korea\\
Email: \{shirkhani.r, m.elkael, m.polese, t.melodia, s.doro\}@northeastern.edu, minhyun.kim@etri.re.kr}

\thanks{This work was partially supported by the National Telecommunications and Information Administration (NTIA)'s Public Wireless Supply Chain Innovation Fund (PWSCIF) under Award No. 25-60-IF002 and Institute of Information \& communications Technology Planning \& Evaluation (IITP) grant funded by the Korea government (MSIT) (RS-2023-00225468, Development of RAN Intelligent Controller for O-RAN intelligence).}
}

\maketitle

\ifnumequal{\thepage}{1}{%
    \begin{tikzpicture}[remember picture,overlay]
        \node[draw,
        minimum width=0.3\paperwidth,
        align=center,
        font=\scriptsize,
        anchor=north
        ]
        at ($(current page.north)+(0,-15pt)$)
        {%
        This paper has been accepted for publication in the IEEE International Conference on Computer Communications (INFOCOM) 2027.};
    \end{tikzpicture}%
}{}

\vspace{-35pt}
\begin{abstract}

 Energy efficiency is a top priority for mobile operators, and within the \gls{ran}, the \gls{ru} dominates power consumption. Hence, \gls{qos}-preserving \gls{ru} energy minimization is a key lever for operators. Yet the achievable savings are \gls{ru}-specific. Across three commercial \glspl{ru}, the energy of activating a \gls{dl} slot relative to filling it with \glspl{prb} varies by more than 25 times. We present \framework, an \gls{ru}-aware, \gls{qos}-preserving energy efficient scheduling algorithm deployed as an O-RAN dApp. \framework is driven by an accurate, linear per-\gls{ru} power model obtained from an \gls{ota} profiler that characterizes \rus under live traffic within seconds. Using this model, we formulate a joint \gls{dl}/\gls{ul} scheduling problem, prove it NP-hard, and solve a relaxed version exactly in closed form within the compute time of a slot, while meeting the \gls{qos} of every deadline-feasible flow. In \gls{ota} experiments, \framework runs in less than 130 microseconds per slot and activates up to 34\% fewer \gls{dl} slots than a baseline energy-efficient scheduler while holding deadline violations below 0.7\%. Over a 24-hour operator trace, it decreases daily \gls{ru} energy by 3–14\%, creating idle intervals exploitable by \gls{ru} \gls{asm}.
 \end{abstract}


\glsunset{nr}

\section{Introduction} 

Energy efficiency is a top priority for operators and vendors, motivated by both sustainability commitments and cost reduction goals~\cite{gsma_mobile_economy_2025}. Energy accounts for more than 20\% of network \gls{opex}, and
with nearly 450{,}000 cell sites in the US alone~\cite{ctia_survey_2025}, even a modest 1\,W per-site reduction corresponds to almost 4\,GWh of aggregate savings, resulting in half a million dollars in electricity cost reduction~\cite{eia_electricity_2024}.
The \gls{ran} accounts for roughly 87\%
of total energy consumption~\cite{gsmai_going_green_2026}, and \glspl{ru} are the dominant contributor with up to 94\% of total consumed energy~\cite{i_energy-efficient_2020, oran_ngrg_green_2024}. Thus, minimizing \gls{ru} energy consumption without degrading service becomes imperative.

Toward this goal, both 3GPP and the O-RAN Alliance have identified candidate \gls{ru} energy saving mechanisms. 3GPP Release 18 defines a reference base-station energy consumption model together with a set of time-, frequency-, and spatial-domain saving techniques for \gls{nr}~\cite{3gpp38864}. The O-RAN Alliance extends these mechanisms to the O-RAN architecture, specifying how the \gls{du} can drive the \gls{ru} into one of four \gls{asm} at slot-level granularity~\cite{oran_wg7_nes}. Moreover, the O-RAN nGRG identifies AI-driven applications for \gls{asm}, traffic management, and resource allocation for energy efficiency~\cite{oran_ngrg_green_2024}.

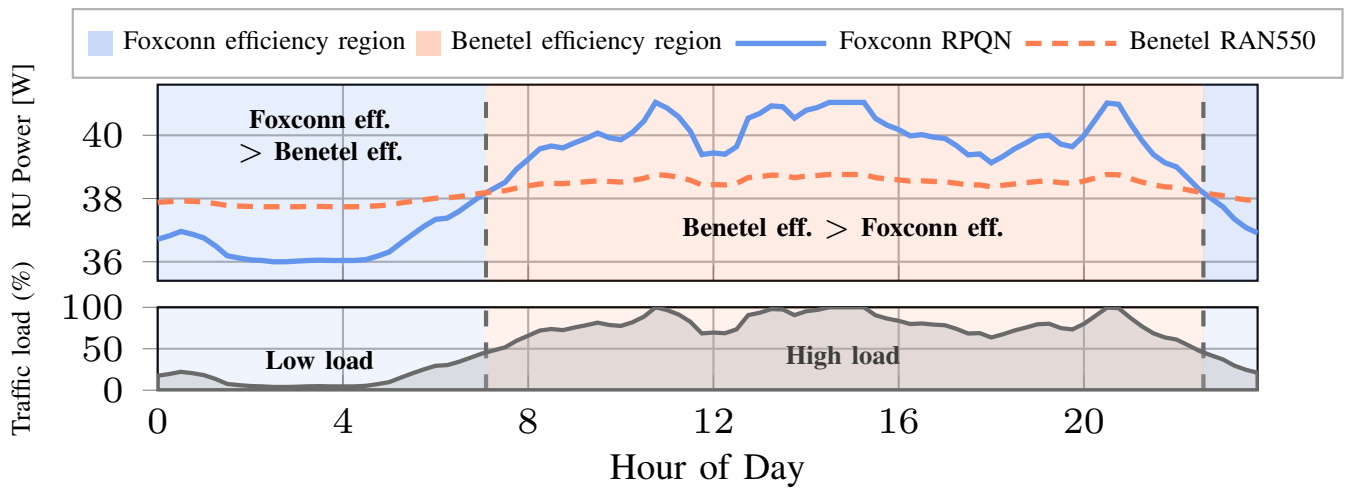
\begin{figure}[t!]
\vspace{-25pt}
  \centering
  \setlength{\fwidth}{\columnwidth}\setlength{\fheight}{0.65\columnwidth}
  \definecolor{cornflowerblue}{RGB}{100,149,237}
\definecolor{coral}{RGB}{255,127,80}
\definecolor{darkgray176}{RGB}{176,176,176}

\begin{tikzpicture}
\begin{groupplot}[group style={group size=1 by 2, vertical sep=5pt, x descriptions at=edge bottom}, width=\fwidth, tick align=outside, tick pos=left, grid style={darkgray176}, ymajorgrids, xmajorgrids, xlabel style={font=\scriptsize}, ylabel style={font=\tiny}, tick label style={font=\scriptsize}, xlabel shift=-3pt, ylabel shift=-2pt, every axis/.append style={font=\scriptsize}, xmin=0, xmax=23.75, xtick={0,4,8,12,16,20}]

\nextgroupplot[height=0.5\fheight, ylabel={RU Power [W]}, ylabel style={yshift=4pt, xshift=7pt}, ymin=35.4, ymax=41.6, legend style={font=\tiny
, at={(0.5,1.03)}, anchor=south, legend columns=4, draw=darkgray176, fill opacity=0.85, text opacity=1}]
\fill[cornflowerblue,opacity=0.10] (axis cs:0.0,35.4) rectangle (axis cs:7.09,41.6);
\fill[coral,opacity=0.10] (axis cs:7.09,35.4) rectangle (axis cs:22.58,41.6);

\fill[cornflowerblue,opacity=0.10] (axis cs:22.58,35.4) rectangle (axis cs:23.75,41.6);
\draw[darkgray176!60!black,dashed,line width=0.7pt] (axis cs:7.09,34.5) -- (axis cs:7.09,41.5);
\draw[darkgray176!60!black,dashed,line width=0.7pt] (axis cs:22.58,34.5) -- (axis cs:22.58,41.5);
\addlegendimage{area legend, fill=cornflowerblue, fill opacity=0.35, draw=none, legend image code/.code={\draw[fill=cornflowerblue, fill opacity=0.35, draw=none] (0cm,-0.08cm) rectangle (0.16cm,0.08cm);}}
\addlegendentry{Foxconn efficiency region}
\addlegendimage{area legend, fill=coral, fill opacity=0.35, draw=none, legend image code/.code={\draw[fill=coral, fill opacity=0.35, draw=none] (0cm,-0.08cm) rectangle (0.16cm,0.08cm);}}
\addlegendentry{Benetel efficiency region}

\fill[cornflowerblue,opacity=0.05] (axis cs:0.0,35.4) rectangle (axis cs:7.09,41.6);
\fill[coral,opacity=0.05] (axis cs:7.09,35.4) rectangle (axis cs:22.58,41.6);
\fill[cornflowerblue,opacity=0.1] (axis cs:22.58,35.4) rectangle (axis cs:23.75,41.6);
\draw[darkgray176!60!black,dashed,line width=0.7pt] (axis cs:7.09,34.5) -- (axis cs:7.09,41.5);
\draw[darkgray176!60!black,dashed,line width=0.7pt] (axis cs:22.58,34.5) -- (axis cs:22.58,41.5);
\addplot[color=cornflowerblue, line width=1pt] coordinates {(0.000,36.71) (0.250,36.82) (0.500,36.96) (0.750,36.87) (1.000,36.75) (1.250,36.5) (1.500,36.19) (1.750,36.12) (2.000,36.06) (2.250,36.04) (2.500,36) (2.750,36) (3.000,36.02) (3.250,36.04) (3.500,36.05) (3.750,36.04) (4.000,36.04) (4.250,36.04) (4.500,36.07) (4.750,36.18) (5.000,36.31) (5.250,36.59) (5.500,36.86) (5.750,37.12) (6.000,37.34) (6.250,37.38) (6.500,37.59) (6.750,37.85) (7.000,38.11) (7.250,38.31) (7.500,38.51) (7.750,38.93) (8.000,39.24) (8.250,39.57) (8.500,39.66) (8.750,39.6) (9.000,39.76) (9.250,39.9) (9.500,40.07) (9.750,39.92) (10.000,39.86) (10.250,40.09) (10.500,40.45) (10.750,41.04) (11.000,40.86) (11.250,40.58) (11.500,40.13) (11.750,39.39) (12.000,39.44) (12.250,39.4) (12.500,39.64) (12.750,40.54) (13.000,40.69) (13.250,40.93) (13.500,40.9) (13.750,40.54) (14.000,40.79) (14.250,40.88) (14.500,41.04) (14.750,41.04) (15.000,41.04) (15.250,41.04) (15.500,40.53) (15.750,40.32) (16.000,40.18) (16.250,39.98) (16.500,40.02) (16.750,39.94) (17.000,39.9) (17.250,39.67) (17.500,39.38) (17.750,39.41) (18.000,39.13) (18.250,39.33) (18.500,39.57) (18.750,39.76) (19.000,39.97) (19.250,40) (19.500,39.72) (19.750,39.64) (20.000,39.99) (20.250,40.5) (20.500,41.02) (20.750,40.98) (21.000,40.38) (21.250,39.84) (21.500,39.39) (21.750,39.13) (22.000,39) (22.250,38.64) (22.500,38.27) (22.750,38) (23.000,37.74) (23.250,37.35) (23.500,37.08) (23.750,36.91)};
\addlegendentry{Foxconn RPQN}
\addplot[color=coral, line width=1pt, densely dashed] coordinates {(0.000,37.88) (0.250,37.9) (0.500,37.93) (0.750,37.91) (1.000,37.89) (1.250,37.84) (1.500,37.78) (1.750,37.76) (2.000,37.75) (2.250,37.74) (2.500,37.74) (2.750,37.74) (3.000,37.74) (3.250,37.75) (3.500,37.75) (3.750,37.74) (4.000,37.74) (4.250,37.74) (4.500,37.75) (4.750,37.77) (5.000,37.8) (5.250,37.86) (5.500,37.91) (5.750,37.96) (6.000,38.01) (6.250,38.02) (6.500,38.06) (6.750,38.11) (7.000,38.17) (7.250,38.21) (7.500,38.25) (7.750,38.33) (8.000,38.4) (8.250,38.46) (8.500,38.48) (8.750,38.47) (9.000,38.5) (9.250,38.53) (9.500,38.56) (9.750,38.54) (10.000,38.52) (10.250,38.57) (10.500,38.64) (10.750,38.76) (11.000,38.73) (11.250,38.67) (11.500,38.58) (11.750,38.43) (12.000,38.44) (12.250,38.43) (12.500,38.48) (12.750,38.66) (13.000,38.69) (13.250,38.74) (13.500,38.73) (13.750,38.66) (14.000,38.71) (14.250,38.73) (14.500,38.76) (14.750,38.76) (15.000,38.76) (15.250,38.76) (15.500,38.66) (15.750,38.62) (16.000,38.59) (16.250,38.55) (16.500,38.56) (16.750,38.54) (17.000,38.53) (17.250,38.48) (17.500,38.43) (17.750,38.43) (18.000,38.37) (18.250,38.42) (18.500,38.46) (18.750,38.5) (19.000,38.54) (19.250,38.55) (19.500,38.5) (19.750,38.48) (20.000,38.55) (20.250,38.65) (20.500,38.76) (20.750,38.75) (21.000,38.63) (21.250,38.52) (21.500,38.43) (21.750,38.37) (22.000,38.35) (22.250,38.27) (22.500,38.2) (22.750,38.14) (23.000,38.09) (23.250,38.01) (23.500,37.96) (23.750,37.92)};
\addlegendentry{Benetel RAN550}
\node[anchor=north, font=\tiny\bfseries, align=center, text width=1.4cm, text=black] at (axis cs:3.5,41.4) {Foxconn eff.\ $>$ Benetel eff.};
\node[anchor=north, font=\tiny\bfseries, align=center, text=black] at (axis cs:14.8,38) {Benetel eff.\ $>$ Foxconn eff.};

\nextgroupplot[height=0.37\fheight, xlabel={Hour of Day}, ylabel={Traffic load (\%)}, ylabel style={align=center,font=\tiny}, ymin=0, ymax=100, ytick={0,50,100}]
\fill[cornflowerblue,opacity=0.10] (axis cs:0.0,0) rectangle (axis cs:7.09,110);
\fill[coral,opacity=0.10] (axis cs:7.09,0) rectangle (axis cs:22.58,110);
\fill[cornflowerblue,opacity=0.10] (axis cs:22.58,0) rectangle (axis cs:23.75,110);
\draw[darkgray176!60!black,dashed,line width=0.8pt] (axis cs:7.09,0) -- (axis cs:7.09,100);
\draw[darkgray176!60!black,dashed,line width=0.8pt] (axis cs:22.58,0) -- (axis cs:22.58,100);
\node[anchor=south, font=\tiny\bfseries, text=black] at (axis cs:3.5,3) {Low load};
\node[anchor=south, font=\tiny\bfseries, text=black] at (axis cs:14.8,3) {High load};

\addplot[draw=darkgray176!60!black, fill=darkgray176, fill opacity=0.35, line width=0.8pt] coordinates {(0.000,17.45) (0.250,19.56) (0.500,22.17) (0.750,20.55) (1.000,18.19) (1.250,13.54) (1.500,7.597) (1.750,6.16) (2.000,5.066) (2.250,4.636) (2.500,3.958) (2.750,3.891) (3.000,4.206) (3.250,4.709) (3.500,4.908) (3.750,4.654) (4.000,4.585) (4.250,4.617) (4.500,5.337) (4.750,7.387) (5.000,9.801) (5.250,15.21) (5.500,20.41) (5.750,25.21) (6.000,29.47) (6.250,30.28) (6.500,34.22) (6.750,39.15) (7.000,44.21) (7.250,47.97) (7.500,51.72) (7.750,59.72) (8.000,65.75) (8.250,71.93) (8.500,73.79) (8.750,72.48) (9.000,75.65) (9.250,78.39) (9.500,81.46) (9.750,78.66) (10.000,77.54) (10.250,81.92) (10.500,88.71) (10.750,100) (11.000,96.61) (11.250,91.29) (11.500,82.61) (11.750,68.51) (12.000,69.51) (12.250,68.72) (12.500,73.42) (12.750,90.56) (13.000,93.42) (13.250,97.89) (13.500,97.36) (13.750,90.56) (14.000,95.22) (14.250,96.91) (14.500,100) (14.750,100) (15.000,100) (15.250,100) (15.500,90.38) (15.750,86.38) (16.000,83.7) (16.250,79.84) (16.500,80.53) (16.750,79.15) (17.000,78.33) (17.250,73.94) (17.500,68.39) (17.750,68.86) (18.000,63.6) (18.250,67.44) (18.500,72.05) (18.750,75.61) (19.000,79.58) (19.250,80.16) (19.500,74.95) (19.750,73.31) (20.000,80.01) (20.250,89.73) (20.500,99.65) (20.750,98.94) (21.000,87.41) (21.250,77.17) (21.500,68.63) (21.750,63.63) (22.000,61.09) (22.250,54.3) (22.500,47.24) (22.750,42.02) (23.000,37.18) (23.250,29.62) (23.500,24.58) (23.750,21.17)} \closedcycle;
\end{groupplot}
\end{tikzpicture}
  \vspace{-20pt}
  \caption{Power consumption of different \glspl{ru} under the same scheduling policy.}
  \label{fig:ru_aware}
    \vspace{-23pt}
\end{figure}
Despite this progress, these mechanisms neglect three important empirical observations about commercial \glspl{ru}: (i)
the power consumed by an \gls{ru} depends on \gls{dl} and \gls{ul} scheduling decisions; (ii) this scheduling-to-energy relationship is strongly \gls{ru} specific; and (iii) \dwl and \upl are coupled.
As we will show in this paper, each activated slot incurs a large, fixed base cost and a smaller, incremental cost that grows with the number of scheduled \glspl{prb}. Hence, to be effective, slot consolidation becomes crucial, meaning that \gls{asm} controllers need to operate in concert with the scheduler and shape scheduling decisions based on current load.
Moreover, Fig.~\ref{fig:ru_aware} shows that two commercial \glspl{ru} (Foxconn, Benetel) not only differ substantially in power consumption when serving the same traffic~\cite{perez2023millisecond} under the same scheduling policy, but also each \ru's power varies significantly with traffic intensity and scheduling decisions.
As we will discuss in Sec.~\ref{sec:modeling}, the Benetel radio has a smaller dynamic range and consumes more even under low load, while the Foxconn one has a larger dynamic range and consumes more only under high-load conditions. Therefore, the same scheduling decision has a different impact on the total power consumption.
This shows that the \ru, scheduler and power consumption are coupled. The scheduler must thus be aware of the \gls{ru}'s power consumption, so that it can actively shape traffic to create the idle intervals that \gls{asm} leverage and reduce power consumption. 
Finally, \gls{dl} and \gls{ul} are coupled through control channels. That is, to notify a \ue about an \upl grant, a \dwl transmission is required, and vice versa. Therefore, schedulers that consolidate only \gls{dl} (or \upl) traffic cannot reach optimal energy efficiency.

Motivated by these observations, we present \framework, an \gls{ru}-Aware Energy-Efficient Scheduler.
\framework leverages \gls{ru}-specific power models to make joint \gls{dl}/\gls{ul} scheduling decisions and choose slot activations and \gls{prb} allocations so that power consumption of the \gls{ru} is minimized, subject to per-flow \gls{qos} constraints. 
To operate within the \gls{mac} slot budget, \framework runs in closed form each slot and is deployed at the \gls{du} as an O-RAN dApp.

\textbf{Contributions.} (\textbf{C1}) We measure power consumption of commercial \glspl{ru} from three vendors and fit per-\ru linear power models with $R^2>0.96$. (\textbf{C2}) We formulate joint \gls{dl}/\gls{ul} energy-efficient scheduling with per-flow \gls{qos}, prove it NP-hard, and derive a closed-form real-time solution to a principled relaxation, from which we derive two algorithms for the full problem, including an approximation algorithm. (\textbf{C3}) We design an online profiler that learns the model while the \ru serves traffic. (\textbf{C4}) We prototype \framework as an O-RAN dApp with a per-slot compute time of $130$\,\textmu s, and demonstrate up to $34\%$ fewer active \gls{dl} slots than the energy-efficient baseline in \gls{ota} experiments, along with $3$--$14\%$ daily energy savings on traffic traces from a commercial, public network.

\section{Related work}
\label{sec:related-works}

A combined ML and closed-form model~\cite{piovesan_machine_2022} characterizes \gls{gnb} power consumption under carrier and symbol shutdown, and a data-driven study on real networks~\cite{vallero_new_2025} finds power to be linear in load and predictable via a linear regressor. Per-component \ru models are built in~\cite{usman_power_2025} to quantify savings at each \gls{asm} level, and in~\cite{li_energy_2025} by profiling multiple \rus. We also adopt an additive, linear, per-\gls{ru} model, but parameterize it by the cost of active slots and \glspl{prb} so that a scheduler can use it directly.

Sleep modes have been the primary lever for radio energy savings~\cite{salahdine_survey_2021}, with approaches that force long deep-sleep periods via a flexible duty cycle~\cite{parzysz_drastic_2018} or tune \gls{asm} depth under delay constraints~\cite{renga_trading_2023, salem_traffic-aware_2019}, all driven by aggregate load with no per-flow \gls{qos} guarantee. In O-RAN, the Kairos xApp~\cite{salvat_lozano_kairos_2025} controls \gls{asm} via a contextual bandit while preserving per-slice \gls{qos}, EExApp~\cite{lu_eexapp_2026} jointly learns sleep and slicing with graph-attention RL, \cite{jeon_energy-saving_2025} steers traffic and controls sleep with a DQN, and~\cite{bordin_design_2024} switches RF frontends with DRL. These learned controllers run at Near-RT or slower timescales and require sleep-capable radio hardware and training data.

Among energy-aware schedulers, \cite{lahoud_energy-efficient_2016} jointly optimizes scheduling and transmit power for energy efficiency in multi-cell \gls{dl} networks, and~\cite{hammad_qos-aware_2018} combines \gls{ue} energy efficiency with per-class packet delay in a predictive LTE \gls{dl} scheduler. Closest to ours, \cite{peschiera_optimizing_2026} uses a measured per-\gls{gnb} power model to select active slots, antennas, and transmit power for a target rate. These works are \gls{dl}-only and either target \ue-side consumption or ignore per-flow deadlines at slot granularity, whereas \framework jointly schedules \gls{dl} and \gls{ul} and enforces every flow's deadline at the \gls{mac}.

Each of the mentioned works covers only part of the problem.
Existing power models are rigorous but lack the per-\ru granularity which the real-time scheduling loop could leverage. Therefore, sleep-based controllers typically run at the slower \gls{ric} control loops.
In contrast, \framework is, to our knowledge, the first real-time, \gls{qos}-preserving, energy-efficient scheduler to close this gap.

\section{Modeling of \ru Power Consumption}
\label{sec:modeling}

Fig.~\ref{fig:ru_aware} shows that the power consumption of different \rus can significantly differ even under the same load and scheduling policy. The goal of this section is to characterize each \ru and extract an accurate power model that can be used to make energy-efficient scheduling decisions.

\textbf{Measurement approach.}~We use \emph{phy-test} of \gls{oai} to programmatically control the number $N_{DL}$ of activated \gls{dl} slots and the total number $N_{PRB}$ of \glspl{prb}. At each iteration, we pick a 2-tuple $(N_{DL},N_{PRB})$ and collect power over a $60$--$120$\,s window with a Yocto-Watt meter ($60$\,ms resolution)~\cite{yoctowatt_manual, tenoran}. We repeat this for three \glspl{ru} (Foxconn RPQN, VVDN Indoor LPRU, and Benetel RAN550) and all $(N_{DL},N_{PRB})$ combinations.\footnote{Power traces: \url{github.com/wineslab/RAvEES-RU-Power-Data}.}
\rus of the same vendor and model share nearly identical power, though their fitted coefficients drift slightly with firmware and temperature. This section focuses on a
general offline model, while Sec.~\ref{sec:online-modeling} proposes an online fine-tuning procedure that tracks such drift.

\begin{figure}[t]
  \centering
  \setlength{\fwidth}{\columnwidth}\setlength{\fheight}{0.4\columnwidth}
  \begin{subfigure}{\columnwidth}\centering
    \definecolor{darkgray176}{RGB}{176,176,176}
\pgfplotsset{colormap={cw}{rgb255=(59,76,192) rgb255=(111,146,243) rgb255=(170,199,253) rgb255=(221,220,220) rgb255=(247,184,156) rgb255=(231,116,91) rgb255=(180,4,38)}}
\definecolor{cwv000}{RGB}{59,76,192}
\definecolor{cwv017}{RGB}{111,146,243}
\definecolor{cwv033}{RGB}{170,199,253}
\definecolor{cwv050}{RGB}{221,220,220}
\definecolor{cwv067}{RGB}{247,184,156}
\definecolor{cwv083}{RGB}{231,116,91}
\definecolor{cwv100}{RGB}{180,4,38}
\begin{tikzpicture}
\begin{groupplot}[group style={group size=3 by 1, horizontal sep=9pt, ylabels at=edge left, yticklabels at=edge left}, width=0.4\fwidth, height=0.9\fheight, tick align=outside, tick pos=left, grid style={darkgray176}, ymajorgrids, xlabel style={font=\scriptsize}, ylabel style={font=\scriptsize}, tick label style={font=\scriptsize}, xlabel shift=-3pt, ylabel shift=-3pt, ymin=32, ymax=45, xmin=0, xmax=2000, xtick={0,1000, 1911}, scaled x ticks=false, xticklabel style={/pgf/number format/1000 sep=}, colormap name=cw, point meta min=1, point meta max=7]
\nextgroupplot[ylabel={RU Power [W]}]
\node[anchor=south east, font=\tiny\bfseries, align=right, inner sep=2pt] at (rel axis cs:0.97,0.04) {VVDN};
\addplot[scatter, only marks, scatter src=explicit, mark=*, mark size=1pt, opacity=0.55] coordinates {(5,36.435) [1] (10,36.753) [2] (10,36.614) [2] (15,37.047) [3] (10,36.612) [2] (20,37.385) [4] (10,36.585) [2] (25,37.667) [5] (10,36.576) [2] (15,37.017) [3] (30,38.04) [6] (35,38.321) [7] (25,36.529) [1] (50,37) [2] (50,36.954) [2] (75,37.429) [3] (50,36.995) [2] (100,37.923) [4] (50,36.844) [2] (125,38.355) [5] (50,36.927) [2] (75,37.398) [3] (150,38.857) [6] (175,39.296) [7] (75,36.659) [1] (150,37.323) [2] (150,37.208) [2] (225,37.976) [3] (150,37.217) [2] (300,38.678) [4] (150,37.197) [2] (375,39.325) [5] (150,37.287) [2] (225,37.951) [3] (450,40.031) [6] (525,40.718) [7] (125,36.756) [1] (250,37.506) [2] (250,37.429) [2] (375,38.266) [3] (250,37.42) [2] (500,39.081) [4] (250,37.4) [2] (625,39.864) [5] (250,37.433) [2] (375,38.228) [3] (750,40.663) [6] (875,41.482) [7] (175,36.86) [1] (350,37.73) [2] (350,37.574) [2] (525,38.589) [3] (350,37.57) [2] (700,39.51) [4] (350,37.527) [2] (875,40.375) [5] (350,37.57) [2] (525,38.541) [3] (1050,41.299) [6] (1225,42.243) [7] (225,37.032) [1] (450,38.04) [2] (450,37.86) [2] (675,39.05) [3] (450,37.867) [2] (900,40.072) [4] (450,37.839) [2] (1125,41.097) [5] (450,37.898) [2] (675,38.922) [3] (1350,42.113) [6] (1575,43.14) [7] (273,37.072) [1] (546,38.068) [2] (546,37.906) [2] (819,39.169) [3] (546,37.876) [2] (1092,40.337) [4] (546,37.818) [2] (1365,41.437) [5] (546,37.929) [2] (819,39.287) [3] (1638,42.634) [6] (1911,43.795) [7]};
\addplot[color=cwv000, line width=0.7pt, forget plot] coordinates {(0,36.302) (273.0,37.029)};
\addplot[color=cwv017, line width=0.7pt, forget plot] coordinates {(0,36.731) (546.0,38.185)};
\addplot[color=cwv033, line width=0.7pt, forget plot] coordinates {(0,37.161) (819.0,39.342)};
\addplot[color=cwv050, line width=0.7pt, forget plot] coordinates {(0,37.590) (1092.0,40.499)};
\addplot[color=cwv067, line width=0.7pt, forget plot] coordinates {(0,38.020) (1365.0,41.655)};
\addplot[color=cwv083, line width=0.7pt, forget plot] coordinates {(0,38.449) (1638.0,42.812)};
\addplot[color=cwv100, line width=0.7pt, forget plot] coordinates {(0,38.879) (1911.0,43.969)};
\nextgroupplot[ytick style={draw=none}]
\node[anchor=south east, font=\tiny\bfseries, align=right, inner sep=2pt] at (rel axis cs:0.97,0.04) {Benetel};
\addplot[scatter, only marks, scatter src=explicit, mark=*, mark size=1pt, opacity=0.55] coordinates {(5,32.982) [1] (10,33.944) [2] (10,33.684) [2] (15,34.533) [3] (10,33.575) [2] (20,35.364) [4] (10,33.636) [2] (25,36.475) [5] (15,34.517) [3] (30,36.768) [6] (35,38.089) [7] (25,32.926) [1] (50,34.057) [2] (75,34.524) [3] (100,35.478) [4] (50,33.709) [2] (125,36.317) [5] (50,33.615) [2] (150,37.003) [6] (75,33.198) [1] (150,33.95) [2] (150,34.067) [2] (225,34.867) [3] (150,34.093) [2] (300,35.77) [4] (150,34.012) [2] (375,36.637) [5] (150,34.129) [2] (225,34.717) [3] (450,37.533) [6] (525,38.339) [7] (125,33.223) [1] (250,34.021) [2] (250,34.235) [2] (375,35.053) [3] (625,36.885) [5] (250,34.176) [2] (375,35.071) [3] (750,37.973) [6] (875,38.95) [7] (350,34.032) [2] (350,33.798) [2] (525,34.902) [3] (700,36.049) [4] (350,34.131) [2] (875,37.04) [5] (350,34.249) [2] (525,35.174) [3] (1050,38.159) [6] (1225,39.176) [7] (225,33.147) [1] (450,34.345) [2] (675,35.492) [3] (450,34.383) [2] (900,36.611) [4] (450,34.397) [2] (1125,37.73) [5] (450,34.213) [2] (675,35.773) [3] (1350,38.974) [6] (1575,40.044) [7] (273,33.451) [1] (546,34.333) [2] (546,34.463) [2] (819,35.711) [3] (546,34.458) [2] (1092,36.921) [4] (1365,38.129) [5] (546,34.32) [2] (819,35.974) [3] (1638,39.479) [6] (1911,40.685) [7]};
\addplot[color=cwv000, line width=0.7pt, forget plot] coordinates {(0,32.915) (273.0,33.308)};
\addplot[color=cwv017, line width=0.7pt, forget plot] coordinates {(0,33.712) (546.0,34.497)};
\addplot[color=cwv033, line width=0.7pt, forget plot] coordinates {(0,34.508) (819.0,35.687)};
\addplot[color=cwv050, line width=0.7pt, forget plot] coordinates {(0,35.305) (1092.0,36.876)};
\addplot[color=cwv067, line width=0.7pt, forget plot] coordinates {(0,36.101) (1365.0,38.066)};
\addplot[color=cwv083, line width=0.7pt, forget plot] coordinates {(0,36.898) (1638.0,39.255)};
\addplot[color=cwv100, line width=0.7pt, forget plot] coordinates {(0,37.695) (1911.0,40.444)};
\nextgroupplot[ytick style={draw=none}, colorbar,
  colorbar style={
    width=6pt,
    at={(parent axis.right of east)}, xshift=-14pt, anchor=west,
    ylabel={Active DL Slots $N_{DL}$},
    ytick={1,...,7},
    ylabel style={font=\tiny},
    yticklabel style={font=\scriptsize},
    tick align=inside,
    tick pos=right,
    major tick length=6pt,
    ytick style={black}
  }]
\node[anchor=south east, font=\tiny\bfseries, align=right, inner sep=2pt] at (rel axis cs:0.97,0.04) {Foxconn};
\addplot[scatter, only marks, scatter src=explicit, mark=*, mark size=1pt, opacity=0.55] coordinates {(5,39.813) [1] (10,40.387) [2] (10,40.326) [2] (15,41.088) [3] (10,40.317) [2] (20,41.671) [4] (10,40.632) [2] (25,42.519) [5] (10,40.305) [2] (15,40.876) [3] (30,43.113) [6] (25,40.277) [1] (50,41.064) [2] (50,40.508) [2] (75,41.799) [3] (50,41.126) [2] (100,42.498) [4] (50,41.104) [2] (125,43.08) [5] (50,40.789) [2] (75,41.576) [3] (150,43.738) [6] (75,39.983) [1] (150,40.753) [2] (150,40.879) [2] (225,41.579) [3] (150,40.815) [2] (300,42.061) [4] (150,40.815) [2] (375,42.963) [5] (150,40.518) [2] (225,41.296) [3] (450,43.313) [6] (125,39.886) [1] (250,40.784) [2] (250,40.728) [2] (375,41.554) [3] (250,40.713) [2] (500,42.36) [4] (250,40.736) [2] (625,43.072) [5] (250,40.345) [2] (375,41.243) [3] (750,43.55) [6] (175,39.861) [1] (350,40.714) [2] (350,40.645) [2] (525,41.484) [3] (350,40.682) [2] (700,42.359) [4] (350,40.657) [2] (875,43.06) [5] (350,40.401) [2] (525,41.343) [3] (1050,43.536) [6] (225,40.154) [1] (450,40.802) [2] (450,40.752) [2] (675,41.755) [3] (450,40.868) [2] (900,42.575) [4] (450,40.974) [2] (1125,43.449) [5] (450,40.559) [2] (675,41.604) [3] (1350,43.971) [6] (273,40.099) [1] (546,40.921) [2] (546,40.931) [2] (819,41.858) [3] (546,40.923) [2] (1092,42.707) [4] (546,40.943) [2] (1365,43.564) [5] (546,40.569) [2] (819,41.608) [3] (1638,43.836) [6]};
\addplot[color=cwv000, line width=0.7pt, forget plot] coordinates {(0,39.929) (273.0,40.055)};
\addplot[color=cwv017, line width=0.7pt, forget plot] coordinates {(0,40.614) (546.0,40.868)};
\addplot[color=cwv033, line width=0.7pt, forget plot] coordinates {(0,41.300) (819.0,41.680)};
\addplot[color=cwv050, line width=0.7pt, forget plot] coordinates {(0,41.986) (1092.0,42.493)};
\addplot[color=cwv067, line width=0.7pt, forget plot] coordinates {(0,42.671) (1365.0,43.305)};
\addplot[color=cwv083, line width=0.7pt, forget plot] coordinates {(0,43.357) (1638.0,44.117)};
\end{groupplot}
\path (group c1r1.outer south west) -- (group c3r1.outer south east) node[midway, below=-2pt, font=\scriptsize] {$N_{\mathrm{PRB}}$ total (PRB/slot $\times\,N_{DL}$)};
\end{tikzpicture}
    \vspace{-5pt}
    \caption{Power vs.\ total \glspl{prb}, per-$N_{DL}$ fit lines}
    \label{fig:power_prb}
  \end{subfigure}
  \begin{subfigure}{\columnwidth}\centering
    \definecolor{darkgray176}{RGB}{176,176,176}
\pgfplotsset{colormap={cw}{rgb255=(59,76,192) rgb255=(111,146,243) rgb255=(170,199,253) rgb255=(221,220,220) rgb255=(247,184,156) rgb255=(231,116,91) rgb255=(180,4,38)}}
\definecolor{cws000}{RGB}{59,76,192}
\definecolor{cws007}{RGB}{82,107,214}
\definecolor{cws026}{RGB}{144,176,248}
\definecolor{cws045}{RGB}{205,213,230}
\definecolor{cws063}{RGB}{241,190,168}
\definecolor{cws082}{RGB}{232,121,95}
\definecolor{cws100}{RGB}{180,4,38}
\begin{tikzpicture}
\begin{groupplot}[group style={group size=3 by 1, horizontal sep=10pt, ylabels at=edge left, yticklabels at=edge left}, width=0.4\fwidth, height=0.9\fheight, tick align=outside, tick pos=left, grid style={darkgray176}, ymajorgrids, xlabel style={font=\scriptsize}, ylabel style={font=\scriptsize}, tick label style={font=\scriptsize}, xlabel shift=-3pt, ylabel shift=-3pt, ymin=32, ymax=45, xmin=1, xmax=7, xtick={1,2,3,4,5,6,7}, colormap name=cw, point meta min=5, point meta max=273]
\nextgroupplot[ylabel={RU Power [W]}]
\node[anchor=south east, font=\tiny\bfseries, align=right, inner sep=2pt] at (rel axis cs:0.97,0.04) {VVDN};
\addplot[scatter, only marks, scatter src=explicit, mark=*, mark size=1pt, opacity=0.55] coordinates {(1,36.435) [5] (2,36.753) [5] (2,36.614) [5] (3,37.047) [5] (2,36.612) [5] (4,37.385) [5] (2,36.585) [5] (5,37.667) [5] (2,36.576) [5] (3,37.017) [5] (6,38.04) [5] (7,38.321) [5] (1,36.529) [25] (2,37) [25] (2,36.954) [25] (3,37.429) [25] (2,36.995) [25] (4,37.923) [25] (2,36.844) [25] (5,38.355) [25] (2,36.927) [25] (3,37.398) [25] (6,38.857) [25] (7,39.296) [25] (1,36.659) [75] (2,37.323) [75] (2,37.208) [75] (3,37.976) [75] (2,37.217) [75] (4,38.678) [75] (2,37.197) [75] (5,39.325) [75] (2,37.287) [75] (3,37.951) [75] (6,40.031) [75] (7,40.718) [75] (1,36.756) [125] (2,37.506) [125] (2,37.429) [125] (3,38.266) [125] (2,37.42) [125] (4,39.081) [125] (2,37.4) [125] (5,39.864) [125] (2,37.433) [125] (3,38.228) [125] (6,40.663) [125] (7,41.482) [125] (1,36.86) [175] (2,37.73) [175] (2,37.574) [175] (3,38.589) [175] (2,37.57) [175] (4,39.51) [175] (2,37.527) [175] (5,40.375) [175] (2,37.57) [175] (3,38.541) [175] (6,41.299) [175] (7,42.243) [175] (1,37.032) [225] (2,38.04) [225] (2,37.86) [225] (3,39.05) [225] (2,37.867) [225] (4,40.072) [225] (2,37.839) [225] (5,41.097) [225] (2,37.898) [225] (3,38.922) [225] (6,42.113) [225] (7,43.14) [225] (1,37.072) [273] (2,38.068) [273] (2,37.906) [273] (3,39.169) [273] (2,37.876) [273] (4,40.337) [273] (2,37.818) [273] (5,41.437) [273] (2,37.929) [273] (3,39.287) [273] (6,42.634) [273] (7,43.795) [273]};
\addplot[color=cws000, line width=0.7pt, forget plot] coordinates {(1,36.315) (7,38.972)};
\addplot[color=cws007, line width=0.7pt, forget plot] coordinates {(1,36.368) (7,39.345)};
\addplot[color=cws026, line width=0.7pt, forget plot] coordinates {(1,36.501) (7,40.277)};
\addplot[color=cws045, line width=0.7pt, forget plot] coordinates {(1,36.634) (7,41.209)};
\addplot[color=cws063, line width=0.7pt, forget plot] coordinates {(1,36.768) (7,42.141)};
\addplot[color=cws082, line width=0.7pt, forget plot] coordinates {(1,36.901) (7,43.074)};
\addplot[color=cws100, line width=0.7pt, forget plot] coordinates {(1,37.029) (7,43.969)};
\nextgroupplot[ytick style={draw=none}]
\node[anchor=south east, font=\tiny\bfseries, align=right, inner sep=2pt] at (rel axis cs:0.97,0.04) {Benetel};
\addplot[scatter, only marks, scatter src=explicit, mark=*, mark size=1pt, opacity=0.55] coordinates {(1,32.982) [5] (2,33.944) [5] (2,33.684) [5] (3,34.533) [5] (2,33.575) [5] (4,35.364) [5] (2,33.636) [5] (5,36.475) [5] (3,34.517) [5] (6,36.768) [5] (7,38.089) [5] (1,32.926) [25] (2,34.057) [25] (3,34.524) [25] (4,35.478) [25] (2,33.709) [25] (5,36.317) [25] (2,33.615) [25] (6,37.003) [25] (1,33.198) [75] (2,33.95) [75] (2,34.067) [75] (3,34.867) [75] (2,34.093) [75] (4,35.77) [75] (2,34.012) [75] (5,36.637) [75] (2,34.129) [75] (3,34.717) [75] (6,37.533) [75] (7,38.339) [75] (1,33.223) [125] (2,34.021) [125] (2,34.235) [125] (3,35.053) [125] (5,36.885) [125] (2,34.176) [125] (3,35.071) [125] (6,37.973) [125] (7,38.95) [125] (2,34.032) [175] (2,33.798) [175] (3,34.902) [175] (4,36.049) [175] (2,34.131) [175] (5,37.04) [175] (2,34.249) [175] (3,35.174) [175] (6,38.159) [175] (7,39.176) [175] (1,33.147) [225] (2,34.345) [225] (3,35.492) [225] (2,34.383) [225] (4,36.611) [225] (2,34.397) [225] (5,37.73) [225] (2,34.213) [225] (3,35.773) [225] (6,38.974) [225] (7,40.044) [225] (1,33.451) [273] (2,34.333) [273] (2,34.463) [273] (3,35.711) [273] (2,34.458) [273] (4,36.921) [273] (5,38.129) [273] (2,34.32) [273] (3,35.974) [273] (6,39.479) [273] (7,40.685) [273]};
\addplot[color=cws000, line width=0.7pt, forget plot] coordinates {(1,32.922) (7,37.745)};
\addplot[color=cws007, line width=0.7pt, forget plot] coordinates {(1,32.951) (6,37.114)};
\addplot[color=cws026, line width=0.7pt, forget plot] coordinates {(1,33.023) (7,38.450)};
\addplot[color=cws045, line width=0.7pt, forget plot] coordinates {(1,33.095) (7,38.954)};
\addplot[color=cws063, line width=0.7pt, forget plot] coordinates {(1,33.167) (7,39.457)};
\addplot[color=cws082, line width=0.7pt, forget plot] coordinates {(1,33.239) (7,39.961)};
\addplot[color=cws100, line width=0.7pt, forget plot] coordinates {(1,33.308) (7,40.444)};
\nextgroupplot[ytick style={draw=none}, colorbar,
  colorbar style={
    width=6pt,
    at={(parent axis.right of east)}, xshift=-9pt, anchor=west,
    ylabel={PRBs per Slot},
    ylabel style={font=\tiny},
    yticklabel style={font=\scriptsize},
    tick align=inside,
    tick pos=right,
    major tick length=6pt,
    ytick style={black}
  }, xtick={1,2,3,4,5,6}, xmax=6]
\node[anchor=south east, font=\tiny\bfseries, align=right, inner sep=2pt] at (rel axis cs:0.97,0.04){Foxconn};
\addplot[scatter, only marks, scatter src=explicit, mark=*, mark size=1pt, opacity=0.55] coordinates {(1,39.813) [5] (2,40.387) [5] (2,40.326) [5] (3,41.088) [5] (2,40.317) [5] (4,41.671) [5] (2,40.632) [5] (5,42.519) [5] (2,40.305) [5] (3,40.876) [5] (6,43.113) [5] (1,40.277) [25] (2,41.064) [25] (2,40.508) [25] (3,41.799) [25] (2,41.126) [25] (4,42.498) [25] (2,41.104) [25] (5,43.08) [25] (2,40.789) [25] (3,41.576) [25] (6,43.738) [25] (1,39.983) [75] (2,40.753) [75] (2,40.879) [75] (3,41.579) [75] (2,40.815) [75] (4,42.061) [75] (2,40.815) [75] (5,42.963) [75] (2,40.518) [75] (3,41.296) [75] (6,43.313) [75] (1,39.886) [125] (2,40.784) [125] (2,40.728) [125] (3,41.554) [125] (2,40.713) [125] (4,42.36) [125] (2,40.736) [125] (5,43.072) [125] (2,40.345) [125] (3,41.243) [125] (6,43.55) [125] (1,39.861) [175] (2,40.714) [175] (2,40.645) [175] (3,41.484) [175] (2,40.682) [175] (4,42.359) [175] (2,40.657) [175] (5,43.06) [175] (2,40.401) [175] (3,41.343) [175] (6,43.536) [175] (1,40.154) [225] (2,40.802) [225] (2,40.752) [225] (3,41.755) [225] (2,40.868) [225] (4,42.575) [225] (2,40.974) [225] (5,43.449) [225] (2,40.559) [225] (3,41.604) [225] (6,43.971) [225] (1,40.099) [273] (2,40.921) [273] (2,40.931) [273] (3,41.858) [273] (2,40.923) [273] (4,42.707) [273] (2,40.943) [273] (5,43.564) [273] (2,40.569) [273] (3,41.608) [273] (6,43.836) [273]};
\addplot[color=cws000, line width=0.7pt, forget plot] coordinates {(1,39.931) (6,43.371)};
\addplot[color=cws007, line width=0.7pt, forget plot] coordinates {(1,39.940) (6,43.427)};
\addplot[color=cws026, line width=0.7pt, forget plot] coordinates {(1,39.963) (6,43.566)};
\addplot[color=cws045, line width=0.7pt, forget plot] coordinates {(1,39.987) (6,43.705)};
\addplot[color=cws063, line width=0.7pt, forget plot] coordinates {(1,40.010) (6,43.845)};
\addplot[color=cws082, line width=0.7pt, forget plot] coordinates {(1,40.033) (6,43.984)};
\addplot[color=cws100, line width=0.7pt, forget plot] coordinates {(1,40.055) (6,44.117)};
\end{groupplot}
\path (group c1r1.outer south west) -- (group c3r1.outer south east) node[midway, below=-2pt, font=\scriptsize] {Active DL Slots $N_{DL}$};
\end{tikzpicture}
    \vspace{-14pt}
    \caption{Power vs.\ active \gls{dl} slots, per-\gls{prb} fit lines}
    \label{fig:power_slots}
  \end{subfigure}
  \caption{Power measurement sweep for different \glspl{ru}}
  \label{fig:power_sweep}
    \vspace{-20pt}
\end{figure}
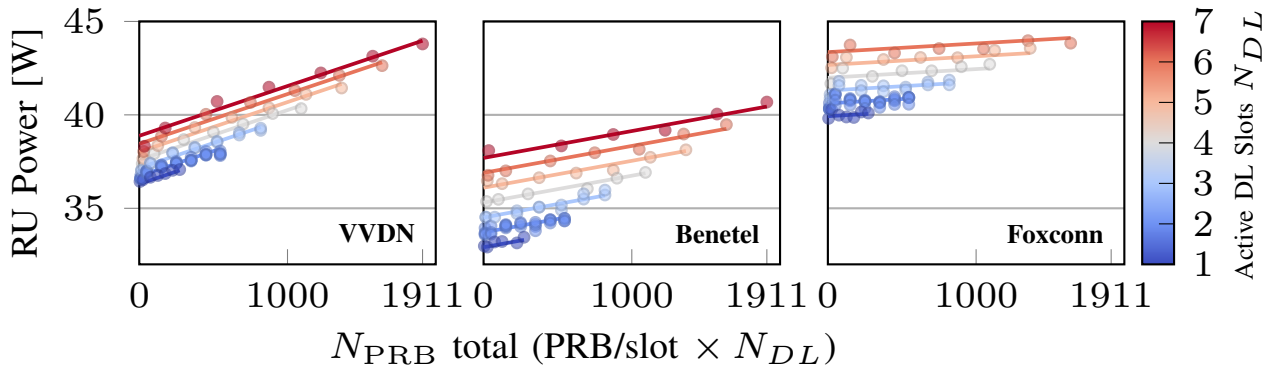
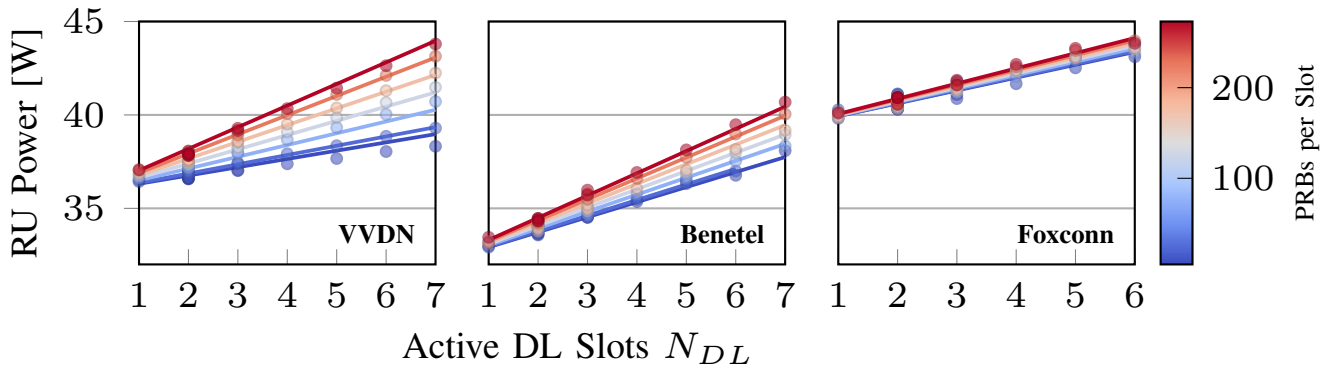

\textbf{Power Model.}~Fig.~\ref{fig:power_sweep} shows power consumption as a function of $N_{DL}$ and  $N_{PRB}$ for the three \rus in a $4\times4$ \gls{mimo} configuration. For all \rus, we notice that power grows linearly with both the total number $N_{PRB}$ of transmitted \glspl{prb} (Fig.~\ref{fig:power_prb}) as well as the total number $N_{DL}$ of downlink slots  (Fig.~\ref{fig:power_slots}). This motivates us to use the per-\ru linear  power model:
\begin{equation}
  P \;=\; \beta_0 \;+\; \beta_1\,N_{PRB} \;+\; \beta_2\,N_{DL} \;+\; \varepsilon,
  \label{eq:powermodel}
\end{equation}
where $\varepsilon$ is the zero-mean measurement noise, $\beta_0$ is the static power, and $\beta_1$ and $\beta_2$ are the per-\gls{prb} and per-slot marginal costs, respectively. We fit Eq.~\eqref{eq:powermodel} for each \gls{ru} by \gls{ols}.
Table~\ref{tab:ru_model} reports the fitted coefficients. The linear model is highly accurate on every \ru ($R^2 > 0.96$, RMSE below $0.6\%$ of operating power), confirming that a linear fit captures \gls{ru} power consumption as a function of $N_{DL}$ and $N_{PRB}$. The two Foxconn columns are the same radio in $2\times2$ and $4\times4$ MIMO, and $4\times4$ roughly doubles $\beta_1$ and $\beta_2$. To keep the linear model tractable and general, we maintain a dedicated linear model for each MIMO configuration and \ru.

\begin{table}[h]
  \centering
  \caption{Per-\gls{ru} linear power model coefficients~\eqref{eq:powermodel}} 
  \label{tab:ru_model}
  \footnotesize
  \begin{tabular}{lcccc}
    \toprule
    & Foxconn $2\times2$ & Foxconn $4\times4$ & VVDN & Benetel \\
    \midrule
    $\beta_0$ [W]        & 34.74 & 37.83 & 35.87 & 32.12 \\
    $\beta_1$ [mW/PRB]   & 7.07  & 15.27 & 2.66  & 1.44 \\
    $\beta_2$ [mW/slot]  & 151   & 304   & 430   & 797 \\
    $R^2$                & 0.967 & 0.979 & 0.988 & 0.993 \\
    \bottomrule
  \end{tabular}
\end{table}

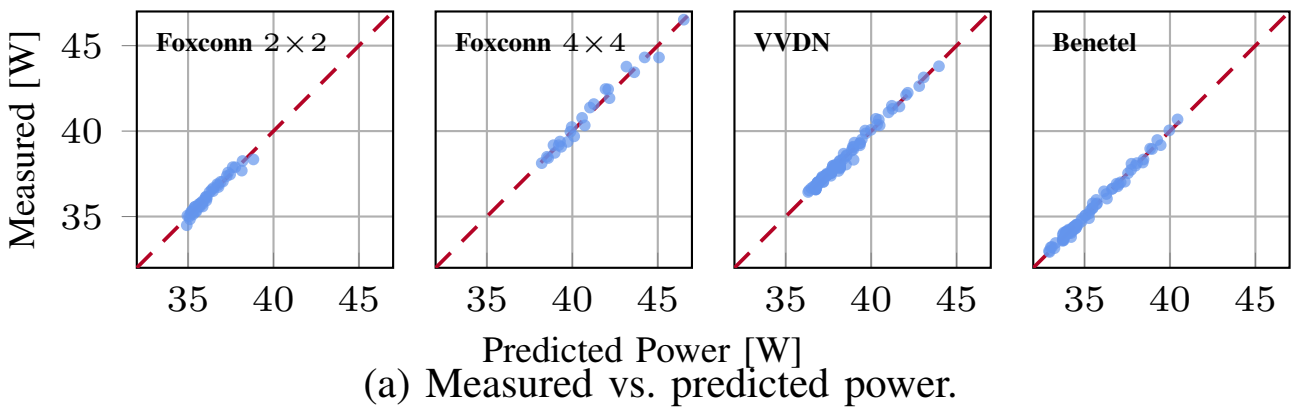
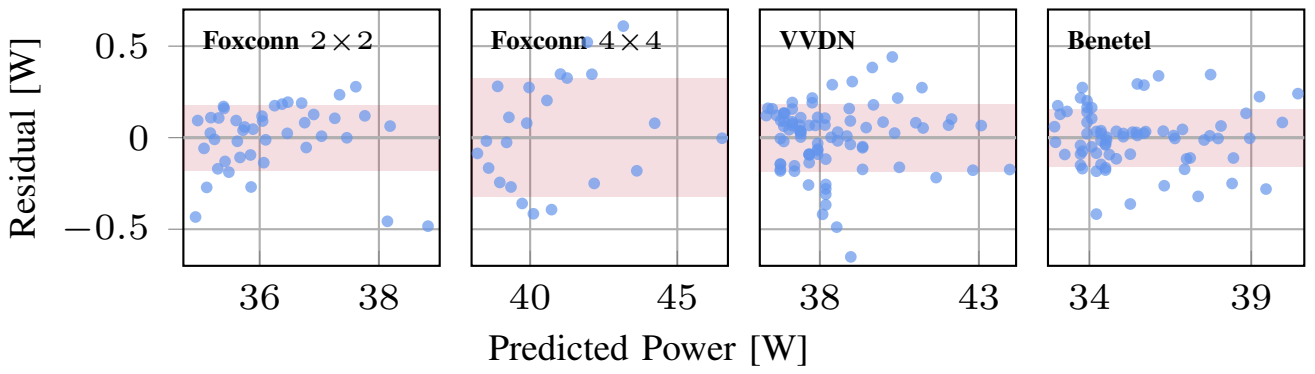
\begin{figure}[t]
  \centering
  \setlength{\fwidth}{\columnwidth}\setlength{\fheight}{0.3\columnwidth}
  \begin{subfigure}{\columnwidth}\centering
    \definecolor{darkgray176}{RGB}{176,176,176}
\definecolor{cornflowerblue}{RGB}{100,149,237}
\definecolor{red45}{RGB}{180,4,38}
\begin{tikzpicture}
\begin{groupplot}[group style={group size=4 by 1, horizontal sep=8pt, ylabels at=edge left, yticklabels at=edge left}, width=0.37\fwidth, height=0.37\fwidth, tick align=outside, tick pos=left, grid style={darkgray176}, ymajorgrids, xmajorgrids, xlabel style={font=\scriptsize}, ylabel style={font=\scriptsize}, tick label style={font=\scriptsize}, xlabel shift=-3pt, ylabel shift=-3pt, xmin=32, xmax=47, ymin=32, ymax=47, xtick={35,40,45}, ytick={35,40,45}]
\nextgroupplot[ylabel={Measured [W]}]
\addplot[only marks, mark=*, mark size=0.9pt, color=cornflowerblue, opacity=0.7] coordinates {(34.924,34.491) (35.111,34.839) (35.297,35.127) (35.483,35.295) (35.670,35.562) (35.856,35.587) (34.960,35.053) (35.181,35.291) (35.403,35.563) (35.625,35.605) (35.846,35.752) (36.068,35.931) (35.066,35.007) (35.393,35.564) (35.721,35.762) (36.049,36.139) (36.376,36.560) (36.704,36.893) (35.172,35.197) (35.605,35.699) (36.039,36.156) (36.473,36.666) (36.906,37.033) (37.340,37.575) (35.242,35.233) (35.747,35.805) (36.251,36.426) (36.755,36.837) (37.260,37.366) (37.764,37.883) (35.313,35.420) (35.888,35.935) (36.463,36.487) (37.038,37.046) (37.613,37.891) (38.188,38.251) (35.419,35.289) (36.100,36.088) (36.781,36.727) (37.462,37.461) (38.143,37.686) (38.824,38.341)};
\addplot[red45, dash pattern=on 4pt off 3pt, line width=0.7pt, forget plot] coordinates {(32,32) (47,47)};
\node[anchor=north west, font=\tiny\bfseries, inner sep=2pt] at (rel axis cs:0.03,0.96) {Foxconn $2{\times}2$};
\nextgroupplot[ytick style={draw=none}]
\addplot[only marks, mark=*, mark size=0.9pt, color=cornflowerblue, opacity=0.7] coordinates {(38.209,38.123) (38.589,38.423) (38.969,38.725) (39.349,39.080) (39.729,39.370) (40.110,39.694) (38.514,38.496) (39.200,39.174) (39.885,39.965) (40.571,40.774) (41.256,41.582) (41.942,42.463) (38.896,39.176) (39.963,40.237) (41.030,41.378) (42.098,42.444) (43.165,43.774) (44.232,44.311) (39.278,39.389) (40.727,40.334) (42.176,41.926) (43.624,43.443) (45.073,44.307) (46.522,46.519)};
\addplot[red45, dash pattern=on 4pt off 3pt, line width=0.7pt, forget plot] coordinates {(32,32) (47,47)};
\node[anchor=north west, font=\tiny\bfseries, inner sep=2pt] at (rel axis cs:0.03,0.96) {Foxconn $4{\times}4$};
\nextgroupplot[ytick style={draw=none}]
\addplot[only marks, mark=*, mark size=0.9pt, color=cornflowerblue, opacity=0.7] coordinates {(36.315,36.435) (36.758,36.753) (36.758,36.614) (37.200,37.047) (36.758,36.612) (37.643,37.385) (36.758,36.585) (38.086,37.667) (36.758,36.576) (37.200,37.017) (38.529,38.040) (38.972,38.321) (36.368,36.529) (36.864,37.000) (36.864,36.954) (37.360,37.429) (36.864,36.995) (37.856,37.923) (36.864,36.844) (38.353,38.355) (36.864,36.927) (37.360,37.398) (38.849,38.857) (39.345,39.296) (36.501,36.659) (37.131,37.323) (37.131,37.208) (37.760,37.976) (37.131,37.217) (38.389,38.678) (37.131,37.197) (39.018,39.325) (37.131,37.287) (37.760,37.951) (39.648,40.031) (40.277,40.718) (36.634,36.756) (37.397,37.506) (37.397,37.429) (38.159,38.266) (37.397,37.420) (38.922,39.081) (37.397,37.400) (39.684,39.864) (37.397,37.433) (38.159,38.228) (40.447,40.663) (41.209,41.482) (36.768,36.860) (37.663,37.730) (37.663,37.574) (38.559,38.589) (37.663,37.570) (39.455,39.510) (37.663,37.527) (40.350,40.375) (37.663,37.570) (38.559,38.541) (41.246,41.299) (42.141,42.243) (36.901,37.032) (37.930,38.040) (37.930,37.860) (38.958,39.050) (37.930,37.867) (39.987,40.072) (37.930,37.839) (41.016,41.097) (37.930,37.898) (38.958,38.922) (42.045,42.113) (43.074,43.140) (37.029,37.072) (38.185,38.068) (38.185,37.906) (39.342,39.169) (38.185,37.876) (40.499,40.337) (38.185,37.818) (41.655,41.437) (38.185,37.929) (39.342,39.287) (42.812,42.634) (43.969,43.795)};
\addplot[red45, dash pattern=on 4pt off 3pt, line width=0.7pt, forget plot] coordinates {(32,32) (47,47)};
\node[anchor=north west, font=\tiny\bfseries, inner sep=2pt] at (rel axis cs:0.03,0.96) {VVDN};
\nextgroupplot[ytick style={draw=none}]
\addplot[only marks, mark=*, mark size=0.9pt, color=cornflowerblue, opacity=0.7] coordinates {(32.922,32.982) (33.726,33.944) (33.726,33.684) (34.530,34.533) (33.726,33.575) (35.334,35.364) (33.726,33.636) (36.137,36.475) (34.530,34.517) (36.941,36.768) (37.745,38.089) (32.951,32.926) (33.784,34.057) (34.616,34.524) (35.449,35.478) (33.784,33.709) (36.281,36.317) (33.784,33.615) (37.114,37.003) (33.023,33.198) (33.928,33.950) (33.928,34.067) (34.832,34.867) (33.928,34.093) (35.737,35.770) (33.928,34.012) (36.641,36.637) (33.928,34.129) (34.832,34.717) (37.545,37.533) (38.450,38.339) (33.095,33.223) (34.071,34.021) (34.071,34.235) (35.048,35.053) (37.001,36.885) (34.071,34.176) (35.048,35.071) (37.977,37.973) (38.954,38.950) (34.215,34.032) (34.215,33.798) (35.264,34.902) (36.312,36.049) (34.215,34.131) (37.360,37.040) (34.215,34.249) (35.264,35.174) (38.409,38.159) (39.457,39.176) (33.239,33.147) (34.359,34.345) (35.480,35.492) (34.359,34.383) (36.600,36.611) (34.359,34.397) (37.720,37.730) (34.359,34.213) (35.480,35.773) (38.840,38.974) (39.961,40.044) (33.308,33.451) (34.497,34.333) (34.497,34.463) (35.687,35.711) (34.497,34.458) (36.876,36.921) (38.066,38.129) (34.497,34.320) (35.687,35.974) (39.255,39.479) (40.444,40.685)};
\addplot[red45, dash pattern=on 4pt off 3pt, line width=0.7pt, forget plot] coordinates {(32,32) (47,47)};
\node[anchor=north west, font=\tiny\bfseries, inner sep=2pt] at (rel axis cs:0.03,0.96) {Benetel};
\end{groupplot}
\path (group c1r1.outer south west) -- (group c4r1.outer south east) node[midway, below=-2pt, font=\scriptsize] {Predicted Power [W]};
\end{tikzpicture}
    \vspace{-10pt}
    \caption{Measured vs.\ predicted power.}
    \label{fig:ru_pred}
    \vspace{2pt}
  \end{subfigure}
  \begin{subfigure}{\columnwidth}\centering
    \definecolor{darkgray176}{RGB}{176,176,176}
\definecolor{cornflowerblue}{RGB}{100,149,237}
\definecolor{red45}{RGB}{180,4,38}
\begin{tikzpicture}
\begin{groupplot}[group style={group size=4 by 1, horizontal sep=6pt, ylabels at=edge left, yticklabels at=edge left}, width=0.37\fwidth, height=0.37\fwidth, tick align=outside, tick pos=left, grid style={darkgray176}, ymajorgrids, xmajorgrids, xlabel style={font=\scriptsize}, ylabel style={font=\scriptsize}, tick label style={font=\scriptsize}, xlabel shift=-3pt, ylabel shift=-3pt, ymin=-0.7, ymax=0.7, ytick={-0.5,0,0.5}]
\nextgroupplot[ylabel={Residual [W]}, xmin=34.72, xmax=39.02, xtick={36,38}]
\addplot[draw=none, fill=red45, fill opacity=0.13, forget plot] coordinates {(34.72,-0.179)(39.02,-0.179)(39.02,0.179)(34.72,0.179)} -- cycle;
\addplot[darkgray176, line width=0.6pt, forget plot] coordinates {(34.72,0)(39.02,0)};
\addplot[only marks, mark=*, mark size=0.9pt, color=cornflowerblue, opacity=0.7] coordinates {(34.924,-0.4333) (35.111,-0.2717) (35.297,-0.1701) (35.483,-0.1883) (35.670,-0.1079) (35.856,-0.2694) (34.960,0.0936) (35.181,0.1093) (35.403,0.1597) (35.625,-0.0198) (35.846,-0.0945) (36.068,-0.1366) (35.066,-0.0585) (35.393,0.1703) (35.721,0.0406) (36.049,0.0909) (36.376,0.1832) (36.704,0.1889) (35.172,0.0252) (35.605,0.0935) (36.039,0.1176) (36.473,0.1939) (36.906,0.1267) (37.340,0.2346) (35.242,-0.0092) (35.747,0.0584) (36.251,0.1747) (36.755,0.0819) (37.260,0.1059) (37.764,0.1193) (35.313,0.1076) (35.888,0.0467) (36.463,0.0236) (37.038,0.0079) (37.613,0.2783) (38.188,0.0632) (35.419,-0.1298) (36.100,-0.0119) (36.781,-0.0538) (37.462,-0.0006) (38.143,-0.4569) (38.824,-0.4832)};
\node[anchor=north west, font=\tiny\bfseries, inner sep=2pt] at (rel axis cs:0.03,0.96) {Foxconn $2{\times}2$};
\nextgroupplot[ytick style={draw=none}, xmin=38.01, xmax=46.72, xtick={40,45}]
\addplot[draw=none, fill=red45, fill opacity=0.13, forget plot] coordinates {(38.01,-0.324)(46.72,-0.324)(46.72,0.324)(38.01,0.324)} -- cycle;
\addplot[darkgray176, line width=0.6pt, forget plot] coordinates {(38.01,0)(46.72,0)};
\addplot[only marks, mark=*, mark size=0.9pt, color=cornflowerblue, opacity=0.7] coordinates {(38.209,-0.0858) (38.589,-0.1658) (38.969,-0.2445) (39.349,-0.2693) (39.729,-0.3593) (40.110,-0.4157) (38.514,-0.0183) (39.200,-0.0259) (39.885,0.0794) (40.571,0.2033) (41.256,0.3258) (41.942,0.5212) (38.896,0.2802) (39.963,0.2742) (41.030,0.3474) (42.098,0.3465) (43.165,0.6094) (44.232,0.0789) (39.278,0.1111) (40.727,-0.3930) (42.176,-0.2499) (43.624,-0.1809) (45.073,-0.7660) (46.522,-0.0030)};
\node[anchor=north west, font=\tiny\bfseries, inner sep=2pt] at (rel axis cs:0.03,0.96) {Foxconn $4{\times}4$};
\nextgroupplot[ytick style={draw=none}, xmin=36.11, xmax=44.17, xtick={38,43}]
\addplot[draw=none, fill=red45, fill opacity=0.13, forget plot] coordinates {(36.11,-0.183)(44.17,-0.183)(44.17,0.183)(36.11,0.183)} -- cycle;
\addplot[darkgray176, line width=0.6pt, forget plot] coordinates {(36.11,0)(44.17,0)};
\addplot[only marks, mark=*, mark size=0.9pt, color=cornflowerblue, opacity=0.7] coordinates {(36.315,0.1206) (36.758,-0.0047) (36.758,-0.1437) (37.200,-0.1536) (36.758,-0.1459) (37.643,-0.2585) (36.758,-0.1730) (38.086,-0.4187) (36.758,-0.1818) (37.200,-0.1830) (38.529,-0.4886) (38.972,-0.6512) (36.368,0.1607) (36.864,0.1353) (36.864,0.0899) (37.360,0.0685) (36.864,0.1308) (37.856,0.0670) (36.864,-0.0206) (38.353,0.0020) (36.864,0.0625) (37.360,0.0376) (38.849,0.0088) (39.345,-0.0490) (36.501,0.1580) (37.131,0.1922) (37.131,0.0775) (37.760,0.2166) (37.131,0.0869) (38.389,0.2894) (37.131,0.0660) (39.018,0.3062) (37.131,0.1565) (37.760,0.1908) (39.648,0.3834) (40.277,0.4409) (36.634,0.1218) (37.397,0.1094) (37.397,0.0322) (38.159,0.1068) (37.397,0.0235) (38.922,0.1591) (37.397,0.0033) (39.684,0.1793) (37.397,0.0361) (38.159,0.0690) (40.447,0.2163) (41.209,0.2733) (36.768,0.0928) (37.663,0.0671) (37.663,-0.0893) (38.559,0.0304) (37.663,-0.0931) (39.455,0.0550) (37.663,-0.1365) (40.350,0.0252) (37.663,-0.0929) (38.559,-0.0175) (41.246,0.0528) (42.141,0.1017) (36.901,0.1311) (37.930,0.1109) (37.930,-0.0700) (38.958,0.0914) (37.930,-0.0628) (39.987,0.0850) (37.930,-0.0902) (41.016,0.0814) (37.930,-0.0314) (38.958,-0.0368) (42.045,0.0686) (43.074,0.0661) (37.029,0.0434) (38.185,-0.1171) (38.185,-0.2796) (39.342,-0.1733) (38.185,-0.3093) (40.499,-0.1620) (38.185,-0.3669) (41.655,-0.2179) (38.185,-0.2558) (39.342,-0.0551) (42.812,-0.1777) (43.969,-0.1740)};
\node[anchor=north west, font=\tiny\bfseries, inner sep=2pt] at (rel axis cs:0.03,0.96) {VVDN};
\nextgroupplot[ytick style={draw=none}, xmin=32.72, xmax=40.64, xtick={34,39}]
\addplot[draw=none, fill=red45, fill opacity=0.13, forget plot] coordinates {(32.72,-0.158)(40.64,-0.158)(40.64,0.158)(32.72,0.158)} -- cycle;
\addplot[darkgray176, line width=0.6pt, forget plot] coordinates {(32.72,0)(40.64,0)};
\addplot[only marks, mark=*, mark size=0.9pt, color=cornflowerblue, opacity=0.7] coordinates {(32.922,0.0601) (33.726,0.2176) (33.726,-0.0423) (34.530,0.0030) (33.726,-0.1507) (35.334,0.0301) (33.726,-0.0897) (36.137,0.3377) (34.530,-0.0134) (36.941,-0.1727) (37.745,0.3445) (32.951,-0.0253) (33.784,0.2738) (34.616,-0.0924) (35.449,0.0288) (33.784,-0.0745) (36.281,0.0357) (33.784,-0.1691) (37.114,-0.1107) (33.023,0.1745) (33.928,0.0221) (33.928,0.1397) (34.832,0.0348) (33.928,0.1654) (35.737,0.0333) (33.928,0.0843) (36.641,-0.0043) (33.928,0.2012) (34.832,-0.1153) (37.545,-0.0128) (38.450,-0.1110) (33.095,0.1276) (34.071,-0.0501) (34.071,0.1639) (35.048,0.0052) (37.001,-0.1158) (34.071,0.1050) (35.048,0.0227) (37.977,-0.0045) (38.954,-0.0035) (34.215,-0.1833) (34.215,-0.4174) (35.264,-0.3622) (36.312,-0.2626) (34.215,-0.0846) (37.360,-0.3207) (34.215,0.0340) (35.264,-0.0901) (38.409,-0.2503) (39.457,-0.2807) (33.239,-0.0918) (34.359,-0.0146) (35.480,0.0123) (34.359,0.0235) (36.600,0.0113) (34.359,0.0381) (37.720,0.0099) (34.359,-0.1460) (35.480,0.2935) (38.840,0.1330) (39.961,0.0831) (33.308,0.1433) (34.497,-0.1645) (34.497,-0.0342) (35.687,0.0242) (34.497,-0.0397) (36.876,0.0451) (38.066,0.0638) (34.497,-0.1769) (35.687,0.2870) (39.255,0.2239) (40.444,0.2405)};
\node[anchor=north west, font=\tiny\bfseries, inner sep=2pt] at (rel axis cs:0.03,0.96) {Benetel};
\end{groupplot}
\path (group c1r1.outer south west) -- (group c4r1.outer south east) node[midway, below=-2pt, font=\scriptsize] {Predicted Power [W]};
\end{tikzpicture}
    \vspace{-16pt}
    \caption{Residuals, $\pm$RMSE bands.}
    \label{fig:ru_resid}
  \end{subfigure}
  \caption{Linear power model fit and RMSE for all the \glspl{ru}. }
  \label{fig:ru_fit}
    \vspace{-20pt}
\end{figure}

Fig.~\ref{fig:ru_fit} shows measured power against predicted ones for all \glspl{ru}. The residuals (Fig.~\ref{fig:ru_resid}) are also unbiased and bounded within the RMSE band, confirming that the linear model well-approximates power with a worst-case residual of $0.6$~W.

\textbf{Further Findings.}
We evaluated thirty slot activation masks spanning contiguous, alternating, and asymmetric slot placements, and results show that the consumed power varies by at most $\sim\!0.2$~W on all \glspl{ru}. This means that power depends on the \emph{number} of active slots, not on their position within the 5G frame. 
Moreover, using \emph{phy-test} we sweep \gls{prb} allocations on \gls{dl} and \gls{ul} slots for a Foxconn \ru. The \gls{ul} sweep leaves power at baseline ($\sim\!0.6$~mW/\gls{prb}), while the \gls{dl} sweep results in a $\approx 4$~W dynamic range (Fig.~\ref{fig:ru_pred}). The \ru consumes the most energy based on \emph{how many} \glspl{prb} are used in \gls{dl}. We therefore set $\beta_{\mathrm{UL}}=0$ and exclude \gls{ul} \glspl{prb} from the power model~\eqref{eq:powermodel}.

Finally, results show that each \gls{ru} requires a \ru-specific model with diverse dynamic range.
As a consequence, a scheduling decision that is energy-efficient for one \ru, might be sub-optimal for another \ru, which motivates our \ru-aware scheduler, whose design and implementation is described next.

\section{System Model}
\label{sec:system-model}

We consider a \gls{tdd} 5G cellular network. The \gls{tdd} pattern has $S$ slots of duration $T_{\mathrm{slot}}$ ($0.5$\,ms at numerology~$1$) and is split into two sets $\Dset$ and $\Uset$ collecting \gls{dl} and \gls{ul} slots.\footnote{Commercial O-RAN deployments predominantly operate in \gls{tdd}, but our formulation carries over to \gls{fdd} as a special case in which every slot is a \gls{dl} slot ($|\Dset|{=}S$, $|\Uset|{=}0$) while the \gls{ul} carrier is scheduled in parallel and coupled to \gls{dl} through control channels.} 
In the \framework scheduler, we consider a horizon of $H$ consecutive \gls{tdd} patterns, and let $\Nmax$ be the \gls{prb} count per slot. In the case of a \gls{tdd} pattern of DDDDDDDSUU at $40$\,MHz, we have $S{=}10$, $\Nmax{=}106$, $|\Dset|{=}7$, $|\Uset|{=}2$ and one special slot. We observed that when the special slot is in \gls{dl}, it consumed the same power as a regular \gls{dl} slot, therefore $|\Dset|{=}8$, otherwise it leaves power at baseline when used in \upl ($|\Uset|{=}3$).

\subsection{Pre-activated Slots Carrying Control Channels}
\label{sec:formulation-pre-active-slots}

In Sec.~\ref{sec:modeling}, we have shown that slot activation contributes the most toward energy consumption, i.e., deactivating slots saves energy. However, 5G standard procedures mandate that certain slots remain active regardless, e.g., in the case of periodic signals like the SSB, SIB1, and CSI-RS. To capture these mandates, let $k\in\mathcal{K}=\{1,\dots,K\}$ be the set of \ues to be scheduled, $s\in\mathcal{S}=\{1,\dots,S\}$ represents the slot index within a single TDD pattern, and let $p\in\mathcal{P}=\{1,\dots,H\}$ be the $p$-th repetition of the TDD pattern over the horizon $H$.  Let $\mathcal{Z}_0\subseteq\Dset\times\mathcal{P}$ be the set of such pre-configured slots across the horizon $H$. $N_\free(s,p)\in[0,\Nmax]$ represents the number of \glspl{prb} available for data transmissions in slot $(s,p)$ excluding the pre-configured control channels. An optional slot $(s,p)\notin\mathcal{Z}_0$ reserves no \glspl{prb} for control and therefore offers its full capacity $N_\free(s,p)=\Nmax$. As discussed in Section \ref{sec:modeling}, $\beta_{\mathrm{UL}}=0$ and \gls{ul} reservations are not considered in $\mathcal{Z}_0$ as they do not carry any energy cost, and only pre-configured \gls{dl} slots are considered.

\subsection{Grants and \dwl/\upl Coupling}
\label{sec:formulation-k2-coupling}

Specifically, any \gls{ul} grant for \gls{ul} slot $s$ carries its \gls{dci} in \gls{dl} slot $\sigma^{-}(s) =
s - K_2$. We use the notation $\sigma^{\pm}(s) = s \pm K_2$ to switch between the coupled \gls{ul} and \gls{dl} slots, where $\sigma^{-}$ maps a \gls{ul} slot to the \gls{dl} slot carrying its \gls{dci} and $\sigma^{+}$ maps a \gls{dl} slot to the \gls{ul} slot it grants. Therefore, serving \gls{ul} traffic in slot $s$ results in a \gls{dl} transmission (and thus consumes energy) in slot $\sigma^-(s)$. $K_2$ is the slot offset between the \gls{dci} on \gls{pdcch} and the scheduled \gls{pusch}. Its values are configured by the \gls{gnb} selected per \gls{ul} grant subject to the deployment's numerology and \gls{tdd} pattern; we treat it as fixed.

\subsection{Per-\gls{ue} \gls{dl} and \gls{ul} \gls{mac} Inputs and Free-slot property}
\label{sec:formulation-ue-inputs}

This subsection summarizes the list of \gls{mac}-level inputs leveraged by \framework and identifies useful properties. In \gls{dl}, $r_k^\req$ represents the number of \glspl{prb} needed to drain $k$-th \ue \gls{dl} \gls{rlc} buffer at its current \gls{mcs} and rank, assumed constant across $\mathcal{P}$. The \gls{hol} delay $h_k^{\mathrm{DL}}$ is computed from the \gls{rlc} \gls{sdu} arrival timestamps.  
In \gls{ul}, the demand $m_k^{\mathrm{req}}$ follows from the latest \gls{bsr}-reported buffer size and the estimated \gls{ul} \gls{snr} and \gls{mcs}, and the \gls{hol} delay $h_k^{\mathrm{UL}}$ follows from the delay information carried by the \gls{bsr}.
While Rel-18 defines this delay information as part of the enhanced \gls{bsr}, it is not yet supported either commercially or in open-source stacks. Hence, Sec.~\ref{sec:architecture} describes the proxy we use for $h_k^{\mathrm{UL}}$ in practice.

We define $d_k^{\max}$, which sets the deadline by which each \gls{ue} must be served, and an importance weight $w_k$, which ranks \glspl{ue} under capacity contention so the most critical flows are served first. Combining $d_k^{\max}$ with the current \gls{hol} delay gives the
latest slot by which \ue $k$ must be served, namely $ s_k^{\star,\mathrm{DL}} = \big\lfloor (d_k^{\max}-h_k^{\mathrm{DL}})/T_{\mathrm{slot}}\big\rfloor$ and $s_k^{\star,\mathrm{UL}} = \big\lfloor (d_k^{\max}-h_k^{\mathrm{UL}})/T_{\mathrm{slot}}\big\rfloor$. The values of $d_k^{\max}$ and $w_k$ can be derived from the bearer's \gls{5qi}. 3GPP TS\,23.501 assigns each \gls{5qi} $q$ a packet-delay budget $d^{\max}(q)$, from which we set $d_k^{\max} = d^{\max}(q_k)$, and a priority level $\pi(q)\!\in\!\{1,\dots,90\}$. Since a lower $\pi(q)$ indicates a more urgent flow, we calibrate $w_k$ as 
\begin{equation}
  w_k = w_{\mathrm{base}}\,\frac{\pi_{\max}-\pi(q_k)+1}{\pi_{\max}-\pi_{\min}+1},
  \label{eq:weight}
\end{equation}
where $\pi_{\max}\!=\!90$, $\pi_{\min}\!=\!1$, and $w_{\mathrm{base}}$ is an adjustable parameter whose choice will be discussed in Sec.~\ref{sec:closed-form-residual} (Eq.~\eqref{eq:starv}). In general, $d_k^{\max}$ and $w_k$ can be set from any policy the operator uses, such as network slicing.

Moreover, from the \ru power model in Eq.~\eqref{eq:powermodel} and the discussion in Sec.~\ref{sec:formulation-k2-coupling}, the following property holds.

\begin{property}[Free-slot marginal cost]
\label{prop:free}
Once a \gls{dl} slot is active, serving an additional \gls{prb} incurs only the marginal cost $\beta_1$, with no additional activation cost.
\end{property}

\section{Problem Formulation}
\label{sec:optimization}

We now state the scheduling problem \framework solves, prove its NP-hardness, and show that a principled relaxation of it is solvable exactly in closed form at a bounded cost.

\subsection{Problem statement and NP-hardness}
\label{sec:optimization-statement}

Let $x_{k,s,p}\in\mathbb{N}_0$ and $y_{k,s,p}\in\mathbb{N}_0$ respectively be the number of \dwl and \upl \prbs allocated to \ue $k$ in slot $s$ of TDD pattern repetition $p$. The binary slot activation is indicated by $z_{s,p}\!\in\!\{0,1\}$, such that $z_{s,p}=1$ indicates that slot $(s,p)$ has at least one scheduled \prb, while binary \gls{dci} grant indicators $a_{k,s,p},b_{k,s,p}\!\in\!\{0,1\}$ indicate if slot $s$ in the $p$-th repetition includes any \dci grant for \ue k in \gls{dl} or \gls{ul}, respectively. We also introduce  $u_k^{\mathrm{DL}},u_k^{\mathrm{UL}}$ to identify \gls{dl} and \gls{ul} slack ($u_k^{\mathrm{DL}},u_k^{\mathrm{UL}}\!\ge\!0$ means unserved demand).
The goal of \framework is to minimize the total \ru energy consumption under per-flow \gls{qos} requirements. This is formulated as:
\begin{align}
& \min_{\mathbf{x},\mathbf{y},\mathbf{z},\mathbf{a},\mathbf{b},\mathbf{u}}\ 
    \underbrace{\textstyle\beta_1\!\!\sum_{p,s\in\Dset,k}\!\!\ x_{k,s,p}}_{\text{\gls{dl} \gls{prb} power}}
  + \underbrace{\textstyle\beta_2\!\!\sum_{p,s\in\Dset}\!\!\ z_{s,p}}_{\text{slot-activation power}} \nonumber\\
& \qquad +\ \underbrace{\textstyle\sum_k w_k u_k^{\mathrm{DL}}+\sum_k w_k u_k^{\mathrm{UL}}}_{\text{\gls{dl}/\gls{ul} \gls{qos} slack penalty}} \label{eq:obj}\\
\text{s.t.}\ 
& z_{s,p}=1,\ \forall\,(s,p)\in\mathcal{Z}_0
    \tag{C0}\label{eq:c0}\\
& \textstyle\sum_{k} x_{k,s,p} \le N_\free(s,p)\,z_{s,p},\ \forall\,(s,p)\in\DPset
    \tag{C1}\label{eq:c1}\\
& x_{k,s,p} \le N_\free(s,p)\,a_{k,s,p},\ \forall\,(k,s,p)\in\DLset
    \tag{C2}\label{eq:c2}\\
& \textstyle\sum_{k} y_{k,s,p} \le N_\free(s,p)\,z_{\sigma^-\!(s),p},\ \forall\,(s,p)\in\UPset
    \tag{C3}\label{eq:c3}\\
& y_{k,s,p} \le N_\free(s,p)\,b_{k,s,p},\ \forall\,(k,s,p)\in\ULset
    \tag{C4}\label{eq:c4}\\
& \textstyle\sum_{k} (a_{k,s,p}\!+\!b_{k,\sigma^+\!(s),p}) \le M,\ \forall\,(s,p)\in\DPset
    \tag{C5}\label{eq:dci}\\
& a_{k,s,p}\!\le\!z_{s,p},\ \forall\,(k,s,p)\!\in\!\DLset
    \tag{C6}\label{eq:dcia}\\
& b_{k,s,p}\!\le\!z_{\sigma^-\!(s),p},\ \forall\,(k,s,p)\!\in\!\ULset
    \tag{C7}\label{eq:dcib}\\
& \textstyle\sum_{(s,p)\in\mathcal{S}_k}\!\! x_{k,s,p} + u_k^{\mathrm{DL}} \ge r_k^\req,\ \forall\,k\in\mathcal{K}
    \tag{C8}\label{eq:c7}\\
& \textstyle\sum_{(s,p)\in\mathcal{T}_k}\!\! y_{k,s,p} + u_k^{\mathrm{UL}} \ge m_k^\req,\ \forall\,k\in\mathcal{K}.
    \tag{C9}\label{eq:c8}
\end{align}
\noindent
where, with a slight abuse of notation, $\mathbf{x} = (x_{k,s,p})_{(k,s,p)\in\mathcal{K}\times\mathcal{D}\times\mathcal{P}}$,
$\mathbf{y} = (y_{k,s,p})_{(k,s,p)\in\mathcal{K}\times\mathcal{U}\times\mathcal{P}}$,
$\mathbf{z} = (z_{s,p})_{(s,p)\in\mathcal{S}\times\mathcal{P}}$,
$\mathbf{a} = (a_{k,s,p})_{(k,s,p)\in\mathcal{K}\times\mathcal{D}\times\mathcal{P}}$,
$\mathbf{b} = (b_{k,s,p})_{(k,s,p)\in\mathcal{K}\times\mathcal{U}\times\mathcal{P}}$, and $\mathbf{u} = (u_k^{\mathrm{UL}}, u_k^{\mathrm{DL}})_{k\in\mathcal{K}}$. The sets $\mathcal{S}_k = \{(s,p)\in \Dset \times \mathcal{P}:\,(p{-}1)S{+}s\le s_k^{\star,\mathrm{DL}},\,z_{s,p}=1\}$ and $\mathcal{T}_k = \{(s,p)\in \Uset \times \mathcal{P}:\,(p{-}1)S{+}s\le s_k^{\star,\mathrm{UL}},\,z_{\sigma^-(s),p}=1\}$
respectively describe sets of \gls{dl} and \gls{ul} slots each \ue $k$ may use before their deadline as mentioned in Sec.~\ref{sec:formulation-ue-inputs}.
Constraints~\eqref{eq:c0} pin every configuration-forced slot active. 
\eqref{eq:c1} ensure that we do not schedule more \prbs than those available while 
\eqref{eq:c2} ensure the \gls{dci} grant for \gls{dl} \ues is satisfied, i.e., a \ue receives \glspl{prb} in a slot only if it holds a grant ($a_{k,s,p}{=}1$). 
Constraints~\eqref{eq:c3} and \eqref{eq:c4} are their \gls{ul} counterparts. Here, the activated slot is the \gls{dci}-carrying \gls{dl} slot $\sigma^-(s)$, which encodes the $K_2$ coupling of Sec.~\ref{sec:formulation-k2-coupling}.
Constraint~\eqref{eq:dci} caps at $M$ the number of \ues granted in a single slot's \gls{pdcch}; note these are shared between both \gls{dl} and \gls{ul}.
Constraints~\eqref{eq:dcia} and~\eqref{eq:dcib} keep the grant indicators meaningful by
allowing a grant where the carrying slot is active, and forbids a grant on an inactive slot. Note that \eqref{eq:c1} and \eqref{eq:c2} already force a served \ue onto an active, granted slot. 
Constraints~\eqref{eq:c7} and \eqref{eq:c8} require each \ue's demand to be met within its deadline window $\mathcal{S}_k$ or $\mathcal{T}_k$, and use slack $u_k^{\mathrm{DL}}$ or $u_k^{\mathrm{UL}}$ for the unserved demanded \glspl{prb}, which the objective penalizes at the \ue's defined weight in Sec.~\ref{sec:formulation-ue-inputs}.

This problem is a mixed-integer program and it is NP-hard.

\begin{theorem}[NP-hardness]
\label{thm:nphard}
Problem \eqref{eq:obj}--\eqref{eq:c8} is NP-hard. 
\end{theorem}

\begin{proof}[Proof sketch]
Due to space constraints, we omit the complete proof. We reduce from NP-complete \textsc{3-Partition}~\cite{garey1979computers}. Given integers $a_1,\ldots,a_{3m}$ with $\sum_k a_k\!=\!mB$ and $B/4\!<\!a_k\!<\!B/2$, we construct one pattern with $m$ pre-activated \gls{dl} slots, each of capacity $B$, and $3m$ \ues with demands $r_k^\req\!=\!a_k$, common deadline, unit weights, and \gls{dci} budget $M=3$. Set $\beta_1\!=\!\beta_2\!=\!0$ and include no \gls{ul} traffic. Zero slack is achievable iff the \ues can be partitioned into $m$ triples of total demand $B$: a valid 3-partition directly defines a feasible schedule, while any zero-slack schedule must place exactly three \ues in each slot, and the total demand $mB$ forces all slots to be full. The construction is polynomial, proving NP-hardness.
\end{proof}

\section{Real-time Algorithm}

Although the scheduling problem can be solved optimally via established solvers like CPLEX and Gurobi despite being NP-hard, computing a solution within the scheduling time budget (i.e., $1$~ms slot time when subcarrier spacing is $15$~kHz) is impractical (up to $9.7$\,s for 25 \ues via branch-and-bound).
For this reason, we focus on designing algorithms which do not require a solver (even \gls{lp} is too slow since our budget is tens to hundreds of microseconds). Our approach is to first relax the problem by dropping the \gls{dci} budget \eqref{eq:dci}, which implies $a_{k,s,p}=z_{s,p}$ and $b_{k,s,p}=z_{\sigma^-(s),p}$ satisfies \eqref{eq:c2}, \eqref{eq:c4}, \eqref{eq:dcia}, and \eqref{eq:dcib} for every allocation. Therefore, the relaxation is a problem over $(\mathbf{x},\mathbf{y},\mathbf{z},\mathbf{u})$, which we solve in closed form. We then propose two approaches for repairing relaxed solutions, and present guarantees for one.

\subsection{Closed-form Residual}
\label{sec:closed-form-residual}

We solve the relaxed problem in two stages. In the first stage (this subsection), we fix the value of binary activations $\mathbf{z}$ to generate an integer program over $(\mathbf{x},\mathbf{y},\mathbf{u})$ whose feasible region is an integral polymatroid, and can be solved in closed form; Sec.~\ref{sec:search-activations} then searches over $\mathbf{z}$. Note that with $\mathbf{z}$ fixed, the activation term $\beta_2\sum_{s,p}z_{s,p}$ is a constant and the remaining program, i.e., the residual, is now over $(\mathbf{x},\mathbf{y},\mathbf{u})$. This effectively separates the problem into \gls{dl} and \gls{ul} independent subproblems that we solve in two steps. 

Let $\mathrm{srv}_k:=\sum_{(s,p)\in\mathcal{S}_k}x_{k,s,p}$ be the number of \glspl{prb} served to \ue $k$ within its deadline window. The lemmas below relate $\mathrm{srv}_k$ to the demand $r_k^\req$ and the slack $u_k$.

\begin{lemma}[No over-service]
\label{lem:reframe}
Every optimal solution of the \gls{dl} residual satisfies $u_k=r_k^\req-\mathrm{srv}_k$ for all $k\in\mathcal{K}$, so the objective~\eqref{eq:obj} reduces to
\begin{equation}
  \beta_1\sum_k r_k^\req+\sum_k(w_k-\beta_1)\,u_k .
  \label{eq:dl-reframe}
\end{equation}
Thus, minimizing the \gls{dl} residual is equivalent to maximizing $\sum_k(w_k-\beta_1)\,\mathrm{srv}_k$ over the achievable served vectors, which is a linear objective with nonnegative coefficients, since the weight calibration~\eqref{eq:starv} ensures $w_k\ge\beta_1$.
\end{lemma}

\begin{proof}
Consider an optimum to the residual. First, any \gls{prb} allocated to $k$ outside its deadline set $\mathcal{S}_k$ adds $\beta_1$ to the objective but does not count toward \eqref{eq:c7}. Thus, removing it keeps feasibility but lowers the objective, so at optimum all of $k$'s \glspl{prb} lie in $\mathcal{S}_k$ and $\sum\mathbf{x}=\sum_k\mathrm{srv}_k$. Second, over-service is wasteful as each served \gls{prb} adds $\beta_1$ to the objective, so if $\mathrm{srv}_k>r_k^\req$, the surplus beyond the demand can be removed while \eqref{eq:c7} still holds. Third, if $u_k>r_k^\req-\mathrm{srv}_k$, decreasing $u_k$ keeps \eqref{eq:c7} feasible and saves $w_k>0$. The last two give $u_k=r_k^\req-\mathrm{srv}_k\ge0$ at every optimum. Substituting into $\beta_1\sum_k\mathrm{srv}_k+\sum_k w_k u_k$ yields \eqref{eq:dl-reframe}. Finally, since $\mathrm{srv}_k+u_k=r_k^\req$, the term $\sum_k(w_k-\beta_1)\,\mathrm{srv}_k$ and the slack sum in \eqref{eq:dl-reframe} differ only by the constant $\sum_k(w_k-\beta_1)\,r_k^\req$, so minimizing \eqref{eq:dl-reframe} maximizes $\sum_k(w_k-\beta_1)\,\mathrm{srv}_k$.
\end{proof}

From Sec.~\ref{sec:modeling}, we have that $\beta_1$ is identical in every slot. Hence, 
the residual reduces to identifying which served vectors $\boldsymbol{\mathrm{srv}}$ the active slots can actually deliver.

\begin{lemma}[Served region]\label{lem:poly}
A served vector $\boldsymbol{\mathrm{srv}}\ge0$ can be delivered by a feasible allocation $\mathbf{x}$ iff, for all $\mathcal{K}^-_{\mathrm{DL}}\!\subseteq\!\mathcal{K}_{\mathrm{DL}}\!\subseteq\!\mathcal{K}$,
\begin{equation}
  \sum_{k\in\mathcal{K}^-_{\mathrm{DL}}}\mathrm{srv}_k \;\le\;
  \!\!\sum_{(s,p)\in\bigcup_{k\in\mathcal{K}^-_{\mathrm{DL}}}\mathcal{S}_k}\!\! N_\free(s,p)\;=:\;r(\mathcal{K}^-_{\mathrm{DL}}).
  \label{eq:hall}
\end{equation}
\noindent
where $r(\cdot)$ is the rank operator.
The same holds for \gls{ul} with $\mathcal{T}_k$ in place of $\mathcal{S}_k$.
\end{lemma}

\begin{proof}
Let us model each \ue $k$ as a source that must ship $\mathrm{srv}_k$ \glspl{prb}, each active slot $(s,p)$ is a sink of capacity $N_\free(s,p)$, with an edge from $k$ to every slot in $\mathcal{S}_k$.
($\Rightarrow$) If a feasible shipment exists, the \glspl{prb} serving any group $\mathcal{K}^-_{\mathrm{DL}}$ occupy only the slots $\bigcup_{k\in\mathcal{K}^-_{\mathrm{DL}}}\mathcal{S}_k$, which \eqref{eq:c1} caps. Thus, $\sum_{k\in\mathcal{K}^-_{\mathrm{DL}}}\mathrm{srv}_k$ cannot exceed $r(\mathcal{K}^-_{\mathrm{DL}})$.
($\Leftarrow$) Conversely, when \eqref{eq:hall} holds for every $\mathcal{K}^-_{\mathrm{DL}}$, no group of sources demands more than the capacity it can reach, which is exactly the feasibility condition for such a transportation network~\cite{gale1957}, so a shipment meeting all demands exists.
\end{proof}

\begin{theorem}[Closed-form residual]\label{thm:closed}
The region~\eqref{eq:hall} is an integral polymatroid, and the residual is solved exactly by a priority greedy algorithm. In \dwl, we schedule \ues in decreasing weight $w_k$ and serve each with as many \prbs as its deadline set $\mathcal{S}_k$ allows, up to its demand $r_k^\req$, with any shortfall assigned to the slack $u_k$; in \upl we do the same but over $\mathcal{T}_k$ up to $m_k^\req$.
\end{theorem}

\begin{proof}
The rank $r(\mathcal{K}^-_{\mathrm{DL}})=\sum_{(s,p)\in\bigcup_{k\in\mathcal{K}^-_{\mathrm{DL}}}\mathcal{S}_k}N_\free(s,p)$ has $r(\emptyset)=0$, is monotone (adding a \ue only enlarges the slot union), and is integer since $N_\free$ is integer. It is also submodular in that the slots a new \ue $k$ contributes, $\mathcal{S}_k\setminus\bigcup_{k'\in\mathcal{K}^-_{\mathrm{DL}}}\mathcal{S}_{k'}$, can only shrink as $\mathcal{K}^-_{\mathrm{DL}}$ grows, so the marginal gain $r(\mathcal{K}^-_{\mathrm{DL}}\cup\{k\})-r(\mathcal{K}^-_{\mathrm{DL}})$ is non-increasing. A monotone, integer, submodular rank with $r(\emptyset)=0$ defines an integral polymatroid~\cite{edmonds1970}; intersecting it with the demand bounds $\mathrm{srv}_k\le r_k^\req$ leaves an integral polymatroid. Maximizing a linear objective with nonnegative coefficients (the reframing of Lemma~\ref{lem:reframe}) over it is solved exactly by Edmonds' greedy~\cite{edmonds1970}, i.e., take \ues in decreasing weight and raise each to the smaller of its demand $r_k^\req$ and its reachable capacity.
\end{proof}

For each \ue, we make sure that the greedy algorithm fills the \emph{latest} slots of $\mathcal{S}_k$ first so that the earliest slots go to \ues with tighter deadlines. Because $\beta_1$ is identical in every slot (Sec.~\ref{sec:modeling}), this placement changes only \emph{which} slots carry a \ue's demand. It therefore preserves the optimality of Theorem~\ref{thm:closed} while additionally protecting tight-deadline \ues when weight order and deadline order disagree, e.g., an urgent low-weight \ue competing with a relaxed high-weight one.

By Theorem~\ref{thm:closed}, a \ue is dropped only if $w_k<\beta_1$ (negative marginal value) or if capacity is genuinely exhausted. Serving a \ue may require activating an otherwise-idle \gls{dl} slot. The optimum solution might, therefore, be to pay the slack penalty rather than pay the activation cost $\beta_2$. To ensure a \ue is also never dropped merely to save energy, we calibrate the weights so that $w_k-\beta_1\ge\beta_2$. From Eq.~\eqref{eq:weight}, choosing
\begin{equation}
  w_{\mathrm{base}} \;\ge\; (\pi_{\max}-\pi_{\min}+1)\,(\beta_1+\beta_2)
  \label{eq:starv}
\end{equation}
guarantees $w_k\ge\beta_1+\beta_2$ for every admitted \gls{ue}. Since serving a \gls{prb} then costs at most $\beta_1+\beta_2\le w_k$, dropping \ues never lowers the objective, so an optimum of~\eqref{eq:obj} serves all deadline-feasible demand, using slack only under overload; we refer to this property as \gls{qos}-preserving. Finally, from Theorem~\ref{thm:closed}, \gls{ul} is solved identically to \gls{dl}. With $\beta_{\mathrm{UL}}=0$ (Sec.~\ref{sec:modeling}), the \gls{ul} objective is purely the slack penalty $\sum_k w_k u_k^{\mathrm{UL}}$, and minimizing it maximizes the weighted served \gls{ul} demand over the region~\eqref{eq:hall} and the same priority greedy applies.

\subsection{Searching the activations}
\label{sec:search-activations}

The previous section solved the residual for a fixed activation vector $\mathbf{z}$. This section chooses $\mathbf{z}$ itself. Write $\Phi(\mathbf{z})$ for the full objective~\eqref{eq:obj} once the residual is solved optimally at activation $\mathbf{z}$, i.e., the minimized \gls{dl} \gls{prb} energy and \gls{dl}/\gls{ul} slack penalties plus the activation cost $\beta_2|\mathbf{z}|$, where $|\mathbf{z}|$ is the number of active slots. We choose $\mathbf{z}$ to minimize $\Phi(\mathbf{z})$. There are up to $2^{|\Dset|H}$ activation vectors above the pinned set $\mathcal{Z}_0$, so exhaustive search is infeasible. Instead, we will show that only a small subset of them can be optimal (Lemma~\ref{lem:earliestn}), and that the best one is found by Theorem~\ref{thm:outer}.

Let $V(\mathbf{z})=\sum_k(w_k-\beta_1)\mathrm{srv}_k$ (plus the analogous \gls{ul} term) be the maximum weighted served value attained there, so that $\Phi(\mathbf{z})=\beta_2|\mathbf{z}|+\sum_k w_k (r_k^\req+m_k^\req) - V(\mathbf{z})$.

\begin{lemma}[Earliest-$n$ suffices]\label{lem:earliestn}
Index the free \gls{dl} slots not in $\mathcal{Z}_0$ or carrying \gls{ul} grants $\sigma^-(s)$ (pinned first) in increasing time order, and let $\mathbf{z}^{(n)}$ be the slot activation policy that turns on $\mathcal{Z}_0$~\eqref{eq:c0} plus the first $n$ of them. 
$\mathbf{z}^{(n)}$ is feasible if any activation with $n$ free slots is, and among all such activations it attains the largest served value $V(\mathbf{z}^{(n)})$.
The search therefore reduces to the nested chain $\mathbf{z}^{(0)}\!\!\subset\!\!\mathbf{z}^{(1)}\!\!\subset\!\!\cdots$ of at most $|\Dset|H\!\!-\!\!|\mathcal Z_0|\!\!+\!\!1$ candidates, one per slot count $n$.
\end{lemma}

\begin{proof}
Fix $n$ and let $\mathbf{z}$ be any activation with $n$ free slots; as \gls{ul}-grant slots are pinned, free slots affect only \gls{dl} service. Each \ue $k$ may use only active slots up to its deadline $s_k^\star$, so its deadline window is the time prefix $[1,s_k^\star]$. Because $\mathbf{z}^{(n)}$ activates the $n$ earliest free slots, for every prefix $[1,s]$ it activates at least as many slots before $s$ as $\mathbf{z}$ does. This means that no count-$n$ activation can place more of its slots before any given time than the earliest-$n$ one.

Thus, since every optional slot offers the same full capacity $\Nmax$, activating at least as many of them within each prefix reaches at least as much capacity, so $r(\mathcal{K}^-_{\mathrm{DL}})$ of Lemma~\ref{lem:poly} is pointwise larger under $\mathbf{z}^{(n)}$, which yields a larger integral polymatroid, i.e., the served region under $\mathbf{z}^{(n)}$ contains that under $\mathbf{z}$. Hence feasibility of $\mathbf{z}$ implies feasibility of $\mathbf{z}^{(n)}$, and maximizing the same nonnegative-weight objective (Lemma~\ref{lem:reframe}) over the larger region gives $V(\mathbf{z}^{(n)})\ge V(\mathbf{z})$.
\end{proof}

Writing $V(n):=V(\mathbf{z}^{(n)})$, the total controllable cost equals $\beta_2 n-V(n)$ up to a constant, so that each activated slot costs $\beta_2$ while the value it unlocks offsets the slack penalty. The next result identifies the optimal number of slots to activate.

\begin{theorem}[Optimal activation count]\label{thm:outer}
Let $v_n:=V(n)-V(n-1)$ be the marginal value of the $n$-th activation. Then $V$ is concave and $v_n$ is non-increasing in $n$. Therefore, the controllable cost $\beta_2 n-V(n)$ is discrete-convex and is minimized at $n^\star=\max\{\,n:\ v_n\ge\beta_2\,\}$,
where $n^\star=0$ (only $\mathcal{Z}_0$ active) if $v_1<\beta_2$.
\end{theorem}

\begin{proof}
By Lemma~\ref{lem:earliestn}, increasing from $n\to n+1$ active slots makes the capacity of the served region of Lemma~\ref{lem:poly} grow. Over this region the greedy of Theorem~\ref{thm:closed} serves demand in decreasing weight order, so the demand the $(n{+}1)$-th slot can add is valued no higher than the demand already served by the first $n$ slots. Hence $v_{n+1}\le v_n$, so $V$ is concave and $v_n$ is non-increasing. The marginal controllable cost of the $n$-th slot, $\beta_2-v_n$, is then non-decreasing, making $\beta_2 n-V(n)$ discrete-convex, and a discrete-convex sequence is minimized at the last $n$ for which the slot still pays for itself, i.e. $v_n\ge\beta_2$.
\end{proof}

Note this search over $\mathbf{z}$ consolidates \gls{dl} and \gls{ul} \emph{jointly} due to $K_2$ coupling (Sec.~\ref{sec:formulation-k2-coupling}).
Moreover, starting from $\mathcal{Z}_0$, the search favors consolidation onto already-active slots. %
Because calibration~\eqref{eq:starv} keeps every admitted flow's marginal value above $\beta_2$, deadline-feasible demand is always served within its deadline and never dropped to save energy.

\subsection{Algorithm and complexity}
\label{sec:algorithm}

Algorithm~\ref{alg:ee} summarizes our \ru-aware scheduler. At each slot we solve \eqref{eq:obj} over a sliding window of $H$ patterns and apply \emph{only the current slot's} decision, then advance one slot, refresh the system state, and re-solve. 
Solving per-slot allows for fast solve times and to adapt decisions as demand and deadlines vary over time, and ensures that a deferred \gls{ue} is reconsidered at the next slot and before its deadline expires.

\begin{algorithm}[h]
\caption{Per-slot RU-aware Energy Efficient scheduler}
\label{alg:ee}
\footnotesize
\begin{algorithmic}[1]
\Require DL $\{r_k^\req,s_k^\star,w_k\}$, UL $\{m_k^\req,s_k^\star,w_k\}$;
         $\mathcal{Z}_0$; $N_\free$; $\beta_1,\beta_2$
\Ensure current-slot activation $\mathbf{z}$ and allocation $(\mathbf{x},\mathbf{y})$
\State Pin $\mathcal{Z}_0$ and UL-grant DCI slots $\sigma^-(s)$ over $H$ patterns
\State Sort DL and UL \ues by $w_k$ in descending order
\For{$n \gets 0$ \textbf{to} $|\mathcal{D}|H-|\mathcal{Z}_0|$}
  \State $\mathbf{z} \gets$ pinned $\cup$ earliest $n$ free slots
  \State $\mathcal{S}_k$, $\mathcal{T}_k \gets$ active DL/UL slots before deadline $s_k^\star$
  \State DL: fill each \ue's latest slots of $\mathcal{S}_k$ up to $r_k^\req$, leftover $\to u_k^{\mathrm{DL}}$
  \State UL: fill each \ue's latest slots of $\mathcal{T}_k$ up to $m_k^\req$, leftover $\to u_k^{\mathrm{UL}}$  
  \State $F_n \gets \beta_1\!\sum\mathbf{x}+\beta_2 n+\sum_k w_k u_k^{\mathrm{DL}}+\sum_k w_k u_k^{\mathrm{UL}}$
  \If{$n>0$ \textbf{and} $F_n \ge F_{n-1}$}
     \State \textbf{break}
  \EndIf
\EndFor
\State apply slot $t$'s decision at the cost-minimizing $n$
\State \Return; re-solve at slot $t{+}1$ with refreshed state
\end{algorithmic}
\end{algorithm}

The per-slot complexity of Alg.~\ref{alg:ee} is $\Csolve = O\!\big(K\log K + (|\Dset|H)^2\,K\big) = O\!\big((|\Dset|H)^2\,K\big)$,
where \ues are sorted once by weight ($O(K\log K)$) and each of the at most $|\Dset|H-|\mathcal Z_0|{+}1$ activation candidates is a greedy fill of $K$ \ues over up to $|\Dset|H$ slots ($O(K|\Dset|H)$ each). In Sec.~\ref{sec:algorithm-eval}, we evaluate the compute complexity of the algorithm with regard to different numerology values.

\subsection{Reintroducing the \gls{dci} budget}
\label{sec:repair}

We now incorporate back the \gls{dci} budget \eqref{eq:dci}.
At each slot, the scheduler counts grants scheduled by Algorithm~\ref{alg:ee}. If the grants do not exceed $M$ (which caps the number of grants in a slot), Constraint~\eqref{eq:dci} is satisfied and the relaxed solution is globally optimal. Constraint~\eqref{eq:dci} is active only when there are more than $M$ grants. 
We first present an approximation with bounded worst-case ratio, and then a heuristic, which is less conservative, that \framework adopts in practice.

\textbf{Provable approximation.} The cost~\eqref{eq:obj} can be zero at the optimum, (e.g., idle cell), so no algorithm can approximate it within a constant factor. We therefore measure the complementary \emph{benefit}. Let $n(\mathbf z)$ be the number of optional slots that $\mathbf z$ activates and $V(\mathbf z)$ the weighted served value of Sec.~\ref{sec:search-activations}, and define the scheduling benefit as $\Psi(\mathbf z)=\beta_2\big(|\Dset|H-|\mathcal Z_0|-n(\mathbf z)\big)+V(\mathbf z)$, i.e., 
the energy saved by the slots left asleep plus the value served. By Lemma~\ref{lem:reframe}, minimizing the objective~\eqref{eq:obj} is equivalent to maximizing $\Psi$, and $\Phi(\mathbf z)=C-\Psi(\mathbf z)$ for a schedule-independent constant $C$.
$|\Dset|H-|\mathcal Z_0|$ is the choosable number of slots that can be activated in Theorem~\ref{thm:outer}. For the provable variant, we evaluate every activation count $n=0,\dots, |\Dset|H-|\mathcal Z_0|$ rather than stopping at the discrete-convex optimum. At each $n$ we solve the relaxed residual exactly and enforce~\eqref{eq:dci} by \emph{pruning}: in each over-budget slot we keep the $M$ grants of largest contribution to $V$ and turn the rest into slack, with earliest deadline as tie-breaker. The result $\mathbf{z}^{(n)}_{\mathrm{pruned}}$ is feasible, and we commit $\mathbf{z}_{\mathrm{pruned}}=\arg\max_n\Psi(\mathbf{z}^{(n)}_{\mathrm{pruned}})$. 

Let $Q$ be the largest number of positive-demand grants that contend for one slot. The \gls{pdcch} budget is shared by \gls{dl} and \gls{ul}, and each direction holds at most $\min\{K,\Nmax\}$ grants (bounded by the $K$ \ues and the $\Nmax$ \glspl{prb}), so $Q\le 2\min\{K,\Nmax\}$.
\begin{theorem}[Approximation guarantee]
\label{thm:global-approx}
Let $\mathbf z^\star$ be an optimum of the original problem. The pruned schedule satisfies $\Psi(\mathbf{z}_{\mathrm{pruned}})\ \ge\ \tfrac{1}{\rho}\,\Psi(\mathbf z^\star)$ on the nonnegative benefit $\Psi = C-\Phi$, where $\rho=\max\Big\{1,\tfrac{Q}{M}\Big\}=O\!\Big(1+\tfrac{\min\{K,\Nmax\}}{M}\Big)$.
\end{theorem}
\begin{proof}
Since $\mathbf z^\star$ is also relaxed-feasible with $n^\star$ slots, Lemma~\ref{lem:earliestn} gives $V(\mathbf z^{(n^\star)})\ge V(\mathbf z^\star)$, i.e., the earliest-$n^\star$ residual serves at least as much value as the constrained optimum at the same count. In any slot with $q\le Q$ positive grants, keeping the largest $\min\{M,q\}$ retains at least a $1/\rho$ fraction of their value, so pruning the residual gives $V(\mathbf{z}_{\mathrm{pruned}}^{(n^\star)})\ge V(\mathbf z^{(n^\star)})/\rho\ge V(\mathbf z^\star)/\rho$. Pruning leaves the activation fixed and $\rho\ge1$, hence $\Psi(\mathbf{z}_{\mathrm{pruned}}^{(n^\star)})\ge\beta_2(|\Dset|H-|\mathcal Z_0|-n^\star)+V(\mathbf z^\star)/\rho\ge\Psi(\mathbf z^\star)/\rho$. Selecting the best count preserves the bound.
\end{proof}

The $M/Q$ factor is tight for any repair that only prunes locally within overloaded slots, since a relaxed allocation that piles all $Q$ grants into one slot forces such a repair to keep at most $M$ of them, while the constrained optimum could spread the grants across slots and serve all $Q$. Improving this bound therefore requires cross-slot reassignment, which motivates the relocation heuristic described next.

\textbf{Practical relocation heuristic.} Starting from the relaxed solution, this algorithm processes overloaded slots chronologically. We retain the $M$ grants with largest contribution to $V$, and relocates the others to deadline-compatible slots with \gls{prb}/grant capacity. Already-active slots are preferred, activating new slots only when necessary. Slack is assigned only when no feasible destination exists. This only costs a $O(K\log K)$ sort iteration. Relocation couples decisions across slots which changes the activation vector, thus Theorem~\ref{thm:global-approx} no longer applies. However, we show in Sec.~\ref{sec:evalaution} it outperforms the approximation on practical instances.

\section{Online \ru Profiling}
\label{sec:online-modeling}

In Sec.~\ref{sec:modeling}, we show how to generate an \ru power model offline via Eq.~\eqref{eq:powermodel}.
However, as \glspl{ru} are increasingly software and FPGA-based, any firmware update or temperature variations~\cite{cebrian2013temperature,devogeleer2014modeling} might affect operations and invalidate the offline model. 
Moreover, our experiments have highlighted that different \ru units of the same make and model might have slightly different power consumption (e.g., a second $2\times2$ Foxconn \ru has coefficients $\beta_0=35.75$\,W, $\beta_1=6.03$\,mW/\gls{prb}, and $\beta_2=106$\,mW/slot which differ from the unit reported in Table~\ref{tab:ru_model}). 
In this section, we propose an online mechanism that mitigates these limitations by enabling generation of either new \ru power models, or fine-tuning of existing ones using real-time measurements and without service disruption. 

As mentioned in Sec.~\ref{sec:modeling}, the Yocto-Watt 
reports one measurement every $T_{\mathrm{win}}=60$\,ms (equivalent to $\approx12$ \gls{tdd} patterns). For each measurement, we maintain a static \emph{configuration} pair $(N_{DL},N_{PRB})$ for $T_{\mathrm{win}}$ seconds. While the model fitting follows the same \gls{ols} of \eqref{eq:powermodel}, the difference here is how to select the correct \emph{configuration} $(N_{DL},N_{PRB})$ to properly fine-tune the model while guaranteeing uninterrupted service.

\textbf{Feasible configuration set.} Let $PRB_\req$ be the current aggregate demand. From Secs.~\ref{sec:formulation-pre-active-slots} and \ref{sec:formulation-k2-coupling}, some slots are always active; let $S_A$ be their number. 
At slot $s$, the set of feasible configurations that satisfy \prb demand is
\begin{equation}
  \mathcal{F}_s=\Big\{(N_{DL},N_{PRB}) :
    \substack{S_A\le N_{DL}\le S,\\[2pt] PRB_\req\le N_{PRB}\le N_{DL}\Nmax}\Big\}.
  \label{eq:feasible}
\end{equation}

Next, we determine when to initiate a measurement so that it does not result in deadline violations.
Specifically, each measurement holds the selected configuration $(N_{DL},N_{PRB})$ for $T_{\mathrm{win}}$. Therefore, the profiler has to determine when to initiate a measurement so that every \gls{ue}'s remaining delay budget exceeds the hold time $T_{\mathrm{win}}$. As we discuss next and in Sec.~\ref{sec:algorithm-eval}, this affects which configurations can be used and how fast we can collect all necessary measurements.

\textbf{Configuration scoring.} 
Fitting~\eqref{eq:powermodel} by \gls{ols} yields the coefficient covariance $\operatorname{Cov}(\hat{\boldsymbol\beta})=\operatorname{Var}(\varepsilon)\,(X^\top X)^{-1}$, $\varepsilon$ is the measurement noise, and $X$ stacks the measured configurations $x_l=[1,\,N^{PRB}_{l},\,N^{DL}_{l}]$. The estimate is accurate when $X^\top X$ is large and well-conditioned, i.e., the sampled points are spread out in the $(N_{PRB},N_{DL})$ plane and $N_{PRB}$ is not collinear with $N_{DL}$. Adding a point near an existing one negligibly changes $X^\top X$ and adds little accuracy, whereas a point in an unexplored region does. Accordingly, we score each feasible configuration $c$ by its distance to the nearest already-measured configuration on the normalized $(N_{PRB},N_{DL})$ plane, and hold the one with the largest score:
\begin{equation}
  \mathrm{score}(c)=\min_{c'\in\mathcal{L}^*}\ \big\lVert \tilde{c}-\tilde{c}'\big\rVert_2,
  \qquad
  \tilde{c}=\big(\widehat{N_{PRB}},\,\widehat{N_{DL}}\big),
  \label{eq:score}
  \vspace{-0.15cm}
\end{equation}
where $\mathcal{L}^*$ is the set of configurations measured so far and $\widehat{\cdot}$ normalizes each axis by its full-scale value, so both axes span $[0,1]$. The first measurements land at the corners of $\mathcal{F}_s$ and later ones fill the interior, so we cover the operating range and keep $X^\top X$ well-conditioned.

\begin{figure}[t!]
    \centering
    \includegraphics[width=0.85\linewidth]{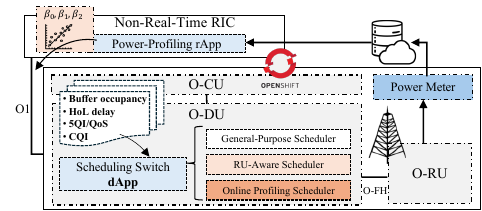}
    \caption{Proposed O-RAN architecture to place \framework}
    \label{fig:deployment}
      \vspace{-20pt}
\end{figure}

\section{\framework architecture and prototype}
\label{sec:architecture}

This section describes how \framework integrates with the O-RAN
architecture and a prototype of it on a 5G testbed.

\textbf{Architecture.} Fig.~\ref{fig:deployment} shows the \framework architecture and its components. A Scheduling Switch dApp runs at the \gls{du} and
supports three interchangeable schedulers: (i) the General-Purpose Scheduler implements a baseline \gls{pf} policy; (ii) the \ru-aware scheduler implements Alg.~\ref{alg:ee}; and (iii) 
the online profiling scheduler implements Sec.~\ref{sec:online-modeling}.

The other component is the Power-Profiling rApp, which runs on the Non-RT \gls{ric} and constructs the power models. It collects measurements from offline and/or online sweeps and fits the coefficients $\beta_0, \beta_1, \beta_2$ of Eq.~\eqref{eq:powermodel} per \ru. Power models are then pushed to the Scheduling Switch dApp through the O1 interface and embedded into the \ru-aware Scheduler.

\textbf{Prototype.} We prototype \framework on a 5G testbed built on an OpenShift cluster~\cite{maxenti_autoran_2026}. \gls{gnb} runs as a pod on a Dell PowerEdge R760 server, using the scheduling framework described in~\cite{mac-gyver}, which implements the dApp abstraction described above by restructuring the \gls{oai} scheduler. 
Beyond the \glspl{kpi} already exposed by source-code, we instrument the \gls{mac} with the \gls{ul} \gls{hol} proxy of Sec.~\ref{sec:formulation-ue-inputs} and with the pre-activated slot mask that feeds $N_\free(s,p)$.\footnote{Source code: \url{github.com/wineslab/RAvEES}.}
We approximate the \gls{ue}-side \gls{hol} delay with the elapsed time since \gls{ue} $k$'s most recent \gls{bsr} was decoded, i.e., $h_k^{\mathrm{UL}}\;=\; t - t_k^{\mathrm{BSR}} + \Delta_{\mathrm{safety}}$,
where $t_k^{\mathrm{BSR}}$ is the last time the \gls{gnb} processed a \gls{bsr} from \ue $k$, and $\Delta_{\mathrm{safety}}$ is a fixed safety margin since $t-t_k^{\mathrm{BSR}}$ lower-bounds $h_k^{\mathrm{UL}}$.

The \gls{gnb} pod encapsulates the \gls{cu}, the \gls{du}, and the dApp. Three commercial \rus (Foxconn, VVDN, and Benetel) connect to the fronthaul switch over optical fiber, and our \glspl{ue} are four smartphones. The core network is Open5GS. The Yocto-Watt power meter is connected inline with the \glspl{ru} DC input, collecting measurements via Yocto-Watt's APIs.

\section{Performance evaluation} 
\label{sec:evalaution}

In this section, we evaluate experimentally the effectiveness and complexity of \framework on the prototype from Sec.~\ref{sec:architecture}. 

\begin{figure}[t!]
  \centering
  \setlength{\fwidth}{\columnwidth}\setlength{\fheight}{0.3\columnwidth}
  \begin{subfigure}{\columnwidth}\centering
{\definecolor{cornflowerblue}{RGB}{100,149,237}
\definecolor{coral}{RGB}{255,127,80}
\definecolor{crimson}{RGB}{220,20,60}
\definecolor{skyblue}{RGB}{135,206,235}
\definecolor{darkgray176}{RGB}{176,176,176}
\begin{tikzpicture}
\begin{groupplot}[group style={group size=6 by 1, horizontal sep=5pt, ylabels at=edge left, yticklabels at=edge left},
  width=0.3\fwidth, height=0.32\fwidth, tick align=outside, tick pos=left,
  grid style={darkgray176}, ymajorgrids,
  xmin=0.4, xmax=4.6, xtick=\empty,
  tick label style={font=\tiny}, ylabel style={font=\scriptsize},
  ymin=0, ymax=100, ytick={0,25,50,75,100}, ylabel={Active Slots (\%)}
]
\nextgroupplot[]
\draw[draw=black,fill=crimson!30,fill opacity=0.85,postaction={pattern=north east lines,pattern color=crimson!80!black}] (axis cs:0.660,0.000) rectangle (axis cs:1.340,86.800);
\draw[draw=black,fill=coral!30,fill opacity=0.85,postaction={pattern=crosshatch,pattern color=coral!80!black}] (axis cs:1.660,0.000) rectangle (axis cs:2.340,88.000);
\draw[draw=black,fill=skyblue!30,fill opacity=0.85,postaction={pattern=horizontal lines,pattern color=skyblue!80!black}] (axis cs:2.660,0.000) rectangle (axis cs:3.340,49.800);
\draw[draw=black,fill=cornflowerblue!30,fill opacity=0.85,postaction={pattern=north west lines,pattern color=cornflowerblue!80!black}] (axis cs:3.660,0.000) rectangle (axis cs:4.340,57.200);
\nextgroupplot[ytick style={draw=none}]
\draw[draw=black,fill=crimson!30,fill opacity=0.85,postaction={pattern=north east lines,pattern color=crimson!80!black}] (axis cs:0.660,0.000) rectangle (axis cs:1.340,87.000);
\draw[draw=black,fill=coral!30,fill opacity=0.85,postaction={pattern=crosshatch,pattern color=coral!80!black}] (axis cs:1.660,0.000) rectangle (axis cs:2.340,90.500);
\draw[draw=black,fill=skyblue!30,fill opacity=0.85,postaction={pattern=horizontal lines,pattern color=skyblue!80!black}] (axis cs:2.660,0.000) rectangle (axis cs:3.340,75.600);
\draw[draw=black,fill=cornflowerblue!30,fill opacity=0.85,postaction={pattern=north west lines,pattern color=cornflowerblue!80!black}] (axis cs:3.660,0.000) rectangle (axis cs:4.340,72.200);

\nextgroupplot[ytick style={draw=none}, legend cell align=left, legend style={font=\tiny, draw=darkgray176, fill opacity=0.85, text opacity=1, at={(1.0,1.05)}, anchor=south, legend columns=-1}]

\addlegendimage{area legend, fill=crimson!30, draw=black, postaction={pattern=north east lines,pattern color=crimson!80!black}}\addlegendentry{PF}
\addlegendimage{area legend, fill=coral!30, draw=black, postaction={pattern=crosshatch,pattern color=coral!80!black}}\addlegendentry{LTTI}
\addlegendimage{area legend, fill=skyblue!30, draw=black, postaction={pattern=horizontal lines,pattern color=skyblue!80!black}}\addlegendentry{RTS}
\addlegendimage{area legend, fill=cornflowerblue!30, draw=black, postaction={pattern=north west lines,pattern color=cornflowerblue!80!black}}\addlegendentry{\framework}
\draw[draw=black,fill=crimson!30,fill opacity=0.85,postaction={pattern=north east lines,pattern color=crimson!80!black}] (axis cs:0.660,0.000) rectangle (axis cs:1.340,88.800);
\draw[draw=black,fill=coral!30,fill opacity=0.85,postaction={pattern=crosshatch,pattern color=coral!80!black}] (axis cs:1.660,0.000) rectangle (axis cs:2.340,85.200);
\draw[draw=black,fill=skyblue!30,fill opacity=0.85,postaction={pattern=horizontal lines,pattern color=skyblue!80!black}] (axis cs:2.660,0.000) rectangle (axis cs:3.340,74.400);
\draw[draw=black,fill=cornflowerblue!30,fill opacity=0.85,postaction={pattern=north west lines,pattern color=cornflowerblue!80!black}] (axis cs:3.660,0.000) rectangle (axis cs:4.340,69.200);
\nextgroupplot[ytick style={draw=none}]
\draw[draw=black,fill=crimson!30,fill opacity=0.85,postaction={pattern=north east lines,pattern color=crimson!80!black}] (axis cs:0.660,0.000) rectangle (axis cs:1.340,87.900);
\draw[draw=black,fill=coral!30,fill opacity=0.85,postaction={pattern=crosshatch,pattern color=coral!80!black}] (axis cs:1.660,0.000) rectangle (axis cs:2.340,81.300);
\draw[draw=black,fill=skyblue!30,fill opacity=0.85,postaction={pattern=horizontal lines,pattern color=skyblue!80!black}] (axis cs:2.660,0.000) rectangle (axis cs:3.340,81.100);
\draw[draw=black,fill=cornflowerblue!30,fill opacity=0.85,postaction={pattern=north west lines,pattern color=cornflowerblue!80!black}] (axis cs:3.660,0.000) rectangle (axis cs:4.340,81.500);
\nextgroupplot[ytick style={draw=none}]
\draw[draw=black,fill=crimson!30,fill opacity=0.85,postaction={pattern=north east lines,pattern color=crimson!80!black}] (axis cs:0.660,0.000) rectangle (axis cs:1.340,99.000);
\draw[draw=black,fill=coral!30,fill opacity=0.85,postaction={pattern=crosshatch,pattern color=coral!80!black}] (axis cs:1.660,0.000) rectangle (axis cs:2.340,99.200);
\draw[draw=black,fill=skyblue!30,fill opacity=0.85,postaction={pattern=horizontal lines,pattern color=skyblue!80!black}] (axis cs:2.660,0.000) rectangle (axis cs:3.340,78.100);
\draw[draw=black,fill=cornflowerblue!30,fill opacity=0.85,postaction={pattern=north west lines,pattern color=cornflowerblue!80!black}] (axis cs:3.660,0.000) rectangle (axis cs:4.340,44.300);
\nextgroupplot[ytick style={draw=none}]
\draw[draw=black,fill=crimson!30,fill opacity=0.85,postaction={pattern=north east lines,pattern color=crimson!80!black}] (axis cs:0.660,0.000) rectangle (axis cs:1.340,98.700);
\draw[draw=black,fill=coral!30,fill opacity=0.85,postaction={pattern=crosshatch,pattern color=coral!80!black}] (axis cs:1.660,0.000) rectangle (axis cs:2.340,97.900);
\draw[draw=black,fill=skyblue!30,fill opacity=0.85,postaction={pattern=horizontal lines,pattern color=skyblue!80!black}] (axis cs:2.660,0.000) rectangle (axis cs:3.340,74.700);
\draw[draw=black,fill=cornflowerblue!30,fill opacity=0.85,postaction={pattern=north west lines,pattern color=cornflowerblue!80!black}] (axis cs:3.660,0.000) rectangle (axis cs:4.340,65.400);
\end{groupplot}
\end{tikzpicture}}
    \vspace{-9pt}
    \caption{Percentage of active slots}
    \label{fig:comapare_activation}
  \end{subfigure}
  \begin{subfigure}{\columnwidth}\centering
{\definecolor{darkgray176}{RGB}{176,176,176}
\definecolor{yellowgreen}{RGB}{154,205,50}
\definecolor{darkorchid}{RGB}{153,50,204}
\definecolor{sienna}{RGB}{160,82,45}
\begin{tikzpicture}
\begin{groupplot}[group style={group size=6 by 1, horizontal sep=5pt, ylabels at=edge left, yticklabels at=edge left},
  width=0.3\fwidth, height=0.32\fwidth, tick align=outside, tick pos=left,
  grid style={darkgray176}, ymajorgrids,
  xmin=0.4, xmax=4.6, xtick={1,2,3,4}, xticklabels={PF,LTTI,RTS,\framework},
  x tick label style={rotate=40, anchor=east, font=\tiny},
  tick label style={font=\tiny}, ylabel style={font=\scriptsize},
  ymode=log, ymin=0.004, ymax=90, log basis y=10, ytick={0.01,0.1,1,10}, yticklabels={0.01,0.1,1,10}, ylabel={Delay Violations (\%)}
]

\nextgroupplot[]
\node[anchor=north east, font=\tiny\bfseries, inner sep=1.5pt] at (rel axis cs:0.98,0.98) {A};
\draw[draw=black,fill=yellowgreen!30,postaction={pattern=north east lines,pattern color=yellowgreen!80!black}] (axis cs:0.630,0.004) rectangle (axis cs:1.370,0.040);
\draw[draw=black,fill=yellowgreen!30,postaction={pattern=north east lines,pattern color=yellowgreen!80!black}] (axis cs:1.630,0.004) rectangle (axis cs:2.370,1.600);
\draw[draw=black,fill=yellowgreen!30,postaction={pattern=north east lines,pattern color=yellowgreen!80!black}] (axis cs:2.630,0.004) rectangle (axis cs:3.370,3.500);
\draw[draw=black,fill=yellowgreen!30,postaction={pattern=north east lines,pattern color=yellowgreen!80!black}] (axis cs:3.630,0.004) rectangle (axis cs:4.370,0.640);

\nextgroupplot[ytick style={draw=none}]
\node[anchor=north east, font=\tiny\bfseries, inner sep=1.5pt] at (rel axis cs:0.98,0.98) {B};
\draw[draw=black,fill=yellowgreen!30,postaction={pattern=north east lines,pattern color=yellowgreen!80!black}] (axis cs:0.630,0.004) rectangle (axis cs:1.000,0.500);
\draw[draw=black,fill=yellowgreen!30,postaction={pattern=north east lines,pattern color=yellowgreen!80!black}] (axis cs:1.000,0.004) rectangle (axis cs:1.370,0.030);
\draw[draw=black,fill=yellowgreen!30,postaction={pattern=north east lines,pattern color=yellowgreen!80!black}] (axis cs:1.630,0.004) rectangle (axis cs:2.000,4.100);
\draw[draw=black,fill=yellowgreen!30,postaction={pattern=north east lines,pattern color=yellowgreen!80!black}] (axis cs:2.000,0.004) rectangle (axis cs:2.370,0.030);
\draw[draw=black,fill=yellowgreen!30,postaction={pattern=north east lines,pattern color=yellowgreen!80!black}] (axis cs:2.630,0.004) rectangle (axis cs:3.000,11.700);
\draw[draw=black,fill=yellowgreen!30,postaction={pattern=north east lines,pattern color=yellowgreen!80!black}] (axis cs:3.000,0.004) rectangle (axis cs:3.370,0.040);
\draw[draw=black,fill=yellowgreen!30,postaction={pattern=north east lines,pattern color=yellowgreen!80!black}] (axis cs:3.630,0.004) rectangle (axis cs:4.000,0.610);
\draw[draw=black,fill=yellowgreen!30,postaction={pattern=north east lines,pattern color=yellowgreen!80!black}] (axis cs:4.000,0.004) rectangle (axis cs:4.370,0.010);

\nextgroupplot[ytick style={draw=none}, legend style={font=\tiny, at={(1.0,1.05)}, anchor=south, legend columns=3, draw=darkgray176, fill opacity=0.9, /tikz/every even column/.append style={column sep=5pt}}]

\node[anchor=north east, font=\tiny\bfseries, inner sep=1.5pt] at (rel axis cs:0.99,0.98) {C};
\addlegendimage{area legend,draw=black,fill=yellowgreen!30,postaction={pattern=north east lines,pattern color=yellowgreen!80!black}}\addlegendentry{DL URLLC}
\addlegendimage{area legend,draw=black,fill=darkorchid!30,postaction={pattern=crosshatch,pattern color=darkorchid!80!black}}\addlegendentry{DL eMBB}
\addlegendimage{area legend,draw=black,fill=sienna!30,postaction={pattern=horizontal lines,pattern color=sienna!80!black}}\addlegendentry{UL}
\draw[draw=black,fill=yellowgreen!30,postaction={pattern=north east lines,pattern color=yellowgreen!80!black}] (axis cs:0.630,0.004) rectangle (axis cs:1.000,0.200);
\draw[draw=black,fill=darkorchid!30,postaction={pattern=crosshatch,pattern color=darkorchid!80!black}] (axis cs:1.000,0.004) rectangle (axis cs:1.370,0.030);
\draw[draw=black,fill=yellowgreen!30,postaction={pattern=north east lines,pattern color=yellowgreen!80!black}] (axis cs:1.630,0.004) rectangle (axis cs:2.000,16.700);
\draw[draw=black,fill=darkorchid!30,postaction={pattern=crosshatch,pattern color=darkorchid!80!black}] (axis cs:2.000,0.004) rectangle (axis cs:2.370,35.000);
\draw[draw=black,fill=yellowgreen!30,postaction={pattern=north east lines,pattern color=yellowgreen!80!black}] (axis cs:2.630,0.004) rectangle (axis cs:3.000,0.070);
\draw[draw=black,fill=darkorchid!30,postaction={pattern=crosshatch,pattern color=darkorchid!80!black}] (axis cs:3.000,0.004) rectangle (axis cs:3.370,7.100);
\draw[draw=black,fill=yellowgreen!30,postaction={pattern=north east lines,pattern color=yellowgreen!80!black}] (axis cs:3.630,0.004) rectangle (axis cs:4.000,0.010);
\draw[draw=black,fill=darkorchid!30,postaction={pattern=crosshatch,pattern color=darkorchid!80!black}] (axis cs:4.000,0.004) rectangle (axis cs:4.370,8.940);
\nextgroupplot[ytick style={draw=none}]
\node[anchor=north east, font=\tiny\bfseries, inner sep=1.5pt] at (rel axis cs:0.98,0.98) {D};
\draw[draw=black,fill=darkorchid!30,postaction={pattern=crosshatch,pattern color=darkorchid!80!black}] (axis cs:0.630,0.004) rectangle (axis cs:1.000,10.500);
\draw[draw=black,fill=darkorchid!30,postaction={pattern=crosshatch,pattern color=darkorchid!80!black}] (axis cs:1.000,0.004) rectangle (axis cs:1.370,0.030);
\draw[draw=black,fill=darkorchid!30,postaction={pattern=crosshatch,pattern color=darkorchid!80!black}] (axis cs:1.630,0.004) rectangle (axis cs:2.000,7.500);
\draw[draw=black,fill=darkorchid!30,postaction={pattern=crosshatch,pattern color=darkorchid!80!black}] (axis cs:2.000,0.004) rectangle (axis cs:2.370,3.000);
\draw[draw=black,fill=darkorchid!30,postaction={pattern=crosshatch,pattern color=darkorchid!80!black}] (axis cs:2.630,0.004) rectangle (axis cs:3.000,19.100);
\draw[draw=black,fill=darkorchid!30,postaction={pattern=crosshatch,pattern color=darkorchid!80!black}] (axis cs:3.000,0.004) rectangle (axis cs:3.370,2.800);
\draw[draw=black,fill=darkorchid!30,postaction={pattern=crosshatch,pattern color=darkorchid!80!black}] (axis cs:3.630,0.004) rectangle (axis cs:4.000,11.000);
\draw[draw=black,fill=darkorchid!30,postaction={pattern=crosshatch,pattern color=darkorchid!80!black}] (axis cs:4.000,0.004) rectangle (axis cs:4.370,10.500);
\nextgroupplot[ytick style={draw=none}]
\node[anchor=north east, font=\tiny\bfseries, inner sep=1.5pt] at (rel axis cs:0.98,0.98) {E};
\draw[draw=black,fill=darkorchid!30,postaction={pattern=crosshatch,pattern color=darkorchid!80!black}] (axis cs:0.630,0.004) rectangle (axis cs:1.000,0.060);
\draw[draw=black,fill=sienna!30,postaction={pattern=horizontal lines,pattern color=sienna!80!black}] (axis cs:1.000,0.004) rectangle (axis cs:1.370,0.006);
\draw[draw=black,fill=darkorchid!30,postaction={pattern=crosshatch,pattern color=darkorchid!80!black}] (axis cs:1.630,0.004) rectangle (axis cs:2.000,0.050);
\draw[draw=black,fill=sienna!30,postaction={pattern=horizontal lines,pattern color=sienna!80!black}] (axis cs:2.000,0.004) rectangle (axis cs:2.370,0.006);
\draw[draw=black,fill=darkorchid!30,postaction={pattern=crosshatch,pattern color=darkorchid!80!black}] (axis cs:2.630,0.004) rectangle (axis cs:3.000,0.060);
\draw[draw=black,fill=sienna!30,postaction={pattern=horizontal lines,pattern color=sienna!80!black}] (axis cs:3.000,0.004) rectangle (axis cs:3.370,0.006);
\draw[draw=black,fill=darkorchid!30,postaction={pattern=crosshatch,pattern color=darkorchid!80!black}] (axis cs:3.630,0.004) rectangle (axis cs:4.000,0.010);
\draw[draw=black,fill=sienna!30,postaction={pattern=horizontal lines,pattern color=sienna!80!black}] (axis cs:4.000,0.004) rectangle (axis cs:4.370,0.006);
\nextgroupplot[ytick style={draw=none}]
\node[anchor=north east, font=\tiny\bfseries, inner sep=1.5pt] at (rel axis cs:0.98,0.98) {F};
\draw[draw=black,fill=yellowgreen!30,postaction={pattern=north east lines,pattern color=yellowgreen!80!black}] (axis cs:0.630,0.004) rectangle (axis cs:0.877,0.090);
\draw[draw=black,fill=darkorchid!30,postaction={pattern=crosshatch,pattern color=darkorchid!80!black}] (axis cs:0.877,0.004) rectangle (axis cs:1.123,0.090);
\draw[draw=black,fill=sienna!30,postaction={pattern=horizontal lines,pattern color=sienna!80!black}] (axis cs:1.123,0.004) rectangle (axis cs:1.370,0.006);
\draw[draw=black,fill=yellowgreen!30,postaction={pattern=north east lines,pattern color=yellowgreen!80!black}] (axis cs:1.630,0.004) rectangle (axis cs:1.877,0.090);
\draw[draw=black,fill=darkorchid!30,postaction={pattern=crosshatch,pattern color=darkorchid!80!black}] (axis cs:1.877,0.004) rectangle (axis cs:2.123,0.090);
\draw[draw=black,fill=sienna!30,postaction={pattern=horizontal lines,pattern color=sienna!80!black}] (axis cs:2.123,0.004) rectangle (axis cs:2.370,0.006);
\draw[draw=black,fill=yellowgreen!30,postaction={pattern=north east lines,pattern color=yellowgreen!80!black}] (axis cs:2.630,0.004) rectangle (axis cs:2.877,0.090);
\draw[draw=black,fill=darkorchid!30,postaction={pattern=crosshatch,pattern color=darkorchid!80!black}] (axis cs:2.877,0.004) rectangle (axis cs:3.123,0.100);
\draw[draw=black,fill=sienna!30,postaction={pattern=horizontal lines,pattern color=sienna!80!black}] (axis cs:3.123,0.004) rectangle (axis cs:3.370,0.006);
\draw[draw=black,fill=yellowgreen!30,postaction={pattern=north east lines,pattern color=yellowgreen!80!black}] (axis cs:3.630,0.004) rectangle (axis cs:3.877,0.070);
\draw[draw=black,fill=darkorchid!30,postaction={pattern=crosshatch,pattern color=darkorchid!80!black}] (axis cs:3.877,0.004) rectangle (axis cs:4.123,0.100);
\draw[draw=black,fill=sienna!30,postaction={pattern=horizontal lines,pattern color=sienna!80!black}] (axis cs:4.123,0.004) rectangle (axis cs:4.370,0.006);
\end{groupplot}
\end{tikzpicture}}
    \vspace{-10pt}
    \caption{Delay violation}
    \label{fig:compare_violations}
  \end{subfigure}
    \begin{subfigure}{\columnwidth}\centering
{\input{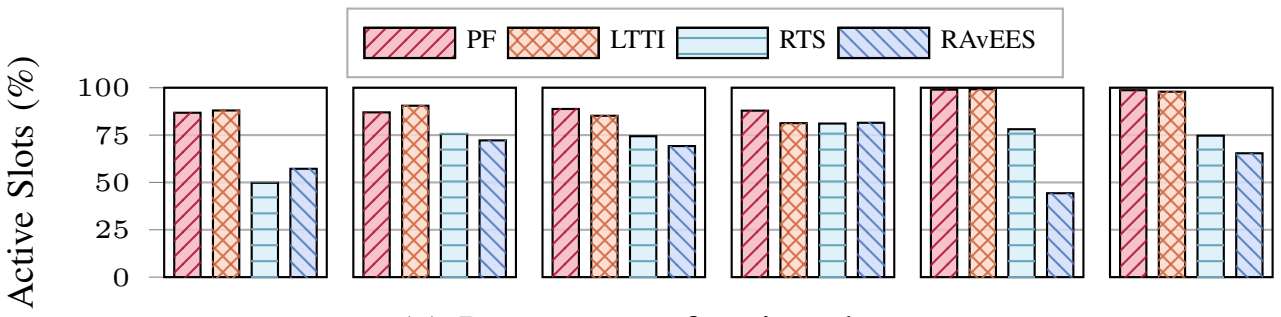}
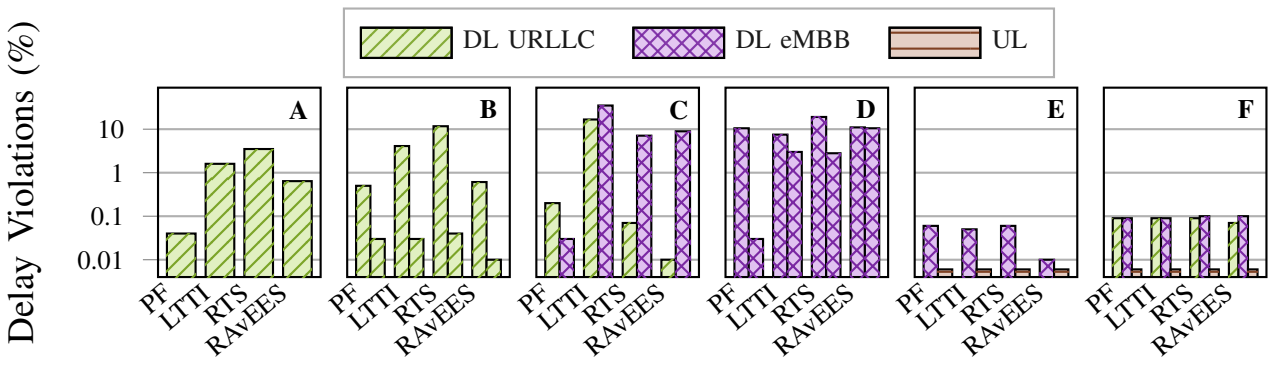}
    \vspace{-14pt}
    \caption{CDF of attained objective function~\eqref{eq:obj} ($\leftarrow$ lower is better)}
    \label{fig:compare_objective}
  \end{subfigure}
\caption{Performance of schedulers in OTA experiments}
\label{fig:comparison}
  \vspace{-20pt}
\end{figure}

\subsection{OTA Experiments}
\label{sec:ota-experiments}

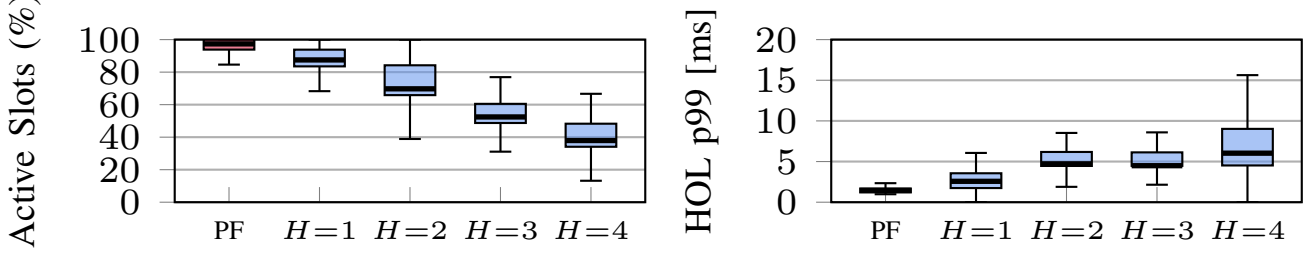
\begin{figure}[t]
  \centering
  \setlength{\fwidth}{\columnwidth}\setlength{\fheight}{0.27\columnwidth}
  \definecolor{cornflowerblue}{RGB}{100,149,237}
\definecolor{crimson}{RGB}{220,20,60}
\definecolor{darkgray176}{RGB}{176,176,176}
\tikzset{mydashed/.style={dash pattern=on 6pt off 4pt}}
\providecommand{\framework}{RAvEES}
\begin{tikzpicture}
\begin{groupplot}[
  group style={group size=2 by 1, horizontal sep=35pt},
  width=0.53\fwidth, height=0.3\fwidth,
  tick align=outside, tick pos=left,
  grid style={darkgray176}, ymajorgrids,
  xmin=0.4, xmax=5.6, xtick={1,2,3,4,5},
  xticklabels={PF,$H{=}1$,$H{=}2$,$H{=}3$,$H{=}4$},
  x tick label style={font=\tiny},
  tick label style={font=\scriptsize},
  xlabel style={font=\scriptsize}, ylabel style={font=\scriptsize},
  title style={font=\scriptsize\bfseries, yshift=-2pt},
]
\nextgroupplot[ylabel={Active Slots (\%)}, ymin=0, ymax=100]

\draw[black] (axis cs:1,100.00) -- (axis cs:1,100.00); \draw[black] (axis cs:0.88,100.00) -- (axis cs:1.12,100.00);
\draw[black] (axis cs:1,93.85) -- (axis cs:1,84.62); \draw[black] (axis cs:0.88,84.62) -- (axis cs:1.12,84.62);
\draw[draw=black, fill=crimson, fill opacity=0.55] (axis cs:0.72,93.85) rectangle (axis cs:1.28,100.00);
\draw[black, line width=1pt] (axis cs:0.72,97.37) -- (axis cs:1.28,97.37);
\draw[black] (axis cs:2,93.82) -- (axis cs:2,100.00); \draw[black] (axis cs:1.88,100.00) -- (axis cs:2.12,100.00);
\draw[black] (axis cs:2,83.54) -- (axis cs:2,68.29); \draw[black] (axis cs:1.88,68.29) -- (axis cs:2.12,68.29);
\draw[draw=black, fill=cornflowerblue, fill opacity=0.55] (axis cs:1.72,83.54) rectangle (axis cs:2.2800000000000002,93.82);
\draw[black, line width=1pt] (axis cs:1.72,87.50) -- (axis cs:2.2800000000000002,87.50);
\draw[black] (axis cs:3,84.21) -- (axis cs:3,100.00); \draw[black] (axis cs:2.88,100.00) -- (axis cs:3.12,100.00);
\draw[black] (axis cs:3,65.85) -- (axis cs:3,38.89); \draw[black] (axis cs:2.88,38.89) -- (axis cs:3.12,38.89);
\draw[draw=black, fill=cornflowerblue, fill opacity=0.55] (axis cs:2.7199999999999998,65.85) rectangle (axis cs:3.2800000000000002,84.21);
\draw[black, line width=1pt] (axis cs:2.7199999999999998,69.74) -- (axis cs:3.2800000000000002,69.74);
\draw[black] (axis cs:4,60.49) -- (axis cs:4,76.92); \draw[black] (axis cs:3.88,76.92) -- (axis cs:4.12,76.92);
\draw[black] (axis cs:4,48.72) -- (axis cs:4,31.08); \draw[black] (axis cs:3.88,31.08) -- (axis cs:4.12,31.08);
\draw[draw=black, fill=cornflowerblue, fill opacity=0.55] (axis cs:3.7199999999999998,48.72) rectangle (axis cs:4.28,60.49);
\draw[black, line width=1pt] (axis cs:3.7199999999999998,52.44) -- (axis cs:4.28,52.44);
\draw[black] (axis cs:5,48.28) -- (axis cs:5,66.67); \draw[black] (axis cs:4.88,66.67) -- (axis cs:5.12,66.67);
\draw[black] (axis cs:5,34.09) -- (axis cs:5,13.19); \draw[black] (axis cs:4.88,13.19) -- (axis cs:5.12,13.19);
\draw[draw=black, fill=cornflowerblue, fill opacity=0.55] (axis cs:4.72,34.09) rectangle (axis cs:5.28,48.28);
\draw[black, line width=1pt] (axis cs:4.72,37.93) -- (axis cs:5.28,37.93);
\nextgroupplot[ylabel={\gls{hol} p99 [ms]}, ymin=0, ymax=20]

\draw[black] (axis cs:1,1.68) -- (axis cs:1,2.34); \draw[black] (axis cs:0.88,2.34) -- (axis cs:1.12,2.34);
\draw[black] (axis cs:1,1.21) -- (axis cs:1,0.98); \draw[black] (axis cs:0.88,0.98) -- (axis cs:1.12,0.98);
\draw[draw=black, fill=crimson, fill opacity=0.55] (axis cs:0.72,1.21) rectangle (axis cs:1.28,1.68);
\draw[black, line width=1pt] (axis cs:0.72,1.45) -- (axis cs:1.28,1.45);
\draw[black] (axis cs:2,3.56) -- (axis cs:2,6.06); \draw[black] (axis cs:1.88,6.06) -- (axis cs:2.12,6.06);
\draw[black] (axis cs:2,1.74) -- (axis cs:2,0.00); \draw[black] (axis cs:1.88,0.00) -- (axis cs:2.12,0.00);
\draw[draw=black, fill=cornflowerblue, fill opacity=0.55] (axis cs:1.72,1.74) rectangle (axis cs:2.2800000000000002,3.56);
\draw[black, line width=1pt] (axis cs:1.72,2.57) -- (axis cs:2.2800000000000002,2.57);
\draw[black] (axis cs:3,6.18) -- (axis cs:3,8.52); \draw[black] (axis cs:2.88,8.52) -- (axis cs:3.12,8.52);
\draw[black] (axis cs:3,4.46) -- (axis cs:3,1.89); \draw[black] (axis cs:2.88,1.89) -- (axis cs:3.12,1.89);
\draw[draw=black, fill=cornflowerblue, fill opacity=0.55] (axis cs:2.7199999999999998,4.46) rectangle (axis cs:3.2800000000000002,6.18);
\draw[black, line width=1pt] (axis cs:2.7199999999999998,4.72) -- (axis cs:3.2800000000000002,4.72);
\draw[black] (axis cs:4,6.13) -- (axis cs:4,8.59); \draw[black] (axis cs:3.88,8.59) -- (axis cs:4.12,8.59);
\draw[black] (axis cs:4,4.47) -- (axis cs:4,2.15); \draw[black] (axis cs:3.88,2.15) -- (axis cs:4.12,2.15);
\draw[draw=black, fill=cornflowerblue, fill opacity=0.55] (axis cs:3.7199999999999998,4.47) rectangle (axis cs:4.28,6.13);
\draw[black, line width=1pt] (axis cs:3.7199999999999998,4.49) -- (axis cs:4.28,4.49);
\draw[black] (axis cs:5,9.02) -- (axis cs:5,15.63); \draw[black] (axis cs:4.88,15.63) -- (axis cs:5.12,15.63);
\draw[black] (axis cs:5,4.52) -- (axis cs:5,0.00); \draw[black] (axis cs:4.88,0.00) -- (axis cs:5.12,0.00);
\draw[draw=black, fill=cornflowerblue, fill opacity=0.55] (axis cs:4.72,4.52) rectangle (axis cs:5.28,9.02);
\draw[black, line width=1pt] (axis cs:4.72,6.03) -- (axis cs:5.28,6.03);
\end{groupplot}
\end{tikzpicture}
  \vspace{-3pt}
  \caption{Horizon sweep in an \gls{ota} experiment}
  \label{fig:hsweep}
    \vspace{-20pt}
\end{figure}

We compare the performance of \framework against the baseline \gls{pf} as well as LTTI~\cite{mahfoudi_new_2015}, which is a deadline-aware baseline, and \gls{rts}~\cite{peschiera_optimizing_2026}, an energy-efficient scheduler. We use the Foxconn \gls{ru} with $2\times2$ \gls{mimo} and up to three \glspl{ue} with \gls{5qi} classes of 82, 5, and 9 ($10$\,ms, $100$\,ms, and $300$\,ms deadlines). We consider six scenarios: (\textbf{A}) a single tight-deadline \gls{urllc} flow; (\textbf{B}) two \gls{urllc} flows with different deadlines; (\textbf{C}) one \gls{urllc} and one \gls{embb} flow; (\textbf{D}) two saturating \gls{embb} flows; (\textbf{E}) one \gls{ul} and one \gls{dl} \gls{embb}; and (\textbf{F}) three flows of \gls{ul}, \gls{dl} \gls{embb} and \gls{urllc}.

Fig.~\ref{fig:comapare_activation} shows the average percentage of active \gls{dl} slots. Both energy-efficient schedulers, \framework and \gls{rts}, activate fewer slots (\framework activates up to 60\% fewer than \gls{pf}). In Case E, \framework activates even fewer slots than \gls{rts} ($44\%$ versus $78\%$) since it uses the opportunity \gls{ul} grants create (Sec.~\ref{sec:formulation-k2-coupling}) in the optimization. At saturation (Case D) the cell is full and all schedulers coincide. Fig.~\ref{fig:compare_violations} shows the average delay-violation percentage per traffic class. We keep \gls{urllc} delay violations below $0.7\%$ (average about $0.3\%$). In comparison, \gls{rts} has $12\times$ more combined delay violations. LTTI meets deadlines only when none are contended; in cases with heavy flows (Cases C-D), its exp-rule oscillates, resulting in more violations. Finally, Fig.~\ref{fig:compare_objective} shows the CDF of the objective Eq.~\eqref{eq:obj}. \framework stays leftmost in all cases delivering the lowest combined energy and \gls{qos} cost.

Next, we attach two \glspl{ue} in \gls{dl} and \gls{ul} ($100$\,ms deadline), and evaluate the impact that the horizon length $H$ has on slot activation in Fig.~\ref{fig:hsweep}. As $H$ increases from one to four \gls{tdd} patterns (\gls{tdd} pattern is 7DS2U), \framework consolidates more aggressively. The median of active \gls{dl} slots falls from $88\%$ at $H{=}1$ to $38\%$ at $H{=}4$, more than halving the radio's active time. The cost is a bounded increase in latency. The $99$th-percentile \gls{hol} delay grows from $2.6$ to $6.0$\,ms, staying more than an order of magnitude inside the delay budget of the \gls{ue} since the algorithm preserves per flow \gls{qos}. 

\begin{figure}[t]
  \centering
  \setlength{\fwidth}{0.97\columnwidth}\setlength{\fheight}{\columnwidth}
  \input{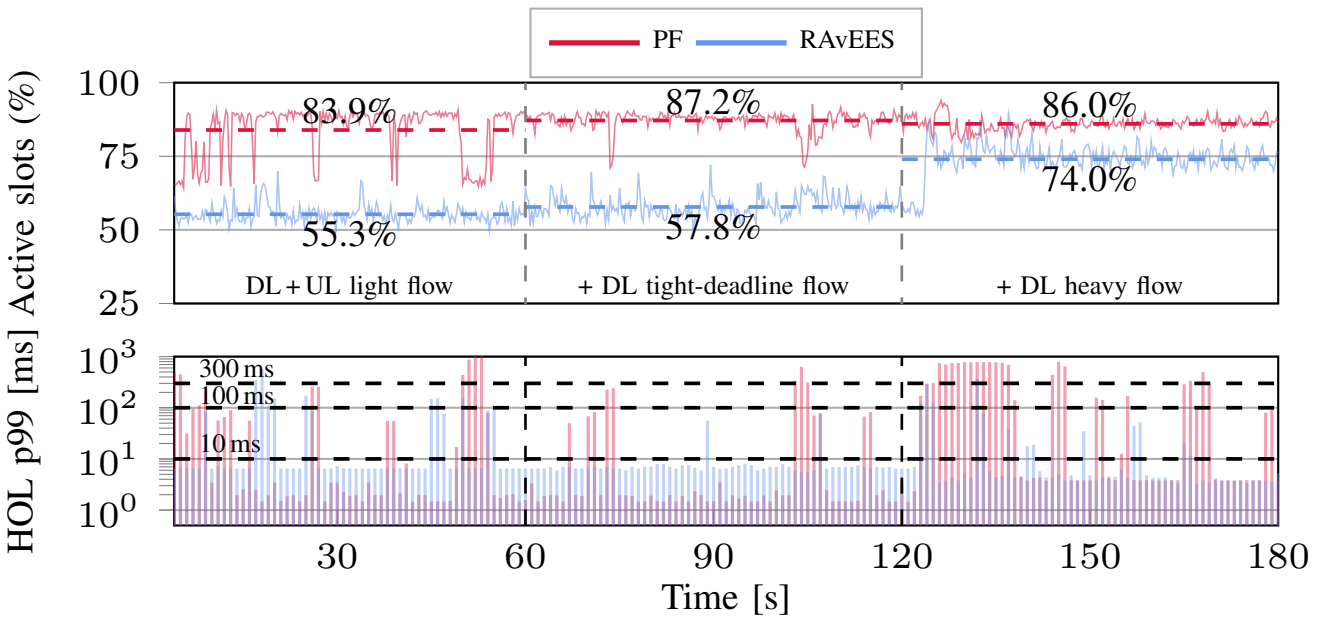}
  \vspace{-18pt}
  \caption{Performance comparison in \gls{ota} varying load scenario}
  \label{fig:ramp}
    \vspace{-20pt}
\end{figure}

Finally, we evaluate \framework under a varying load scenario. Four \glspl{ue} attach sequentially to a single cell, saturating it, three in \gls{dl} with deadline constraints of $300$, $100$, $10$\,ms, and one in \gls{ul} with $10$\,ms. We compare against \gls{pf} in Fig.~\ref{fig:ramp}, which reports the number of active slots and the $99$th-percentile \gls{hol} delay against each flow's deadline. \framework is continuously activating fewer slots than \gls{pf}, between $30$\% to $12$\% less, thus creating more opportunities for \gls{asm}.
Power measurements from the \gls{ru} meter show that \framework reduces power by more than $16$\% of the dynamic range of the \gls{ru}.

\subsection{Evaluating \framework Benefits Against Real-world Traces}
\label{sec:real-traces}

\begin{figure}[t]
  \centering
  \setlength{\fwidth}{\columnwidth}
  \setlength{\fheight}{0.52\columnwidth}
  \input{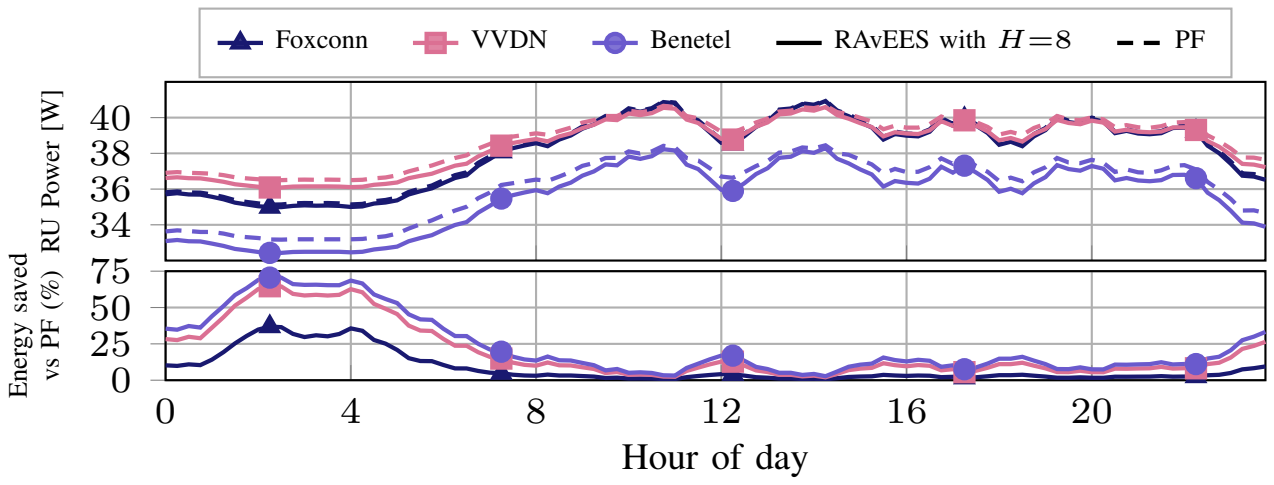}
  \vspace{-8pt}
  \caption{Power consumption and efficiency of three different \glspl{ru} when using \framework vs \gls{pf} scheduling for Fig.~\ref{fig:ru_aware} cell trace}
  \label{fig:day-eval}
    \vspace{-10pt}
\end{figure}

In Fig.~\ref{fig:day-eval}, we evaluate the energy savings benefits \framework (with $H{=}8$) would yield in comparison to \gls{pf} in a large-scale case for the three \rus. We replay the 24-hour trace of Fig.~\ref{fig:ru_aware} from~\cite{perez2023millisecond}, (53~Mbps average \gls{dl}). The load is carried by up to 8 \glspl{ue} (median 5) with four delay budgets; \gls{urllc} (10~ms), VoIP (100~ms), video (150~ms), and eMBB (300~ms). Efficiency varies significantly with both load and \gls{ru}. Savings are largest when \framework can consolidate the light demand onto fewer slots, with efficiency reaching 37\%, 60\%, and 65\% for Foxconn, VVDN, and Benetel respectively. Efficiency drops toward midday where the cell saturates and energy savings opportunities are fewer. Averaged over the day, we achieve 3\%, 10\%, and 14\% of energy savings.

\subsection{Runtime and convergence of the algorithms}
\label{sec:algorithm-eval}

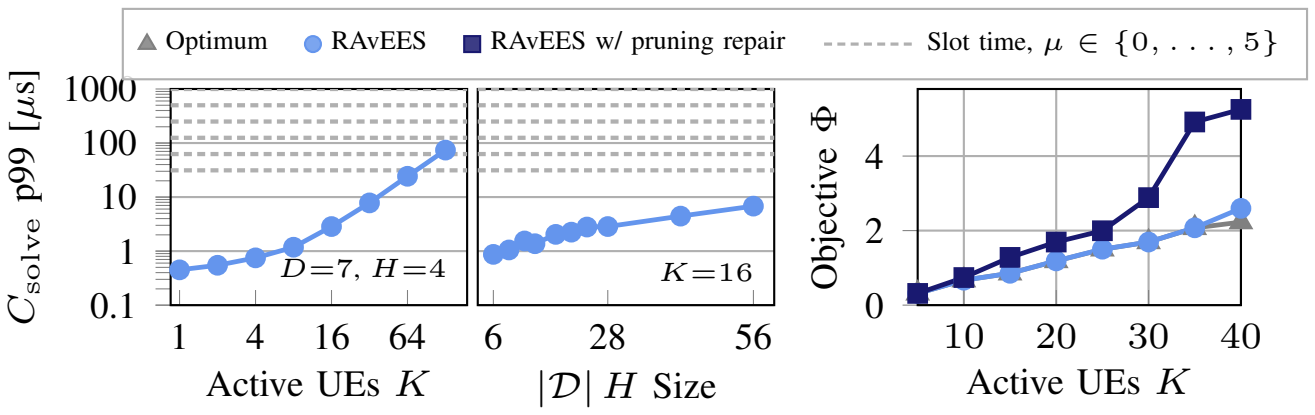
\begin{figure}[t]
  \centering
  \setlength{\fwidth}{\columnwidth}
  \definecolor{darkgray176}{RGB}{176,176,176}
\definecolor{cornflowerblue}{RGB}{100,149,237}
\definecolor{midnight blue}{RGB}{25, 25, 112}
\definecolor{coral}{RGB}{255,127,80}
\definecolor{gray}{RGB}{128,128,128}

\begin{tikzpicture}
\begin{groupplot}[
    group style={
        group size=3 by 1,
        horizontal sep=2pt,
    },
    height=0.34\fwidth,
    tick align=outside,
    tick pos=left,
    grid style={darkgray176},
    ymajorgrids,
    xlabel style={font=\scriptsize},
    ylabel style={font=\scriptsize},
    tick label style={font=\scriptsize},
    xlabel shift=-3pt,
    ylabel shift=-3pt,
]

\nextgroupplot[
    width=0.4\fwidth,
    ymode=log, ymin=0.1, ymax=1000,
    ytick={0.1,1,10,100,1000},
    yticklabels={0.1,1,10,100,1000},
    ylabel={$C_{\mathrm{solve}}$ p99 [$\mu$s]},
    xlabel={Active \ues $K$},
    xmode=log, log basis x=2,
    xmin=0.85, xmax=190,
    xtick={1,4,16,64},
    xticklabels={1,4,16,64}
]

\addplot[darkgray176, dash pattern=on 1.5pt off 1pt, line width=0.8pt, forget plot] coordinates {(0.85,1000) (190,1000)};
\addplot[darkgray176, dash pattern=on 1.5pt off 1pt, line width=0.8pt, forget plot] coordinates {(0.85,500) (190,500)};
\addplot[darkgray176, dash pattern=on 1.5pt off 1pt, line width=0.8pt, forget plot] coordinates {(0.85,250) (190,250)};
\addplot[darkgray176, dash pattern=on 1.5pt off 1pt, line width=0.8pt, forget plot] coordinates {(0.85,125) (190,125)};
\addplot[darkgray176, dash pattern=on 1.5pt off 1pt, line width=0.8pt, forget plot] coordinates {(0.85,62.5) (190,62.5)};
\addplot[darkgray176, dash pattern=on 1.5pt off 1pt, line width=0.8pt, forget plot] coordinates {(0.85,31.25) (190,31.25)};
\addplot[cornflowerblue, line width=0.9pt, mark=*, mark size=1.5pt, forget plot] coordinates {(1,0.450) (2,0.547) (4,0.750) (8,1.180) (16,2.848) (32,7.800) (64,24.250) (128,74.000)};

\node[anchor=south east, font=\tiny, inner sep=2pt] at (rel axis cs:0.97,0.06) {$D{=}7$, $H{=}4$};

\nextgroupplot[
    width=0.4\fwidth,
    ymode=log, ymin=0.1, ymax=1000,
    ytick={0.1,1,10,100,1000},
    yticklabels={},               %
    ytick style={draw=none},
    xlabel={$|\mathcal{D}|\,H$ Size},
    xmin=3, xmax=60,
    xtick={6,28,56},
    xticklabels={6,28,56},
    legend style={font=\tiny, draw=darkgray176, fill opacity=0.85,
        text opacity=1, at={(0.8,1.04)}, anchor=south, legend columns=-1,
        /tikz/every even column/.append style={column sep=5pt}},
    legend cell align=left
]
\addplot[darkgray176, dash pattern=on 1.5pt off 1pt, line width=0.8pt, forget plot] coordinates {(3,1000) (60,1000)};
\addplot[darkgray176, dash pattern=on 1.5pt off 1pt, line width=0.8pt, forget plot] coordinates {(3,500) (60,500)};
\addplot[darkgray176, dash pattern=on 1.5pt off 1pt, line width=0.8pt, forget plot] coordinates {(3,250) (60,250)};
\addplot[darkgray176, dash pattern=on 1.5pt off 1pt, line width=0.8pt, forget plot] coordinates {(3,125) (60,125)};
\addplot[darkgray176, dash pattern=on 1.5pt off 1pt, line width=0.8pt, forget plot] coordinates {(3,62.5) (60,62.5)};
\addplot[darkgray176, dash pattern=on 1.5pt off 1pt, line width=0.8pt, forget plot] coordinates {(3,31.25) (60,31.25)};
\addplot[cornflowerblue, line width=0.9pt, mark=*, mark size=1.5pt, forget plot] coordinates {(6,0.870) (9,1.050) (12,1.540) (14,1.370) (18,2.040) (21,2.242) (24,2.788) (28,2.848) (42,4.440) (56,6.800)};

\addlegendimage{only marks, color=gray, mark=triangle*, mark size=1.8pt}
\addlegendentry{Optimum}
\addlegendimage{only marks, cornflowerblue, mark=*, mark size=1.5pt}
\addlegendentry{\framework}
\addlegendimage{only marks, color=midnight blue, mark=square*, mark size=1.5pt}
\addlegendentry{\framework w/ pruning repair}
\addlegendimage{darkgray176, dash pattern=on 1.5pt off 1pt, line width=0.6pt}
\addlegendentry{Slot time, $\mu\in\{0,\ldots,5\}$}

\node[anchor=north east, font=\tiny, inner sep=2pt] at (rel axis cs:0.97,0.25) {$K{=}16$};

\nextgroupplot[
    width=0.42\fwidth,
    xshift=25pt,                  %
    ymode=normal, ymin=0, ymax=5.8,
    ytick={0,2,4},
    yticklabels={0,2,4},
    ylabel={Objective $\Phi$},
    xlabel={Active \ues $K$},
    xmin=5, xmax=40,
    xtick={10,20,30,40},
    xmajorgrids
]
\addplot[color=gray, line width=0.9pt, mark=triangle*, mark size=1.8pt, forget plot] coordinates {(5,0.3144) (10,0.6687) (15,0.8542) (20,1.184) (25,1.497) (30,1.693) (35,2.072) (40,2.228)};
\addplot[color=cornflowerblue, line width=0.9pt, mark=*, mark size=1.5pt, forget plot] coordinates {(5,0.3144) (10,0.6687) (15,0.8542) (20,1.187) (25,1.501) (30,1.693) (35,2.075) (40,2.597)};
\addplot[color=midnight blue, line width=0.9pt, mark=square*, mark size=1.5pt, forget plot] coordinates {(5,0.3144) (10,0.7405) (15,1.281) (20,1.693) (25,1.996) (30,2.885) (35,4.915) (40,5.253)};

\end{groupplot}
\end{tikzpicture}
  \vspace{-15pt}
  \caption{Per-slot (p99) solve time vs.\ active \ues $K$ and config size $|\mathcal{D}|H$ (left, center), and \gls{dci}-budget repair algorithm comparison (right).}
  \label{fig:combine}
\vspace{-18pt}
\end{figure}

We now evaluate the runtime and optimality of \framework's \gls{dci}-budget repair. Fig.~\ref{fig:combine} (left and center) reports the $99$th-percentile execution time of Algorithm~\ref{alg:ee} as the number of \ues and optimization horizon increase. It remains below $125$\,\textmu s across the evaluated range and supports up to $60$ \ues under the $\mu=5$ slot budget, confirming real-time operation at scale and matching the complexity analysis of Sec.~\ref{sec:algorithm}. The right plot compares the repair heuristics against the optimum for up to $K{=}40$ \ues and \gls{dci} budget of $8$. The relocation heuristic that \framework runs tracks the exact optimum almost perfectly across the whole range, whereas the provable pruning variant diverges as the number of \ues increases due to its more conservative removal. Solving each round to optimality with a branch-and-bound solver ranged from about $12$\,ms up to $15$\,s as load grew, while \framework returned in under $130$\,\textmu s (a gap of up to five orders of magnitude).

\begin{figure}[ht]
\vspace{-20pt}
  \centering
  \setlength{\fwidth}{0.57\columnwidth}\setlength{\fheight}{0.33\columnwidth}
  \input{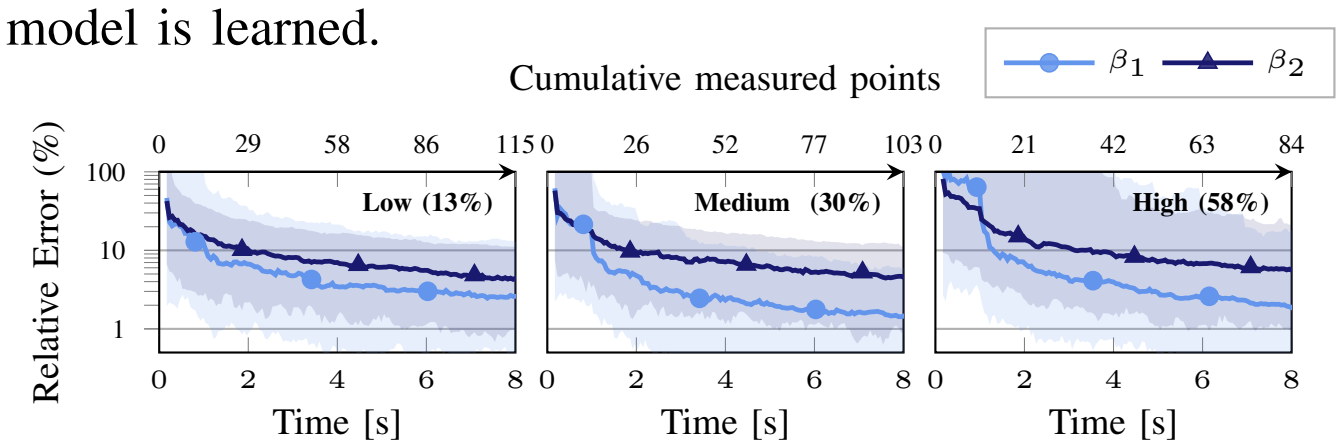}
  \vspace{-20pt}
  \caption{Convergence of the relative error for coefficients ($\beta_1$ and $\beta_2$) of Foxconn \ru under low, medium, high real traces.}
  \label{fig:online_convergence}
  \vspace{-17pt}
\end{figure}

Finally, we evaluate the convergence of the online profiler on the traces of~\cite{perez2023millisecond}, using three cells in a light, medium-bursty, and heavily-loaded regime.
Fig.~\ref{fig:online_convergence} reports the median relative error of the fitted coefficients over $300$ trials per cell; the bottom axis is time and the top axis is the cumulative number of collected measurement. The median error of the per-\gls{prb} cost $\beta_1$ requires $15$ points to reach below $10\%$ error, and per-slot cost $\beta_2$ requires about $25$--$35$ points. $\beta_2$ is the slower because the active slot count spans a smaller range. Convergence slows with more load as measurement opportunities become fewer (about $61\%$ feasible windows in heavy load in comparison to $83\%$ in light load). While the busy cell collects $84$ points at the end of the 8\,s compared to $115$ for the low-load one, in both regimes the accurate power model is learned.

\section{conclusion}
We presented \framework, an \ru-aware, \gls{qos}-preserving energy efficient scheduler that runs as an O-RAN dApp co-located with the \gls{mac}. Driven by a measured per-\ru power model, it formulates joint \gls{dl}/\gls{ul} scheduling as an NP-hard energy-minimization problem and solves a principled relaxation exactly in closed form within the slot budget. In \gls{ota} experiments, \framework activates up to $34\%$ fewer \gls{dl} slots than state-of-the-art baselines while holding deadline violations below $0.7\%$. On real operator traces, it can characterize \ru power model within seconds while serving traffic, and decreases daily \ru energy by $3$--$14\%$, opening idle intervals that \gls{asm} can further exploit.

\section{Use of AI Disclosure}
Claude Code assisted in data analysis and software development; the authors reviewed and validated every output.

\bibliographystyle{IEEEtran}
\bibliography{biblio}

\end{document}